\documentclass[11pt,letterpaper]{article}
\usepackage{booktabs,tabularx,array,longtable}

\newif\ifanonymous
\newif\ifdraft
\newif\ifline
\newif\iffullref
\newif\ifgeometry

\usepackage{iftex}
\usepackage[english]{babel}
\usepackage{csquotes}

\ifPDFTeX
  \usepackage[T1]{fontenc}
  \usepackage{mlmodern}
\else
  \usepackage{fontspec}
\fi

\usepackage[protrusion=true,expansion,kerning=true]{microtype}
\usepackage[bottom]{footmisc}

\ifgeometry
  \usepackage[margin=1in]{geometry}
\else
\fi

\newcommand*{\PaperDisplaySpacing}{%
  \setlength{\abovedisplayskip}     {7pt plus 2pt minus 2pt}%
  \setlength{\belowdisplayskip}     {7pt plus 2pt minus 2pt}%
  \setlength{\abovedisplayshortskip}{0pt plus 1pt}%
  \setlength{\belowdisplayshortskip}{4pt plus 1pt minus 1pt}%
}
\AddToHook{begindocument/end}{\PaperDisplaySpacing}
\AddToHook{cmd/normalsize/after}{\PaperDisplaySpacing}

\usepackage{enumitem}
\setlist[itemize]{itemsep=.5pt, topsep=3pt, }
\setlist[enumerate]{itemsep=.5pt, topsep=3pt, }

\usepackage{titlesec}
\titlespacing{\paragraph}{0pt}{1em}{1em}

\usepackage[dvipsnames]{xcolor}
\definecolor{OIorange}{RGB}{230, 159, 0}
\definecolor{OIlightblue}{RGB}{86, 180, 233}
\definecolor{OIgreen}{RGB}{0, 158, 115}
\definecolor{OIyellow}{RGB}{240, 228, 66}
\definecolor{OIdarkblue}{RGB}{0, 114, 178}
\definecolor{OIred}{RGB}{213, 94, 0}
\definecolor{OIpink}{RGB}{204, 121, 167}

\usepackage{graphicx}
\usepackage{subcaption}
\graphicspath{{graphics/}{./graphics/}}

\usepackage{mathtools,amsthm,amssymb}
\usepackage{bbm}
\usepackage{nicematrix}
\usepackage{thm-restate}
\usepackage{tcolorbox}

 \usepackage[algo2e,linesnumbered,boxruled,vlined]{algorithm2e}
 \DontPrintSemicolon
 \SetKwInput{Maintain}{Maintain}
 \SetKwProg{Procedure}{Procedure}{}{}
 \SetArgSty{textnormal}

\SetKwInput{KwInput}{Input}
\SetKwInput{KwOutput}{Output}
\SetKwInOut{Parameters}{Parameters}
\SetAlFnt{\small}
\SetAlCapFnt{\small}
\SetAlCapNameFnt{\small}
\newcommand{\algcomment}[1]{\tcc*[r]{\footnotesize{#1}}}

\usepackage[
  backend=biber,
  style=alphabetic,
  sorting=anyt,
  maxcitenames=10,
  maxbibnames=10,
  maxalphanames=10,
  maxnames=10,
  doi=false,
  isbn=false,
  eprint=false,
  url=false,
  backref=true,
  backrefstyle=none,
]{biblatex}

\AtEveryBibitem{%
  \ifentrytype{inproceedings}{%
    \clearname{editor}%
    \clearfield{volume}%
    \clearfield{number}%
    \clearfield{series}%
    \clearlist{publisher}%
    \clearfield{address}%
    \clearlist{location}%
    \clearfield{month}%
    \clearfield{eprint}%
    \clearfield{isbn}%
    \clearfield{issn}%
  }{}%
}

\newbibmacro{string+doi}[1]{%
  \iffieldundef{doi}{%
    \iffieldundef{url}{#1}{\href{\thefield{url}}{#1}}%
  }{%
    \href{https://doi.org/\thefield{doi}}{#1}%
  }%
}

\DeclareFieldFormat*{title}{\usebibmacro{string+doi}{\mkbibemph{#1}}}

\renewbibmacro{in:}{%
  \ifentrytype{article}{}{\printtext{\bibstring{in}\intitlepunct}}%
}

\newtoggle{bbx:datemissing}
\renewbibmacro*{date}{\toggletrue{bbx:datemissing}}
\renewbibmacro*{issue+date}{}

\newbibmacro*{date:print}{%
  \setunit{\addcomma\addspace}%
  \togglefalse{bbx:datemissing}%
  \printdate%
}

\renewbibmacro*{chapter+pages}{%
  \printfield{chapter}%
  \setunit{\bibpagespunct}%
  \printfield{pages}%
  \newunit%
  \usebibmacro{date:print}%
  \newunit%
}

\renewbibmacro*{note+pages}{%
  \printfield{note}%
  \setunit{\bibpagespunct}%
  \printfield{pages}%
  \setunit{\addcomma\addspace}%
  \usebibmacro{date}%
  \newunit%
}

\renewbibmacro*{addendum+pubstate}{%
  \iftoggle{bbx:datemissing}{\usebibmacro{date:print}}{}%
  \printfield{addendum}%
  \newunit\newblock%
  \printfield{pubstate}%
}

\appto{\bibsetup}{\sloppy}

\DefineBibliographyStrings{english}{%
  page={page},
  pages={pages},
  backrefpage={},
  backrefpages={},
}

\DeclareFieldFormat{bracketswithperiod}{\mkbibbrackets{#1}}

\renewbibmacro*{pageref}{%
  \iflistundef{pageref}{}{%
    \printtext[bracketswithperiod]{%
      \ifnumgreater{\value{pageref}}{1}{\bibstring{backrefpages}}{\bibstring{backrefpage}}%
      \printlist[pageref][-\value{listtotal}]{pageref}%
    }%
  }%
}

\usepackage[
  breaklinks=true,
  colorlinks=true,
  linkcolor=OIdarkblue,
  urlcolor=OIred,
  citecolor=OIgreen,
  bookmarks=true,
  bookmarksopenlevel=2,
]{hyperref}

\usepackage[nameinlink]{cleveref}
\Crefname{remark}{Remark}{Remarks}
\crefname{remark}{Remark}{Remarks}

\Crefname{definition}{Definition}{Definitions}
\crefname{definition}{Definition}{Definitions}

\renewcommand{\kappa}{\xi}

\let\bar\overline
\renewcommand\epsilon\varepsilon

\newcommand{\terminalset}{S}

\newcommand{\out}{\normalfont\textrm{out}}
\newcommand{\polylog}{\textrm{polylog}}
\newcommand{\inprod}[1]{\left\langle #1 \right\rangle}
\newcommand{\first}{{\bcong_{H \to G}}}
\newcommand{\second}{{\bcong_{\apx H \to G}}}
\newcommand{\third}{{\bacong_{\apx H \to G}}}
\newcommand{\mcflow}{\mathcal F}
\newcommand{\mcdemand}{\mathcal D}

\newcommand{\pinv}{^\dagger}
\newcommand{\inv}{^{-1}}
\newcommand{\tp}{^\top}

\newcommand{\iter}[1]{^{(#1)}}
\newcommand{\apx}{\widetilde}
\newcommand{\embedsinto}{\xhookrightarrow}

\newcommand*\diff{\mathop{}\!\mathrm{d}}

\renewcommand{\cong}{{\normalfont\textrm{cong}}}
\newcommand{\acong}{\apx \cong}
\newcommand{\load}{{\normalfont\textrm{load}}}
\newcommand{\bcong}{\mathbf{cong}}
\newcommand{\bacong}{\apx \bcong}
\newcommand{\bload}{\mathbf{load}}

\newcommand{\avgbound}{\alpha_{\textrm{\textup{avg}}}}

\newcommand{\tO}{\widetilde{O}}
\newcommand{\poly}{\textrm{\textup{poly}}}
\newtheorem{theorem}{Theorem}[section]
\newtheorem{corollary}[theorem]{Corollary}
\newtheorem{observation}[theorem]{Observation}
\newtheorem{lemma}[theorem]{Lemma}
\newtheorem{fact}{Fact}[subsection]

\newtheorem{remark}[theorem]{Remark}
\newtheorem{definition}[theorem]{Definition}
\newtheorem{claim}[theorem]{Claim}

\newcommand{\overbar}[1]{{\mkern 1.5mu\overline{\mkern-1.5mu#1\mkern-1.5mu}\mkern 1.5mu}}

\newcommand{\Tref}{T_{\mathrm{ref}}}

\newcommand{\one}{\mathbf{1}}
\newcommand{\zero}{\mathbf{0}}

\newcommand{\alphaalpha}{{\boldsymbol{\alpha}}}
\newcommand{\betabeta}{{\boldsymbol{\beta}}}
\newcommand{\rhorho}{{\boldsymbol{\rho}}}
\newcommand{\mumu}{{\boldsymbol{\mu}}}
\newcommand{\nunu}{{\boldsymbol{\nu}}}
\newcommand{\bb}{\mathbf{b}}
\newcommand{\cc}{\mathbf{c}}
\newcommand{\dd}{\mathbf{d}}

\newcommand{\ff}{\mathbf{f}}
\renewcommand{\gg}{\mathbf{g}}
\newcommand{\rr}{\mathbf{r}}
\newcommand{\hh}{\mathbf{h}}
\newcommand{\pp}{\mathbf{p}}
\newcommand{\qq}{\mathbf{q}}
\newcommand{\xx}{\mathbf{x}}
\newcommand{\JJ}{\mathbf{J}}
\newcommand{\QQ}{\mathbf{Q}}
\newcommand{\TT}{\mathbf{T}}
\renewcommand{\SS}{\mathbf{S}}
\newcommand{\ZZ}{\mathbf{Z}}
\newcommand{\uu}{\mathbf{u}}
\newcommand{\vv}{\mathbf{v}}
\newcommand{\yy}{\mathbf{y}}
\newcommand{\zz}{\mathbf{z}}
\newcommand{\ww}{\mathbf{w}}
\newcommand{\phiphi}{{\boldsymbol{\phi}}}
\newcommand{\psipsi}{{\boldsymbol{\psi}}}
\newcommand{\PsiPsi}{{\boldsymbol{\Psi}}}
\newcommand{\PhiPhi}{{\boldsymbol{\Phi}}}
\newcommand{\chichi}{{\boldsymbol{\chi}}}
\newcommand{\lambdalambda}{{\boldsymbol{\lambda}}}

\newcommand{\R}{\mathbb{R}}

\renewcommand{\P}{\mathsf{P}}

\newcommand{\E}{\mathsf{E}}

\newcommand{\mc}[1]{\mathcal{#1}}

\newcommand{\diag}{\operatorname{diag}}

\newcommand{\Ent}{\operatorname{Ent}}
\newcommand{\KL}{\operatorname{KL}}

\newcommand{\Schur}{\operatorname{Schur}}

\newcommand{\Poisson}{\operatorname{Poisson}}
\newcommand{\Exp}{\operatorname{Exp}}

\newcommand{\abs}[1]{\left\lvert #1\right\rvert}

\newcommand{\eps}{\varepsilon}

\newcommand{\Htil}{\widetilde{H}}

\newcommand{\Ecal}{\mathcal{E}}
\newcommand{\Ical}{\mathcal{I}}
\newcommand{\Ucal}{\mathcal{U}}

\declaretheoremstyle[
  spaceabove=6pt,
  spacebelow=6pt,
  headfont=\normalfont\bfseries,
  notefont=\mdseries,
  notebraces={(}{)},
  bodyfont=\normalfont,
  postheadspace=1em,
  numbered=yes,
  shaded={
    bgcolor=OIlightblue!15,
    textwidth=\linewidth,
  },
]{filled}

\declaretheoremstyle[
  spaceabove=6pt,
  spacebelow=6pt,
  headfont=\normalfont\bfseries,
  notefont=\mdseries,
  notebraces={(}{)},
  bodyfont=\normalfont,
  postheadspace=1em,
  numbered=yes,
  shaded={
    bgcolor=OIlightblue!0,
    textwidth=.98\linewidth,
    rulecolor=black,
    rulewidth=1pt,
    padding=2mm,
  },
]{ruled}
\declaretheorem[style=ruled,name=Procedure]{procedure-ruled}

\crefname{subsection}{subsection}{subsections}
\crefname{question}{question}{questions}
\crefname{problem}{problem}{problems}
\crefname{claim}{claim}{claims}
\crefname{algorithm}{algorithm}{algorithms}
\crefname{proof}{proof}{proofs}
\crefname{observation}{observation}{observations}
\crefname{invariant}{invariant}{invariants}

\iffullref

\else

\fi

\ifline
  \usepackage[mathlines]{lineno}
  \linenumbers
\fi

\ifdraft
  \usepackage[inline]{showlabels}
  \makeatletter\showlabels{blx@bibitem}\makeatother
  \makeatletter
  \ExplSyntaxOn
  \cs_new_eq:NN \tcs_showlabels_orig_setlabel:n \SL@setlabel
  \cs_set_protected:Npn \SL@setlabel #1
    {
      \str_if_in:nnF {#1} {thmt@@}
        { \tcs_showlabels_orig_setlabel:n {#1} }
    }
  \ExplSyntaxOff
  \makeatother
  
  \usepackage[colorinlistoftodos,prependcaption,textsize=tiny]{todonotes}
  \presetkeys{todonotes}{backgroundcolor=Red!10,bordercolor=red}{}
\else
  \usepackage[disable]{todonotes}
\fi

\usepackage{tikz}
\usetikzlibrary{
  arrows.meta,
  decorations.pathmorphing,
  positioning
}

\title{Breaking the Quadratic Time Barrier for Flow Sparsifiers \\ via Schur Complement Localization}

\ifanonymous
  \author{}
\else

\newcommand{\authorbreak}{%
  \end{tabular}%
  \par\vspace{1em}%
  \begin{tabular}[t]{c}%
}

\author{
  Gramoz Goranci \\
  \small University of Vienna 
  \and
    Monika Henzinger \\
  \small IST Austria
  \and 
  Ali Momeni \\
  \small University of Vienna 
  \authorbreak 
  Harald R\"acke \\
  \small TU Munich 
  \and
  A. R. Sricharan \\
  \small University of Macau 
}

\date{\vspace{1.5em}\today}

\fi

\begin{document}
\maketitle

\pagenumbering{gobble}
\begin{abstract}
  Vertex sparsification is a powerful graph reduction tool for solving optimization problems in sequential, dynamic, and distributed settings. We study flow sparsification: given a capacitated undirected graph $G$ and a set $S \subseteq V(G)$ of $k$ terminals, the goal is to construct a graph $H$ on $S$ that preserves the minimum congestion required to route every demand on $S$, up to a small multiplicative factor called the quality. General graphs admit flow sparsifiers of quality $O(\log k / \log \log k)$~[Charikar, Leighton, Li, and Moitra (FOCS’10), Englert, Gupta, Krauthgamer, R\"acke, Talgam-Cohen, and Talwar (APPROX’10), Makarychev and Makarychev (FOCS’10)], but the fastest known algorithm for constructing such sparsifiers takes $\tilde{O}(km^2)$ time~[Moitra'11], where $m$ is the number of edges in $G$.

We give an algorithm that constructs a flow sparsifier in $\tilde{O}(m^{3/2})$ time with quality $O(\log^{5/2} k)$. This breaks the quadratic runtime barrier at the cost of a larger quality bound that remains polylogarithmic in the number of terminals and thus independent of the input graph's size. Our construction also yields similar runtime improvements for Steiner variants of oblivious routing, $\ell$-multicut, and graph bisection, achieving competitive ratios and approximation factors that are polylogarithmic in $k$.

Our main technical contribution is a new localization result for Schur complements of graph Laplacians: we show that reweighted approximate Schur complements can, on average, serve as flow sparsifiers with quality polylogarithmic in $k$. This result extends previous work on the localization of electrical flows~[Schild, Rao, and Srivastava (SODA’18), Gurel-Gurevich, Nachmias, and Sachdeva’26] and yields an efficient oracle for constructing flow sparsifiers within the multiplicative weights update (MWU) framework.
\end{abstract}

\newpage
\tableofcontents

\newpage
\pagenumbering{arabic}

\section{Introduction}
Vertex sparsification is a powerful graph reduction tool for solving optimization problems in sequential, dynamic, and distributed settings. We study flow sparsification: given a capacitated undirected graph $G$ with $m$ edges and a set $S \subseteq V(G)$ of $k$ terminals, the goal is to construct a graph $H$ on $S$ that preserves the minimum congestion required to route every multicommodity demand among the terminals, up to a multiplicative factor called the quality. Classical constructions achieve quality $O(\log k / \log \log k)$ in $\tO(km^2)$ time~\cite{CLLM10,EGKRTT10vertex,MM10vertexlb}.

In this paper, we study \emph{flow sparsifiers}: vertex sparsifiers that preserve the multicommodity flow structure among terminal vertices. More precisely, a flow sparsifier is a smaller graph $H$ that approximately preserves, for every demand function on the terminals, the minimum congestion required to route that demand. We focus on sparsifiers whose vertex set consists exactly of the terminals, i.e., $V(H)=S$, following a long line of work beginning with~\textcite{FR06dijkstra,Moi09sparsify}. The best-known upper bound on the quality is $O(\log k / \log \log k)$, where $k=|S|$ is the number of terminals~\cite{CLLM10, EGKRTT10vertex, MM10vertexlb}. On the lower-bound side, it is known that any flow sparsifier on exactly $k$ terminals must have quality $\Omega(\sqrt{\log k/\log\log k})$~\cite{MM10vertexlb}.

The massive size of real-world graphs, together with the foundational importance of flow sparsification, motivates the development of \emph{fast} algorithms for constructing flow sparsifiers. In addition, vertex sparsification and its variants have emerged as ubiquitous tools in the design of dynamic graph-based data structures, where fast static-runtime constructions are often a prerequisite for designing fast dynamic algorithms. Despite these motivations, there is a surprisingly limited understanding of efficient flow sparsifier constructions to date. The best-known algorithm, due to \citeauthor{Moi11thesis}~\cite{Moi11thesis}, achieves $O(\log k / \log \log k)$ quality and runs in $\tO(km^2)$ time, where $m$ is the number of edges in the input graph. It uses the multiplicative weights update (MWU) method and performs $m$ iterations, each of which requires solving a so-called $0$-extension problem that takes $\Omega(m)$ time.
Therefore, it is not clear how to overcome this $\Omega(m^2)$ runtime barrier, which naturally leads to the following question:

\begin{center}
\emph{Is there an algorithm for computing a flow sparsifier \\ that breaks the \emph{quadratic} in $m$ runtime barrier?}
\end{center}

\paragraph*{Our results.} We answer this question affirmatively. For graphs with polynomially bounded weights, we give an algorithm that constructs a flow sparsifier of quality $\operatorname{polylog}(k)$ in $\tO(m^{3/2})$ time. We state our result formally below.

\begin{theorem} \label{thm: main}

Given a capacitated, undirected graph $G$ with capacity ratio $\mc U$,\footnote{The \emph{capacity} ratio of a graph is the ratio between the largest and smallest edge capacity.} and a $k$-sized terminal set $S \subset V(G)$, there is a randomized algorithm that computes a flow sparsifier $H$ of $G$ with $V(H) = S$ of quality $O(\log^{2.5} k)$ in $\tO(m^{3/2} \log \mc U)$ time with high probability.
\end{theorem}

Our result thus substantially improves on the previous quadratic dependence on $m$, at the cost of an additional $O(\log^{1.5} k \log\log k)$ factor in sparsifier quality. However, the quality remains polylogarithmic in the number of terminals $k$, a central goal in studying vertex sparsification.\footnote{Flow sparsifiers with quality polylogarithmic in $n$ can be obtained directly from either tree flow sparsifiers~\cite{RST14,HMR26congapprox} or \citeauthor{Mad10jtree}’s cut-based decompositions using $j$-trees~\cite{Mad10jtree}.}

\paragraph*{Applications.} One of the original motivations for vertex sparsification was to design algorithms for multicommodity flow and cut problems whose approximation factors are \emph{independent} of the size of the input graph. Vertex sparsifiers provide a natural preprocessing tool for this purpose. Our faster flow sparsifier construction in Theorem~\ref{thm: main} therefore gives new efficient algorithms for fundamental Steiner problems, including Steiner oblivious routing, $\ell$-multicut, and Steiner graph bisection. Nearly all of these algorithms follow the same two-step approach: (i) construct a flow sparsifier using Theorem~\ref{thm: main}, and (ii) apply the best-known approximation algorithm for the corresponding \emph{non-Steiner} problem to the resulting sparsifier of size $\operatorname{poly}(k)$. The following corollary summarizes the guarantees achieved when combining these algorithms with our flow sparsifier.

\begin{restatable}{corollary}{appl} 
\label{cor:appl} 
Given a capacitated, undirected graph $G$ with capacity ratio $\mc U = \poly(n)$ and a $k$-sized terminal set $S \subseteq V(G)$, there are randomized algorithms that achieve $O(\log^{3.5} k)$ approximation ratio, with high probability, for the following problems:
\begin{itemize}[noitemsep]
    \item[(1)] Steiner Oblivious Routing;
    \item[(2)] $\ell$-Multicut; and
    \item[(3)] Steiner Graph Bisection.
\end{itemize}
The first problem can be solved in $\tO(m^{3/2} + k^4)$ time, and the last two in $\tO(m + n^{3/2} + k^2)$ time.
\end{restatable}

Previous algorithms for these problems rely on a Steiner variant~\cite{EGKRTT10vertex}
of Räcke’s cut decomposition~\cite{Rae08}, which uses a convex combination of trees. Although these algorithms achieve a better approximation ratio of $O(\log k)$, constructing the decomposition takes $\Omega(m^2)$ time. Our flow sparsifier improves on this quadratic dependence on $m$ for all of the above problems while retaining $\operatorname{polylog}(k)$ competitive ratios and approximation ratios.

\paragraph{Technical Contribution and Parallel Flow Sparsifiers.} 
Our algorithm is conceptually simple and follows the MWU paradigm. Our main insight and technical contribution is a new implementation of the MWU oracle: we show that \emph{reweighted} approximate Schur complements can, on \emph{average}, act as competitive flow sparsifiers with $O(\log^{2.5} k)$ quality. 
A key tool we develop for this purpose is to show that electrical flow \emph{localizes} on Schur complements and their spectral approximations.
Intuitively, localization guarantees that the average length of electrical flow paths is small.
Prior to our work, this phenomenon had been studied only for routing on $G$ itself, where recent work~\cite{Schild:2018aa,Gurel-Gurevich:2026aa} shows that electrical flow localizes with $O(\log n)$ loss. 
We extend these guarantees to Schur complements and their spectral approximations, where we show that electrical flow localizes with $O(\log^{1.5} k)$ loss. Crucially, the loss depends only on the number of terminals $k$.
Schur complements also offer a useful worst-case guarantee within the MWU framework: the known gap between $\ell_2$- and $\ell_\infty$-type problems bounds  the congestion of routing a Schur complement back into $G$ by $O(\sqrt{m})$. This bounds the number of MWU iterations by $O(\sqrt{m})$.

This sublinear iteration count also leads to a work-efficient, low-depth parallel algorithm for constructing flow sparsifiers. At a high level, each MWU iteration requires computing an approximate Schur complement, which can be done in $\tO(m)$ work and $\tO(1)$ parallel depth by combining the parallel approximate Cholesky Laplacian solver of~\textcite{SZ23parallellaplacian} with the parallel spectral algorithm of~\textcite{BZ26parallelspectral}.

\begin{restatable}{corollary}{parallel} 
\label{cor:parallel}
Given a capacitated, undirected graph $G$ with capacity ratio $\mc U$, and a $k$-sized terminal set $S \subset V(G)$, there is a randomized parallel algorithm that computes a flow sparsifier $H$ of $G$ on the terminals $S$ with quality $O(\log^{2.5} k)$ in $\tO(m^{3/2} \log \mc U)$ work and $\tO(\sqrt{m} \log \mc U)$ depth, with high probability.
\end{restatable}

\section{Related Work}
Vertex sparsification has been studied extensively across scientific disciplines, often under different names. We review the work most closely related to our results, focusing on flow and cut sparsifiers, applications of vertex sparsification across computational models, and sparsification results for a special class of graphs.

\paragraph*{Flow Sparsifiers.} We begin with flow sparsifiers without Steiner vertices, the setting of this paper, where $V(H)=S$. \textcite{LM10sparsify} established the existence of flow sparsifiers with quality $O(\log k/\log\log k)$ and gave a polynomial-time construction of a $O(\log^2 k / \log \log k)$ quality sparsifier. Subsequently, three independent works by \textcite{CLLM10}, \textcite{EGKRTT10vertex}, and \textcite{MM10vertexlb} gave polynomial-time algorithms for $O(\log k / \log \log k)$ quality sparsifiers.

There is an ongoing quest for understanding the trade-off between quality and size when the sparsifier may contain additional nonterminal vertices, known as \emph{Steiner vertices}. For graphs with edge capacities at least $1$, \textcite{Chu12} constructed $O(1)$-quality flow sparsifiers of size $C^{O(\log\log C)}$, where $C$ is the total capacity of edges incident to the terminals in $S$. \textcite{AGK14} obtained $(1+\epsilon)$-quality flow sparsifiers of size $\operatorname{poly}(k/\epsilon)$ for quasi-bipartite graphs, in which the nonterminals form an independent set. More recently, \textcite{DKV24} used tools from polyhedral geometry to construct \emph{exact} flow sparsifiers, with quality $1$, for quasi-bipartite graphs.

On the lower-bound side, \textcite{MM10vertexlb} established the best-known quality lower bound of $\Omega(\sqrt{\log k/\log\log k})$ for sparsifiers without Steiner vertices. \textcite{KM23} showed that exact flow sparsifiers can require arbitrarily many vertices even for graphs with only six terminals. \textcite{CT24} extended this size lower bound to $(1+\epsilon)$-quality sparsifiers for some fixed constant $\epsilon>0$, under the restriction that the sparsifiers are \emph{contraction-based}: they are obtained by partitioning the vertex set and contracting each part into a supernode. Finally, \textcite{CTY26} proved a quality lower bound of $\Omega((\log k)^{0.3})$ for contraction-based flow sparsifiers, even when $k \cdot 2^{(\log k)^{\Omega(1)}}$ additional Steiner vertices are allowed.

\paragraph*{Cut Sparsifiers.} A closely related notion is that of a \emph{cut sparsifier}. Given a graph $G$ and a terminal set $S \subseteq V(G)$, a graph $H$ containing $S$ is a cut sparsifier of quality $\alpha \geq 1$ if, for every bipartition $(A,S\setminus A)$ of the terminals, the minimum cut value separating $A$ from $S\setminus A$ in $H$ approximates the corresponding value in $G$ within a factor $\alpha$. Every flow sparsifier of quality $\alpha$ is also a cut sparsifier of the same quality. The converse need not hold with the same quality, but the flow-cut gap of \textcite{AR98} guarantees that a cut sparsifier of quality $\alpha$ is a flow sparsifier of quality $O(\alpha\log k)$.

\textcite{HKNR98} established that every graph admits an exact cut sparsifier with at most $2^{2^k}$ vertices, while a lower bound of $2^{\Omega(k)}$ is known in the worst case~\cite{KR14, KR13, KPZ19}. When no Steiner vertices are allowed, i.e., $V(H)=S$, the best-known upper bound on quality is $O(\log k/\log\log k)$, matching that for flow sparsifiers. Stronger guarantees are available for restricted graph families. For unit-capacity graphs in which every terminal has degree $1$, \textcite{Chu12} obtained $O(1)$-quality cut sparsifiers of size $O(k^3)$, while \textcite{KW12} obtained exact cut sparsifiers of the same size. More recently, \textcite{CT25} constructed $(1+\epsilon)$-quality cut sparsifiers of size $\tO(k/\epsilon^{O(1)})$ for planar graphs.

\paragraph*{Vertex Sparsification in Dynamic and Distributed Algorithms.} Beyond the static sequential setting, vertex sparsifiers have become an important tool in dynamic and distributed graph algorithms. In dynamic algorithms, they combine naturally with graph decompositions~\cite{GHP17,GHP18,KMG24}, data structures that support efficient promotion of nonterminals to terminals~\cite{DGGP19,GLP21,}, and tree-based sparsifier constructions~\cite{GRST21,BCKLMGS24,FGH21,CPW21,GHKMZ26} albeit at the cost of additional logarithmic factors in the number of vertices. Notable applications include dynamic approximate all-pairs minimum cuts in general graphs~\cite{GRST21,GHKMZ26} and dynamic all-pairs $(1+\epsilon)$-approximate shortest paths in planar graphs with subpolynomial query and update times~\cite{FGPG24}. Related techniques have also yielded a near-linear-time algorithm for minimum-cost flow in planar graphs~\cite{DGGLSPY25}.

In the distributed setting, Schur complements, which preserve electrical flows among terminals, are an important building block of a nearly optimal algorithm for solving Laplacian linear systems in the CONGEST model~\cite{FGLPSY21}. The algorithm specifically uses \emph{minor}-based Schur complements, whose preservation of graph structure\footnote{For example, minor operations preserve planarity and interact naturally with graph embeddings.} plays a central role in its distributed implementation.

Vertex sparsification has also been studied in other settings. Recent examples include flow and cut sparsifiers for special graph classes, such as trees~\cite{GR16}, planar graphs~\cite{KR20,KPZ19,GHP20,CT25}, and quasi-bipartite graphs~\cite{DKV24,CT25}, as well as sparsifiers that preserve connectivity up to a prescribed threshold and their data structure extensions~\cite{CDKLL21,Liu23}.

\section{Technical Overview}
As a scaffold for understanding our main technical contribution, namely that \emph{electrical flow localizes on approximate Schur complements}, we give a quick overview of why this statement leads to efficient flow sparsifier constructions. We refer the reader to \Cref{sec:mwu_overview} later in this section for a longer overview of how this construction works, and how it differs from prior work.

Our goal in this paper is as follows: given an uncapacitated graph $G$ and a terminal set $\terminalset \subseteq V(G)$ of size $k$, we want to construct a capacitated graph $H^*$ on the terminal set such that the following two properties hold for any multicommodity demand $\mcdemand$ on the terminal set:
\begin{itemize}
    \item If $\mcdemand$ can be routed with congestion $1$ in $G$, it can be routed with congestion $1$ in $H^*$, and
    \item If $\mcdemand$ can be routed with congestion $1$ in $H^*$, it can be routed with congestion $q$ in $G$.
\end{itemize}

This requires specifying four objects: the edges of the graph $H^*$, the capacities on $E(H^*)$, a map of how to transfer flows on $G$ to ones on $H^*$ (which we refer to as embedding $G$ into $H^*$), and vice versa.
We build the graph $H^*$ iteratively, by combining $\tO(\sqrt{m})$ graphs on the terminal set $S$. Each such graph is obtained as a solution to the following average-congestion minimization problem:
\[
\min_{H \in \mathcal H} \sum_{e \in G} p_e \cdot \cong_{H \to G}(e)
\]
for some weights $\pp$ on the edges of $G$, where $\mathcal H$ is the space of all graphs into which $G$ embeds with congestion $1$, and $\bcong_{H \to G}$ is the congestion of the reverse embedding from $G$ to $H$.

For each fixed $\pp$, we produce a graph $H$ as a solution to the minimization problem as follows: the edge set of $H$ will be the Schur complement of $G_\cc$ onto $\terminalset$, where $G_\cc$ is the graph $G$ equipped with conductances $\cc$ (and these conductances will depend on $\pp$). The forward embedding of $G_\cc$ into $H$ and the reverse embedding of $H$ into $G_\cc$ will both be given by the electrical embedding maps. The capacities on $H$ will be set to equal the load of the forward embedding, so that the electrical embedding certifies congestion $1$. The quality of the sparsifier thus reduces to bounding the congestion of the reverse embedding. The Multiplicative Weights Update framework guarantees that if we can solve the above average-congestion problem with quality $O(\log^{2.5} k)$ for any set of weights $\pp$, then, in $\tO(\sqrt{m})$ iterations, one obtains a flow sparsifier with quality $O(\log^{2.5} k)$.

Since we only have a single set of conductances per iteration, we refer to $G_\cc$ as just $G$. The load of the forward embedding determines the capacities on $H$. We will show in the next subsection that the load can be written (after a specific normalization which we will explain shortly) as $ \bar{\Pi}_{G \to H} \, \one$ for a particular matrix $\Pi_{G \to H}$. If one wants to embed $H$ with unit-capacities back into $G$, the load is then given by the reverse embedding load vector $\bar{\Pi}_{H \to G} \, \one$ (which is similarly normalized). Since we are embedding a capacitated $H$ back into $G$, we replace unit-capacities $\one$ in the above expression with the actual capacities $ \bar{\Pi}_{G \to H} \, \one$  to get that $\bcong_{H \to G}$ is actually $\bar{\Pi}_{H \to G} \bar{\Pi}_{G \to H} \, \one$. 
Since the minimization problem takes the average of this with respect to $\pp$, the problem can be written as
\[
\min_{H \in \mc H} \inprod{\bar{\Pi}_{H \to G}\tp \pp \, , \, \bar{\Pi}_{G \to H} \, \one }
=
\min_{H \in \mc H} \inprod{\bar{\Pi}_{H \to G}\tp \sqrt{\pp} \, , \, \bar{\Pi}_{G \to H} \, \sqrt{\pp} }
.
\]
If we apply Cauchy-Schwarz to this inner product, we can reduce the problem to bounding the $\ell_2$-norm of the two matrices $\bar{\Pi}_{G \to H}$ and $\bar{\Pi}_{H \to G}$. A spectral norm bound on these two matrices is exactly the statement of localization. Since we want each iteration of our algorithm to run in $\tO(m)$ time, we use a spectral approximation $\apx H$ to the exact Schur complement $H$.

\subsection{The Electrical Embeddings and the Localization Bound}
\label{subsec:overview-localization-maps}

For this discussion, let $H$ be the exact Schur complement of $G$ onto $S\subseteq V(G)$ consisting of $k=|S|$ terminals (see \Cref{def:Schur-complement}).
We use $\Htil$ for a graph on $S$ satisfying
\[
    \kappa^{-1}L_H\preccurlyeq L_{\Htil}\preccurlyeq\kappa L_H,
\]
where $\kappa\geq1$ is a constant, and call $\Htil$ an approximate Schur complement of $H$.

Our main result shows that electrical embeddings between $G$ and $\Htil$ localize with loss $\polylog(k)$.
As seen earlier, localization controls the average-congestion bound of electrical routing on approximate Schur complements.
We first discuss the routings involved in further detail.

We define two natural electrical embeddings; one projects a flow that is normalized (in a sense we explain in the next part) onto $S$ and routes it in $\Htil$; the other takes a flow normalized on $S$ and routes it in $G$.
Write $\Pi_{G\to\Htil}$ and $\Pi_{\Htil\to G}$ for these maps, and use an overbar for entrywise absolute values.
Our main theorem gives (see \Cref{thm:one-way-heat})
\begin{equation} \label{eq:mappings}
    \left\|\overbar\Pi_{G\to\Htil}\right\|_2
    \leq O\bigl(\sqrt{\kappa}\,\log^{3/2}k\bigr)
    \qquad \text{and} \qquad
    \left\|\overbar\Pi_{\Htil\to G}\right\|_2
    \leq O\bigl(\sqrt{\kappa}\,\log k\bigr).
\end{equation}

The absolute values are essential here.
When several demands corresponding to different flows are routed, their contributions to congestion must be counted even if they use the same edge in opposite directions.
Mapping to or from $\Htil$ adds another level of difficulty as $\Htil$ can structurally be diffrent from the exact Schur complement $H$.

For the exact Schur complement (i.e., when $\Htil = H$), our techniques guarantee a localization loss of $O(\log k)$ for both mappings.
This generalizes the prior bound of $O(\log n)$ for the special case $H = G$ \cite{Gurel-Gurevich:2026aa} to the terminal setting.
Thus, for the approximate case, our analysis accommodates spectral approximation with an additional $\sqrt{\log k}$ loss in only one direction.

\paragraph{The role of normalization.}
As said above, our mappings $\Pi_{G\to\Htil}$ and $\Pi_{\Htil\to G}$ embed ``normalized'' flows between $G$ and $\Htil$.
Before defining the mappings, we first discuss what a normalized flow is and why using it is necessary to obtain the bounds in \Cref{eq:mappings}.

In the electrical flow problem, we aim to minimize the energy $\sum_{e\in E(G)}f(e)^2/c_G(e)$ needed to route the demand $\dd = B_G\tp \ff$ where $B_G$ is the incidence matrix of $G$.
Formally, we solve the problem
\[
    \min_{B_G\tp\ff=\dd}\ff\tp C_G^{-1}\ff
    =\min_{B_G\tp\ff=\dd}\sum_{e\in E(G)}\frac{f(e)^2}{c_G(e)}.
\]
The normalized version of flow $\ff$ is 
\(
    \ff^N\coloneq C_G^{-1/2}\ff
\) (see \Cref{def:normalized-flow}).
Geometrically, this changes the sets of flows with equal electrical energy from ellipsoids into spheres as the energy becomes $\sum_{e\in E(G)}f(e)^2/c_G(e) = \|\ff^N\|_2^2$.
In normalized coordinates, the electrical flow problem then solves
\[
    \min_{D_G\tp\ff^N=\dd}\|\ff^N\|_2^2,
\]
where $D_G\coloneq C_G^{1/2}B_G$ is the weighted incidence matrix of $G$ (see \Cref{def:DG}).

Intuitively, normalization removes the dependence on conductance scaling, which is necessary even when there are only two terminals. As an example, consider graph $G$ with $\ell$ internally disjoint paths $u-w_i-v$, each with unit conductances, with $S=\{u,v\}$.
Let $\Htil = \Schur(G,S)$ be the exact Schur complement of $G$ on $S$, which is a single edge $uv$ of conductance $\ell/2$.
If every path is oriented from $u$ to $v$, the map from ordinary flows on the $2\ell$ edges to the flow on this one edge is the row $\Psi_{G \to \Htil} = (1/2,\ldots,1/2)$, whose norm is $ \|\overbar \Psi_{G \to \Htil} \|_2 = \sqrt{\ell/2} = \Theta(\sqrt{|V(G)|})$.
Thus, a bound in ordinary flow mapping can grow with the size of $G$.
On the other hand, \Cref{thm:one-way-heat} guarantees that for the normalized mapping, $\| \overbar\Pi_{G\to\Htil} \|_2^2 = O(1) $ as $k=2$.

\paragraph{Defining the embeddings.}
The weighted incidence matrix $D_G\coloneq C_G^{1/2}B_G$ gives a convenient way to write our maps.
As an operator, $D_G$ takes voltages on $V(G)$ to normalized electrical flows on $E(G)$, while $D_G\tp$ takes normalized flows to their demands on $V(G)$ (see \Cref{def:DG,rmk:DG-operator}).
We use the analogous notation for $H$ and $\Htil$.

To pass between $V(G)$ and $S$, 
we use the Schur projection $\P_{G\to S}$ and the harmonic extension $\P_{G\to S}\tp$.
The projection takes a demand on $V(G)$ to the corresponding demand on $S$ after eliminating $V(G)\setminus S$.
In the other direction, harmonic extension keeps the prescribed voltages on $S$ and assigns voltages to the remaining vertices so that their net demand is zero (see \Cref{def:maps,rmk:harmonicity}). 

The forward map $\Pi_{G\to\Htil}$ first obtains the demand of an input normalized flow, projects it onto $S$, and computes its electrical routing in $\Htil$.
The reverse map $\Pi_{\Htil\to G}$ first obtains a demand on $S$ and computes its voltages in the exact Schur complement $H$.
Extending these voltages harmonically gives the desired electrical routing in $G$ (see \Cref{clm:}).
Thus, the two maps are
\[
    \Pi_{G\to\Htil}
    \coloneq D_{\Htil}L_{\Htil}\pinv\P_{G\to S}D_G\tp
    \qquad
    \text{and}
    \qquad
    \Pi_{\Htil\to G}
    \coloneq D_G\P_{G\to S}\tp L_H\pinv D_{\Htil}\tp.
\]
Note that the first matrix performs a Laplacian solve on $\Htil$, while the second performs a solve on $H$.
This is the reason behind the bound difference in \Cref{eq:mappings}.

\subsection{Electrical Flows from Heat Transfer}
\label{subsec:overview-localization-heat}

To prove our localization bounds of \Cref{eq:mappings}, our starting point is to view an electrical flow as the accumulated heat transferred during a heat diffusion process.
We now discuss heat diffusion in further detail.

\paragraph{Temperature, heat capacity, and energy.}
Let $\TT_t$ be the temperature vector on $V(G)$ at time $t$.
For every vertex $v\in V(G)$, the value $T_t(v)$ is measured relative to a fixed reference temperature $\Tref$  (see \Cref{def:temperature}).
Thus, $T_t(v)<0$ means $T_t(v)<\Tref$ at time $t$.

We assign a heat capacity $\mu(v)>0$ to each vertex.
Intuitively, this is the energy needed to increase the temperature of $v$ by one unit.
We write $\mumu$ for the heat capacity vector on $V(G)$, set $M=\diag(\mumu)$, and normalize the capacities so that $\one\tp \mumu = 1$ (see \Cref{def:heat-capacity}).

The energy of a vertex, measured relative to the same reference temperature $\Tref$, is $q_t(v)=\mu(v)T_t(v)$.
Consequently, the energy vector on $V(G)$ is $\qq_t=M\TT_t$ (see \Cref{def:energy}).
Moreover, an initial energy $q_0(v)$ gives temperature $T_0(v)=q_0(v)/\mu(v)$.
By definition, for the same energy change, a vertex with smaller heat capacity experiences a larger temperature change.

\paragraph{Heat Diffusion.}
We initially set the temperatures at the vertices to be $\TT_0$, inducing the intital energy $\qq_0 = M\TT_0$, and let the graph evolve in isolation.
There is no further interaction with the outside world; energy can only move between vertices through the edges of $G$.
It moves from hotter vertices to cooler vertices, with the conductance of an edge determining how readily it crosses that edge.
For an oriented edge $uv\in E(G)$, the heat flow is defined as
\begin{equation}
\label{eq:overview-localization-heat-flow}
    J_t(uv)=c_G(uv)\Bigl(T_t(u)-T_t(v)\Bigr),
\end{equation}
which is the energy transferred from $u$ to $v$ per unit time.
In vector form, $\JJ_t=C_GB_G\TT_t$, and its normalized version is $\JJ_t^N=D_G\TT_t$.
Thus, $D_G$ has the same interpretation in the heat setting, with temperatures taking the place of voltages (see \Cref{def:heat-flow,rmk:DG-operator}).

At each vertex, the change in stored energy equals the incoming heat minus the outgoing heat.
This balance gives Fourier's equation (see \Cref{def:Fourier}) as
\begin{equation}
\label{eq:overview-localization-fourier}
    M\frac{d}{dt}\TT_t=-L_G\TT_t.
\end{equation}
For each edge, the temperature difference between its endpoints and its conductance determine the transfer rate, while the heat capacities on the vertices determine how much that transfer changes the temperatures.
The Fourier's equation solves to
\begin{equation}
\label{eq:overview-localization-temperature}
    \TT_t=e^{-tM^{-1}L_G}\TT_0,
\end{equation}
which is the unique solution to \Cref{eq:overview-localization-fourier} (see \Cref{def:heat-propagator,rmk:unique}).

See \Cref{sec:heat-example} for a two-vertex example of heat transfer and \Cref{fig:overview-localization-heat} for its illustration.

We write $\rr_t=-\frac{d}{dt}\qq_t$ for the net energy outflow rates, so $\rr_t=D_G\tp\JJ_t^N$ (see \Cref{def:heat-demand-rate,rmk:rate-Fourier}), which interprets $D_G\tp$ as the operator that projects normalized heat flow to net energy outflow rates.
The vector $\rr_t$ can be viewed as the heat equivalent of demand.

Although individual vertices gain or lose energy, the total energy is conserved, and eventually, the temperatures become equal.
Since the heat capacities sum to one, the stationary temperature on every vertex is
\[
    T_{\infty}
    =\sum_{v\in V(G)}\mu(v)T_{\infty}
    =\sum_{v\in V(G)}q_0(v).
\]
i.e., $T_{\infty}$ on every vertex equals the total initial energy (see \Cref{cor:energy-conservation} and Item~4 of \Cref{clm:heat-kernel-properties}).

\paragraph{From accumulated heat to electrical flow.}
The heat kernel $H_t$ is the operator that takes an initial energy $\qq_0$ and returns the temperatures $\TT_t$ (see \Cref{def:heat-kernel}).
i.e., we have $\TT_t=H_t\qq_0$.

The heat kernel representation relates the steady-state electrical routing to heat transfer over time (see \Cref{lem:heat-kernel}) by
\begin{align} \label{eq:overview-localization-integral}
    \Pi_{G\to\Htil}
    &=D_{\Htil}L_{\Htil}\pinv\P_{G\to S}D_G\tp
      =\int_0^\infty D_{\Htil}H_t\P_{G\to S}D_G\tp\,\diff t
\end{align}
for $H_t$ as the heat kernel of $\Htil$, and
\begin{align} \label{eq:overview-G}
    \Pi_{\Htil\to G}
    &=D_G\P_{G\to S}\tp L_H\pinv D_{\Htil}\tp
      =\int_0^\infty D_G\P_{G\to S}\tp H_t D_{\Htil}\tp\,\diff t
\end{align}
for $H_t$ as the heat kernel of $H$.

To provide intuition and explain how we obtain the localization bounds, from now on, we focus on the forward map $\Pi_{G\to\Htil}$.

Consider the forward map $\Pi_{G\to\Htil}$ applied to a normalized flow $\ff_G^N$ on $E(G)$.
The operator $D_G\tp$ extracts its vertex demand, and $\P_{G\to S}$ projects this demand onto the terminals, giving the terminal demand $\dd_S=\P_{G\to S}D_G\tp\ff_G^N$ (see \Cref{rmk:DG-operator,def:maps}).
The electrical interpretation of \Cref{eq:overview-localization-integral} is that $\Pi_{G\to\Htil}$ routes $\dd_S$ in $\Htil$, producing the normalized electrical flow $\ff_{\Htil}^N$.

For the heat interpretation, take $\qq_0=\dd_S$ as the initial energy on $S$.
At a fixed time $t$, an infinitesimal change $\diff\qq_0$ in the initial energy induces a change $\diff\TT_t= H_t\diff\qq_0$ in the terminal temperatures and hence a change $\diff\JJ_t^N=D_{\Htil}\diff\TT_t$ in the normalized heat current (see \Cref{obs:heat-kernel,def:heat-flow}).
For the initial energy $\dd_S$, the current at time $t$ is $\JJ_t^N=D_{\Htil} H_t\dd_S$, so the normalized heat transferred during time $[t,t+\diff t]$ is $\JJ_t^N\,\diff t$ (see \Cref{rmk:Q-infinitesimal}).
Integrating this tranfer over time gives the net normalized heat transferred along each edge of $\Htil$ as the temperatures equilibrate.
\Cref{eq:overview-localization-integral} states that this accumulated transfer equals $\ff_{\Htil}^N$ edge by edge.

The two-vertex example in \Cref{sec:heat-example} illustrates this relation in \Cref{fig:overview-localization-heat-kernel-integral}.

An important observation is that the left-hand sides of \Cref{eq:overview-localization-integral,eq:overview-G} do not depend on $\mumu$; changing the heat capacities changes the temperatures and the speed of diffusion in the heat setting, but the accumulated heat transfer stays the same.
This gives us the freedom to choose $\mumu$ based on the unit vectors $\xx$ and $\yy$ (which we introduce shortly in the next part) whose interaction we want to bound.
Once chosen, the heat capacities stay fixed throughout the evolution.

\paragraph{Reducing to simple heat pulses.}
For $v\in S$, let $\bb_v$ be the standard basis vector at $v$.
Then $\hh_{s,v}=H_s\bb_v$ is the temperature at time $s$ after placing one unit of energy at $v$ and zero elsewhere (see \Cref{def:htv}).
We call this a unit-energy pulse.
Each pulse is nonnegative and retains total energy one (see Items~1 and~3 of \Cref{clm:heat-kernel-properties}).

We decompose the kernel into responses to individual pulses.
To do so, we use the property $H_{2s}=H_sMH_s$ (see Item~2 of \Cref{clm:heat-kernel-properties}).
Intuitively, this expresses that, to obtain the temperature $\TT_{2s}$ at time $2s$, we can first obtain the intermediate temperatures $\TT_s$, convert them back to energies $M\TT_s$, and then let the system evolve with these energies for another $s$ units of time.
Since $M$ is diagonal, we can write the pulse decomposition as
\[
    H_sMH_s
    =\sum_{v\in S}\mu(v)H_s\bb_v\bb_v\tp H_s
    =\sum_{v\in S}\mu(v)\hh_{s,v}\hh_{s,v}\tp,
\]
where the second equality uses the symmetric property of $H_s$ (see \Cref{rmk:Ht-symmetric}).

To see what this buys us, fix nonnegative unit vectors $\xx$ on $E(\Htil)$ and $\yy$ on $E(G)$.
Bounding $\xx\tp\overbar\Pi_{G\to\Htil}\yy$ for every such pair controls the desired norm $\| \overbar\Pi_{G\to\Htil} \|_2$ (see \Cref{eq:norm-extended-G} in \Cref{subsec:mapping-intuition}).
Using \Cref{eq:overview-localization-integral}, the pulse decomposition bounds the above quantity by
\begin{equation}
\label{eq:overview-localization-pulses}
\begin{split}
    \xx\tp\overbar\Pi_{G\to\Htil}\yy
    &\leq 2 \int_0^\infty
     \xx\tp  \left|D_{\Htil}H_sMH_s\P_{G\to S}D_G\tp\right|\yy  \diff s 
    \\
    &\leq2\sum_{v\in S}\mu(v)\int_0^\infty
       \xx\tp\left|D_{\Htil}\hh_{s,v}\hh_{s,v}\tp\P_{G\to S}D_G\tp\right|\yy\,\diff s
    \\
    &=2\sum_{v\in S}\mu(v)\int_0^\infty
       \Bigl(\xx\tp|D_{\Htil}\hh_{s,v}|\Bigr)
       \Bigl(\yy\tp|D_G\P_{G\to S}\tp \hh_{s,v}|\Bigr)\,\diff s.
\end{split}
\end{equation}
The first factor in the last integral measures the pulse's normalized heat flow on $E(\Htil)$, weighted by $\xx$.
The second measures the normalized flow on $E(G)$ after extending the same temperatures harmonically, weighted by $\yy$.
Thus, both factors can be studied through the same nonnegative pulse on the terminal set (as discussed in more detail in the proof of \Cref{thm:one-way-heat}).
We call these terms the \emph{weighted normalized flows}.
The remaining challenge is to control how much the product of these weighted normalized flows accumulate over time.

\subsection{Potential and Its Dissipation}
\label{subsec:overview-localization-dissipation}

The heat representation of \Cref{eq:overview-localization-pulses} alone does not give a localization bound; heat diffusion may take a long time, and a bound that simply integrates a uniform estimate on the heat transfer would depend on how quickly the graph approaches equilibrium.
We instead relate this value to the decrease of a potential.
This gives a finite bound on the accumulated contribution independent of the convergence time to the stationary state.
The main issues are to make this potential depend only on $k$ when the heat diffuses in $G$, and to handle the difference between the graphs $H$ and $\Htil$.

\paragraph{A finite potential budget.}
Consider a nonnegative initial energy vector on $S$ with total energy one.
Nonnegativity and conservation of energy imply that $\qq_t=M\TT_t$ remains a probability distribution (see Items~1 and~3 of \Cref{clm:heat-kernel-properties}).
At the stationary state, all vertices have the same temperature $T_{\infty}$.
Since the heat capacities sum to one, we have
\[
    1=\sum_{u\in S}\mu(u)T_{\infty}
    =T_{\infty}\sum_{u\in S}\mu(u)=T_{\infty}.
\]
Thus, the stationary temperature is $1$, and the stationary energy at a vertex $u$ is $q_{\infty}(u)=\mu(u)$.\footnote{In the preceding subsections, we set $\qq_0=\dd$ to relate heat transfer to electrical flow. Since an electrical demand vector satisfies $\one\tp\dd=0$, the total initial energy in that setting was $\one\tp\qq_0=0$. We now consider heat evolutions whose total initial energy is not zero. Thus, their initial energy vectors are not themselves electrical demand vectors.}

We measure the deviation of the current energy distribution $\qq_t$ from its stationary distribution $\mumu$ using the \emph{Kullback--Leibler divergence} (see \Cref{def:relative-entropy}),
\[
    \KL(\qq_t\|\mumu)
    \coloneq\sum_{u\in S}q_t(u)\log\frac{q_t(u)}{\mu(u)},
\]
with the convention $0\log0=0$.
This quantity is nonnegative and equals zero exactly when $\qq_t=\mumu$ (see \Cref{rmk:potential}).
Since our flow estimates involve temperatures, it is useful to define our potential $\Phi_{\mumu}(\TT_t)$ in terms of $\TT_t$.
Substituting $q_t(u)=\mu(u)T_t(u)$ gives
\[
    \KL(\qq_t\|\mumu)
    =\sum_{u\in S}\mu(u)T_t(u)
        \log\frac{\mu(u)T_t(u)}{\mu(u)}
    =\sum_{u\in S}\mu(u)T_t(u)\log T_t(u)
    \coloneq \Phi_{\mumu}(\TT_t).
\]
As heat diffuses, the potential decreases and converges to zero (see \Cref{rmk:relative-entropy-dissipation} and the proof of \Cref{lem:integrated-dissipation}).
We measure its rate of decrease by the potential dissipation (see \Cref{def:relative-entropy-dissipation})
\[
    \Ical_{\Htil}(\TT_t)
    \coloneq -\frac{d}{dt}\Phi_{\mumu}(\TT_t).
\]

A unit-energy pulse at $v$ starts with all its energy at one terminal with temperature $\hh_{s,v}=H_s\bb_v$ at time $s$.
Its initial potential is then $\log\left(1/\mu(v)\right)$, and this is exactly the total potential it can dissipate before reaching equilibrium (see \Cref{lem:integrated-dissipation}), i.e.,
\begin{equation}
\label{eq:overview-localization-pulse-dissipation}
    \int_0^\infty\Ical_{\Htil}(\hh_{s,v})\,\diff s
    =\log\frac1{\mu(v)}.
\end{equation}

\paragraph{Choosing the heat capacities.}
We choose the heat capacities $\mumu$ as a function of $\xx$ and $\yy$ so that each weighted normalized flow in \Cref{eq:overview-localization-pulses} is at most a constant times the corresponding potential dissipation.
We also require a uniform lower bound on the heat capacities to control the temperature of a unit pulse, since placing one unit of energy at $v$ gives an initial temperature of $1/\mu(v)$ there, which could make the initial potential $\log\left(1/\mu(v)\right)$ arbitrarily large.

We define $\mumu$ as follows.
For $\xx$, distribute each squared edge weight $x(e)^2$ equally between its two endpoints in $S$, giving a probability distribution $\alphaalpha$.
For $\yy$, do the same on $V(G)$, giving a distribution $\nunu$, and project it onto $S$ to obtain $\betabeta=\P_{G\to S}\nunu$.
The projection preserves nonnegativity and total mass (see \Cref{lem:entropy-bound}).
We choose $\mumu\coloneq\left(\alphaalpha+\betabeta+\one/k\right)/{3}$ (see \Cref{lem:spectral-entropy}). 
The first two terms ensure that the weighted normalized flows can be bounded by dissipation.
The uniform term gives every terminal heat capacity at least $1/(3k)$, so all temperatures in a unit-energy pulse are at most $3k$.

\paragraph{Putting it together.}
Together with the heat capacity choice above, we bound the first weighted normalized flow in \Cref{eq:overview-localization-pulses} by dissipation on $\Htil$, and the second by dissipation on $H$.
i.e., we show that (see \Cref{lem:entropy-bound})
\begin{align*}
    \Bigl(\xx\tp|D_{\Htil}\hh_{s,v}|\Bigr)^2 & = O\left( \Ical_{\Htil}(\hh_{s,v}) \right) \\
    \Bigl(\yy\tp|D_G\P_{G\to S}\tp \hh_{s,v}|\Bigr)^2 & = O\left( \Ical_{H}(\hh_{s,v}) \right).
\end{align*}
Note that for the first dissipation, the pulse evolves on $\Htil$, but for the second, the pulse evolves on $H$.
So we must compare the latter quantity to dissipation on $\Htil$.
This is where the spectral guarantee needs additional work; we further show that (see \Cref{lem:spectral-entropy})
\[
    \Ical_{H}(\hh_{s,v}) = O\left( \kappa \log k \right) \Ical_{\Htil}(\hh_{s,v}) .
\]

We now substitute these estimates into \Cref{eq:overview-localization-pulses} and integrate the dissipation of each pulse.
By \Cref{eq:overview-localization-pulse-dissipation}, we have
\begin{align*}
    \xx\tp\overbar\Pi_{G\to\Htil}\yy
    &\leq O\Bigl(\sqrt{\kappa\log k}\Bigr)
        \sum_{v\in S}\mu(v)
        \int_0^\infty\Ical_{\Htil}(\hh_{s,v})\,\diff s
    \\
    &=O\Bigl(\sqrt{\kappa\log k}\Bigr)
        \sum_{v\in S}\mu(v)\log\frac1{\mu(v)}
    \\
    &\leq O\Bigl(\sqrt{\kappa}\,\log^{3/2}k\Bigr),
\end{align*}
where the last inequality follows from the well-known Shannon entropy bound (see \Cref{lem:Shannon-entropy-bound}).

For the reverse embedding $\Pi_{\Htil \to G}$, we use heat diffusion on the exact Schur complement $H$ instead of $\Htil$ (see \Cref{eq:overview-G}).
The harmonic extension term is then already controlled by dissipations on $H$ and $G$.
The remaining flow on $E(\Htil)$ can be bounded through quadratic energy before applying spectral approximation, thus avoiding the logarithmic cost of comparing two dissipation functionals between $H$ and $\Htil$ (see Item~3 of \Cref{lem:entropy-bound} and its proof).
Overall, it incurs only $O(\sqrt{\kappa})$ in the product of flow magnitudes, giving the reverse bound of $O(\sqrt{\kappa}\log k)$ after averaging the potential budgets.

Further discussion of the definitions and an overview of the techniques is provided in \Cref{subsec:heat-transfer,subsec:mapping-intuition,subsec:technique-overview}.

\subsection{Flow Sparsifier Guarantee from MWU}
\label{sec:mwu_overview}

We now give an overview of prior approaches to obtaining $\polylog(k)$-quality flow sparsifiers, and discuss the changes that speed up our algorithm. We discuss these in the language of the Multiplicative Weights Update (MWU) framework, and focus on the simpler uncapacitated setting. Given an uncapacitated graph $G$ and a terminal set $\terminalset \subseteq V(G)$ of size $k$, recall from the beginning of this section that the goal is to construct a capacitated graph $H$ on the terminal set such that the following two properties hold for any multicommodity demand $\mcdemand$ on the terminal set:
\begin{itemize}
    \item If $\mcdemand$ can be routed with congestion $1$ in $G$, it can be routed with congestion $1$ in $H$, and
    \item If $\mcdemand$ can be routed with congestion $1$ in $H$, it can be routed with congestion $q$ in $G$.
\end{itemize}

We do this by constructing four objects: the edge set of the graph $H$, capacities on $E(H)$, a map of how to transfer flows on $G$ to ones on $H$ (which we refer to as embedding $G$ into $H$), and vice versa.
Since we are free to choose capacities on $H$, the first criterion above can be satisfied fairly easily, as we can set capacities on $H$ large enough to allow $G$ to embed into it with congestion $1$.
We restrict ourselves to searching over the class of graphs which satisfy this embedding property, which we denote as $\mc H$.
So our main focus is on embedding $H$ back into $G$ with low congestion.

As we will discuss in further detail in \Cref{sec:embeddings}, given a graph $H$, there is a single worst-case multicommodity demand which certifies its quality.
This demand can be routed with congestion $1$ in $H$, so bounding the quality of the sparsifier reduces to bounding the congestion of our embedding of this demand in $G$. We denote this congestion as $\bcong_{H \to G}$, which leads to an optimization problem with a pleasingly simple formulation.
\[
q = \min_{H \in \mc H} \max_e \cong_{H \to G} (e)
\]
We relax this to the following LP over the variables $q$ and $\{\lambda_H\}$.\footnote{This is an infinite-dimensional LP, but we only deal with a finite support, so we will never need to write down this LP and only deal with it implicitly.}

\begin{equation*}%
\begin{array}{@{}ll@{}rl}
 \text{min}  &  q &  &   \\[0.1cm]
 \text{s.t.}  & \forall e \quad  \quad &   \sum_{H} \nolimits \lambda_H \cdot \cong_{H \to G}(e) &\leq q \\[0.2cm]
  & &  \sum_{H} \nolimits \lambda_H & = 1  \\[0.2cm]
  & \forall H \in \mc H \quad \quad &  \lambda_H & \geq 0\,.
\end{array}
\end{equation*}

While an integral solution immediately gives a single graph $H$ with quality $q$, one can show that a fractional solution can be converted to an integral solution of the same quality.
MWU iteratively builds a fractional solution by repeatedly finding a graph $H$ with low ``average'' congestion $\sum_e p_e \cong_{H \to G}(e) \le \polylog(k)$ with respect to some weights $p_e$ on the edges, where the weights are adjusted after each iteration. 
Specifically, the weights are increased on edges with high congestion, so as to dissuade future sparsifiers from using this edge in their embeddings.\footnote{Conceptually, these weights come from the dual of the LP above, as discussed in further detail in \Cref{sec:mwu}.}

To prove that the fractional solution leads to a flow sparsifier, the MWU algorithm needs to iterate for as many rounds as the maximum value that $\max_e \cong_{H \to G} (e)$ might attain in any round, which we call the ``worst-case'' congestion of the embedding.

To sum up, the MWU algorithm discussed above has two parameters. First, the best bound one can prove on the average congestion $\sum_e p_e \cong_{H \to G}(e)$, which bounds the quality of the sparsifier returned. Next, the best bound one can prove on the worst-case congestion, which bounds the number of iterations of the algorithm. We also care about how long each iteration takes to run, which we will return to in a minute.

With this framework in hand, what do earlier techniques achieve?
For 0-extension-based and tree-based routings, there are constructions which guarantee a $\polylog(k)$ bound on the average congestion~\cite{CKR04,FHRT03,GNR10}. These also have an $\Omega(m)$ bound on the worst-case congestion.
Since each iteration takes $\Omega(m)$ time, this leads to an $\Omega(m^2)$ runtime barrier for tree-based approaches to vertex flow sparsification. 
Can this barrier be broken?

One approach to improve on the iteration complexity of MWU is to use electrical routings. This line of work, situated in the Laplacian paradigm, has led to runtime speedups for fundamental problems such as single-commodity flows~\cite{CKMST11}, multicommodity flows~\cite{KMP12}, bipartite matchings~\cite{Mad13}, and oblivious routings~\cite{GHR24itcs}.
At a high-level, the improvement boils down to electrical flows being $\ell_2$ minimizers. Since vertex sparsification is an $\ell_\infty$-minimization problem, the $\ell_2 \to \ell_\infty$ gap being $\sqrt{m}$ brings the iteration complexity down from $\Omega(m)$ to $O(\sqrt{m})$.

While this high-level picture for the iteration count is clean, one still needs to find an electrical network with low average congestion. The ingredients required to solve the average congestion bound for 0-extension-based approaches were given by \textcite{CKR04} and \textcite{FHRT03}. These can be used in a black-box manner as in the presentation by \textcite{EGKRTT10vertex}.
We prove the average-guarantee from scratch by showing localization of electrical flows on Schur complements, as discussed in the previous subsections.

As a technical aside, while prior approaches embed optimally in one direction and pay an $O(\log k/\log \log k)$ (or $O(\log k)$) cost in the average congestion for the other embedding, our approach pays twice in the localization factor since we use localization for both embeddings independently. Thus, a bound of $\Lambda$ on localization leads to a $\Lambda^2$-quality flow sparsifier. Working out the details, such an oracle would give an $\tO(\sqrt{m})$ iteration algorithm that returns an $O(\log^2 k)$-quality sparsifier.

We have, however, so far ignored the issue of how long each iteration takes. While the number of iterations has indeed reduced to $\tO(\sqrt{m})$, each iteration computes a Schur complement, which could take $\Omega(n^2)$ time for dense Schur complements, even when $G$ is sparse. To beat the $\Omega(m^2)$ barrier of flow sparsification, we would prefer to only spend $\tO(m)$ time per iteration. This forces us to compute approximate Schur complements.

This leads to an even more involved technical analysis, since localization does not immediately play well with spectral approximations. Even in the toy setting where $\terminalset = V(G)$, it is not known from prior work if electrical flow localizes on spectral approximations. We show, as an interesting corollary of our application, that this is indeed true.
While one could prove a localization statement for Schur complements and spectral sparsifiers separately and chain them together, this loses another quadratic loss in quality. So we consider both together, and obtain an $O(\log^{1.5} k)$ localization result for the forward embedding of $G$ into $H$ and $O(\log k)$ for the reverse embedding. The $\sqrt{\log k}$ loss in quality is due to technical reasons. This leads to a $O(\log^{2.5} k)$-quality flow sparsifier.

Finally, we also need to approximate the capacities on the approximate Schur complements, and the congestions of the embedding of $H$ into $G$. Na\"ively, this requires computing each embedding which could take $\Omega(m |E(H)|)$ time. We estimate all routings approximately which allows estimating all capacities and congestions in $\tO(m)$ time. For this, we use matrix sketching~\cite{Ind06sketch} to estimate $\ell_1$ norms of vectors as in prior work~\cite{Sch18spanning,GHR24itcs}. The analysis of how sketching error interacts with Laplacian solver errors, which then interacts with the approximate Schur complement error, turns out to be involved and intricate.

\section{Preliminaries}
\paragraph*{Notation.}
The probability simplex is given by $\Delta^m = \{ \xx \in \R^m \mid x_i \ge 0  \ \forall i,\ \sum x_i = 1 \}$.

\paragraph*{Vectors and Matrices.}
We denote by $\one$ the all-ones vector. For any vector $\xx$, we denote by $X = \diag(\xx)$ the diagonal matrix with $x_i$ on the diagonals. We use $\chichi_i$ to denote the vector with a $1$ at index $i$ and $0$ everywhere else.
For any matrix $M$, we denote by $\bar{M}$ the entrywise absolute value matrix of $M$. We say $\xx \le \yy$ for vectors $\xx, \yy \in \R^d$ if $x_i \le y_i$ for all $i \in [d]$, and use $\xx/\yy$ to denote the entrywise quotient vector with entries $x_i/y_i$.

\subsection{Graphs}

\paragraph*{Graphs.}
We work on finite connected undirected graphs $G$ on vertex set $V(G)$ and edge set $E(G)$ that have capacities $\uu(G) \in \R^{E(G)}_{>0}$ and conductances $\cc(G) \in \R^{E(G)}_{>0}$ on the edges.
We use $n = |V(G)|$ and $m = |E(G)|$. The edge set is allowed to have parallel edges, but no self-loops.

\paragraph{Capacities and Conductances.}
We sometimes consider graphs without capacities or conductances, in which case $\uu(G) = \one$ or $\cc(G) = \one$ respectively. To simplify notation, we sometimes use $\uu_G$ and $\cc_G$ to refer to the same objects. We denote $U_G = \diag(\uu(G))$ and $C_G = \diag(\cc(G))$. We also use $u_{\min} = \min_{e \in E(G)} u_G(e)$, $u_{\max} = \max_{e \in E(G)} u_G(e)$, and $\mc U = u_{\max}/u_{\min}$.

\paragraph*{Terminal Set.}
Given a graph $G$,
we have a subset of vertices $\terminalset \subseteq V$ that we call the \emph{terminal set} with $|\terminalset|=k$. We use $H$ to denote graphs on the terminal set, and have $k \ge 2$.

\paragraph*{Incidence Matrix.}
Given an undirected graph $G$, choose an arbitrary orientation of the edges and let $B_G$ be the $m \times n$ unweighted incidence matrix of $G$. Denote by $\bb_e\tp$ the row of $B_G$ corresponding to edge $e$. Then for the edge $e = v \to w$, we have $\bb_e = \chichi_v - \chichi_w$ for $\chichi_v \in \R^n$ being the indicator vector of vertex $v$.

\paragraph*{Laplacian.}
The Laplacian of a graph $G$ with conductances $\cc(G)$ is given by the $n \times n$ matrix $L_G = B_G\tp C_G B_G$. The pseudoinverse of the Laplacian is denoted by $L_G\pinv$.
We also use the block matrix representation of $L_G$ for a terminal set $\terminalset \subseteq V(G)$ (with $U = V(G) \setminus \terminalset$), given by
\[
L_G =
\begin{pmatrix}
L_{SS} & L_{SU} \\
L_{US} & L_{UU}
\end{pmatrix}.
\]

\paragraph*{Combination of Graphs.}
Given two capacitated graphs $G_1$ and $G_2$ on the same vertex set, with edge sets and capacities $E_1$, $E_2$, $\uu_1$, and $\uu_2$ respectively, for any $\lambdalambda \in \R_{\ge 0}^2$, the graph $G_\lambdalambda $ is constructed on the same vertex set with $E_\lambdalambda = E_1 \cup E_2$, and setting the edge capacities to be $u_\lambdalambda(e) = \lambda_1 u_1(e) + \lambda_2 u_2(e)$, with $u_i(e) = 0$ for edges that do not exist in graph $G_i$. For edges that are common between the two graphs, we orient them the same way for their incidence matrices.

\subsection{Flows}

\paragraph*{Single commodity.}
A single commodity \emph{demand} is a vector $\dd \in \R^n$ satisfying $\one\tp \dd = 0$.
A single commodity \emph{flow} on a graph $G$ is a vector $\ff \in \mathbb{R}^{m}$, assigning a value to each oriented edge.
We say that a flow $\ff$ \emph{routes} a demand $\dd$ if $B_G\tp \ff = \dd$.

\paragraph*{Multicommodity.}
A multicommodity \emph{demand} is a matrix $\mcdemand \in \R^{n \times a}$ with $\one\tp \mcdemand=\zero$, i.e., every column of $\mcdemand$ is a single commodity demand vector.
A multicommodity \emph{flow} is a matrix $\mcflow \in \R^{m \times a}$ with each column a flow. We say $\mcflow$ routes $\mcdemand$ if $B_G\tp \mcflow = \mcdemand$.

\paragraph*{Load and Congestion.}
The load and congestion of a multicommodity flow $\mcflow$ are given by
\[
\bload(\mcflow) = \bar{\mcflow}\, \one
\quad\text{and}\quad
\bcong(\mcflow) = \frac{\bload(\mcflow)}{\uu_G}
\]
where both vectors are in $\R^{E(G)}$ and the quotient is taken entry-wise.
We take absolute values in $\mcflow$ since we do not want to allow cancellations of flow across different commodities. We also let
\[
\load_e(\mcflow) = \chichi_e \tp \bload(\mcflow)
\quad\text{and}\quad
\cong_e(\mcflow) = \chichi_e \tp \bcong(\mcflow)
\]
For a fixed demand, we say that the load of that demand is the minimum of the worst load on any edge for any flow that satisfies that demand.
\[
\load(\mcdemand) = \min_{\mcflow: \mcflow \text{ routes } \mcdemand} \| \bload(\mcflow) \|_\infty
\quad\text{and}\quad
\cong(\mcdemand) = \min_{\mcflow: \mcflow \text{ routes } \mcdemand} \|  \bcong(\mcflow) \|_\infty
\]

\paragraph*{Terminal Demands.}
For a set of vertices $\terminalset \subseteq V$, we say that a multicommodity demand $\mcdemand$ is an $\terminalset$-multicommodity demand if there is no demand on non-terminals, i.e., all rows corresponding to the vertices $V(G) \setminus \terminalset$ are the zero vector.

\paragraph*{Flow Embeddings.}
For capacitated graphs $G$ and $H$, we say that $H$ $q$-embeds into $G$ for terminals $\terminalset \subseteq V(H) \cap V(G)$ if all $\terminalset$-multicommodity demands that can be routed in $H$ with congestion $1$ can also be routed in $G$ with congestion $q$, and is denoted by $H \embedsinto{q}_\terminalset G$. Since the terminal set is always $\terminalset$ throughout this paper, we drop the $\terminalset$ from the notation and use $H \embedsinto{q} G$.

\paragraph*{Flow Sparsifiers.}
For capacitated graphs $G$ and $H$, we say that $H$ is a $q$-flow sparsifier of $G$ for $\terminalset \subseteq V(H) \cap V(G)$ if $G \embedsinto{1} H$ and $H \embedsinto{q} G$.
In this paper, we only consider sparsifiers whose vertex set is exactly equal to the terminal set, so we have $V(H) = \terminalset$.

\subsection{Electrical Flow}

\paragraph{Electrical Routing.}
For a graph $G$ with conductances $\cc(G)$, the electrical routing operator is given by $C_G B_G L_G\pinv$, which maps a demand vector to the electrical flow that satisfies that demand.

\paragraph*{Schur Complement onto $\terminalset$.}
For a graph $G$ with conductances $\cc(G)$ and a terminal set $\terminalset \subseteq V(G)$, the exact Schur complement of $G$ onto $\terminalset$ is the graph $\Schur(G, \terminalset)$ whose Laplacian is given by
\[
L_{\Schur(G, \terminalset)} := L_{SS} - L_{SU} L_{UU}\inv  L_{US}
\]
where $U = V(G) \setminus \terminalset$ are the non-terminal vertices.
Thus, $$E(\Schur(G, S)) = \left\{ (u, v) \in \terminalset^2 \mid L_{\Schur(G, \terminalset)}(u, v) < 0 \right\}$$ and the conductance of edge $f = (u,v)$ is given by $c_{\Schur(G, \terminalset)}(f) = - L_{\Schur(G, \terminalset)}(u, v)$.

\paragraph*{Demand Projections between $G$ and $H$.}
For graphs $G$ and $H$ with conductances $\cc(G)$ and $\cc(H)$ where $V(H) = \terminalset \subseteq V(G)$, we have mappings that convert demands on one graph to a demand on the vertex set of the other graph. Formally, the maps are
\begin{align*}
\P_{H \to V(G)} &:=
\begin{pmatrix}
I_\terminalset\\0
\end{pmatrix}
\in \R^{V(G) \times V(H)}
, \\
\P_{G \to V(H)} &:=
\begin{pmatrix}
I_\terminalset &
- L_{SU} L_{UU}\inv
\end{pmatrix}
\in \R^{V(H) \times V(G)}
.
\end{align*}

\begin{fact}
\label{fac:demandProjection}
The operators satisfy $\P_{G \to V(H)} \cdot \P_{H \to V(G)} = I_{V(H)}$ and $\one_{V(H)}\tp \P_{G \to V(H)} = \one_{V(G)}\tp$.
\end{fact}

We sometimes refer to these as Schur projections.
Both projections satisfy the following property: when $H = \Schur(G, \terminalset)$, potentials are preserved (upto additive factors of the $\one$ vector) on $V(H)$ for routing any demand.

\paragraph{Harmonic Extension of Potentials between $G$ and $H$.}
For graphs $G$ and $H$ with conductances, where $V(H) = \terminalset \subseteq V(G)$, the transpose of the demand projection maps can be viewed as an operator that extends/restricts the potentials on one graph to potentials on the other graph.

\paragraph*{Projected Demand.}
Given graphs $G$ and $H$ with $V(H) = \terminalset \subseteq V$, and any demand $\mcdemand_G$ on $G$, define the \emph{projected demand on $H$} as
\[
    \mcdemand_H := \P_{G \to V(H)} \cdot \mcdemand_G.
\]
For the all-edge demand $B_G\tp$ on $G$, this gives projected demand $\P_{G \to V(H)} B_G\tp$ on $H$.
In the other direction, given any demand $\mcdemand_H$ on $H$, the \emph{projected demand on $G$} is
\[
\mcdemand_G := \P_{H \to V(G)} \cdot \mcdemand_H
\]
which extends the demand vector with zeros in the non-terminal coordinates $U = V \setminus \terminalset$.

\paragraph{Convert Arbitrary Vectors into Demands.}
Since demands always satisfy $\one\tp \dd = 0$, we define the map \textsc{Center} that converts an arbitrary vector to a demand by removing the mean of the vector. For any $\xx \in \R^k$, we define $\textsc{Center}(\xx) = \xx - (\one_k\tp \xx/k) \one_k$.

\subsection{Approximations}

\paragraph*{Spectral Approximations.}
Given two graphs $G$ and $G'$ with conductances on the same vertex set, we say $L_G \preceq \kappa \cdot L_{G'}$ if for all $\xx \in \R^n$, it holds that $\xx\tp L_G \xx \le \kappa \cdot \xx\tp L_{G'} \xx$. We say that $G$ and $G'$ $\kappa$-spectrally approximate each other, denote $G \approx_\kappa G'$, if $\kappa\inv L_{G'} \preceq L_G \preceq \kappa L_{G'}$.

We wish to find approximate Schur complements since computing exact ones is slow. There exists the following algorithm for computing approximate Schur complements.

\begin{restatable}[\cite{DKP17}]{lemma}{SchurApprox}
\label{lem:SchurApprox}
Given a graph $G$ with conductances $\cc(G)$, a terminal set $\terminalset \subseteq V$, an accuracy parameter $\kappa \in (1, 1.5)$, and a failure probability $\delta \in (1/\poly(n),1)$,
there exists an algorithm $\textsc{GetApproxSC}(G, \terminalset, \kappa, \delta)$ that, with probability $1-\delta$,
\begin{itemize}
    \item runs in $\tO(m + n \log^{-2}\kappa)$ time and,
    \item  returns a graph $H$ on $\terminalset$ such that $|E(H)| = O( k \log^{-2}(\kappa) \log (n/\delta) )$ and
\[
\kappa\inv \cdot L_{\Schur(G, \terminalset)} \preceq L_H \preceq \kappa \cdot L_{\Schur(G, \terminalset)}
.
\]
\end{itemize}
\end{restatable}

For approximately solving Laplacian systems, we use the following black-box result from Kyng and Sachdeva~\cite{KS16}.

\begin{restatable}{lemma}{LapSolve}
\label{lem:LapSolve}
Given a matrix $L \in \R^{n \times n}$ that is the Laplacian of a graph $G$, an accuracy parameter $\eta > 0$, a failure probability $\delta \in (1/\poly(n),1)$, and a vector $\bb \in \R^n$ with $\one \tp \bb = 0$, there is an algorithm $\textsc{LapSolve}(L, \bb, \eta, \delta)$ that, with probability $1-\delta$,
\begin{itemize}
    \item runs in $\tO(m \log (1/\eta'))$ time, and
    \item  returns an $\xx \perp \one$ such that
$
\|\xx - L\pinv \bb\|_L \le \eta' \cdot \|L\pinv \bb\|_{L}
$,
\end{itemize}
where $\|\xx\|_L = \sqrt{\xx\tp L \xx}$ is the norm induced by the Laplacian and $\eta' := \min (1/4, \eta)$.
\end{restatable}

We use the following approximate symmetric diagonally-dominant system solver by Koutis, Miller, and Peng~\cite{KMP11} to invert $L_{UU}$ fast.

\begin{restatable}[{\cite{KMP11}}]{lemma}{SDDSolve}
\label{lem:SDDSolve}
Given symmetric, positive definite,
and diagonally dominant matrix $A \in \R^{n \times n}$ with
$m := \operatorname{nnz}(A)$,
accuracy parameter $\eta > 0$,
failure probability $\delta \in (1/\poly(n), 1)$, and a vector $\bb \in \R^n$, there is an algorithm $\textsc{SDDSolve}(A, \bb, \eta, \delta)$ that, with probability $1-\delta$,
\begin{itemize}
    \item runs in $\tO(m \log (1/\eta'))$ time, and
    \item  returns an $\xx$ such that $
\|\xx - A\pinv \bb\|_A \le \eta' \cdot \|A\pinv \bb\|_{A}$,
\end{itemize}
where $\|\xx\|_A = \sqrt{\xx\tp A \xx}$ is the norm induced by the matrix $A$ and $\eta' := \min (1/4, \eta)$.
\end{restatable}

\paragraph*{Sketching.}
The following sketching result by Indyk~\cite[Theorem~3]{Ind06sketch}, was used by Schild~\cite[Theorem~9.13]{Sch18spanning} and Goranci et al.~\cite{GHR24itcs} in a similar context to speed up graph algorithms.

\begin{restatable}[\cite{Ind06sketch}]{theorem}{SketchApprox}
\label{thm:SketchApprox}
Given dimension $m \in \mathbb{Z}_{\ge 1}$, accuracy parameter $\epsilon \in (0, 1)$, and failure probability $\delta \in (0,1)$, 
there is a sketch matrix $Z = \textsc{SketchMatrix}(m, \eps, \delta) \in \R^{\ell \times m}$ consisting of Cauchy random variables, 
and an algorithm $\textsc{RecoverNorm}(\mathbf{s})$ for $\mathbf{s} \in \R^{\ell}$ which is simply the absolute median,
such that
\begin{itemize}
    \item $\ell = O(1/\epsilon^2 \cdot \log(1/\delta))$,
    \item \textsc{SketchMatrix} and \textsc{RecoverNorm} run in $O(\ell m)$ and $O(\ell)$ time respectively, and
    \item for every fixed $\vv \in \R^m$, with probability at least $1 - \delta$, we have the accuracy guarantee that $\abs{\textsc{RecoverNorm}(Z\vv) - \|\vv\|_1} \le \eps \cdot \|\vv\|_1$.
\end{itemize}
\end{restatable}

\section{Embeddings, Dominating Capacities, and Congestions}
\label{sec:embeddings}
Given a capacitated graph $G$, our goal in this paper is to construct flow sparsifiers on a subset of vertices $\terminalset \subseteq V(G)$. Recall that a flow sparsifier $H$ is a capacitated graph with a two-sided guarantee, namely
\[
G \embedsinto{1} H \embedsinto{q} G.
\]
We defer proofs to \Cref{sec:embeddingProofs}, and focus on embedding $G$ into $H$ for the moment. As a warm-up, consider the easy case of $\terminalset = V(G)$. The question we wish to answer is the following: For an uncapacitated graph $H$ with a fixed edge set, how large must we set capacities $\nunu$ on the edges of $H$, so as to have $G$ embed into $H_\nunu$ (which is $H$ with capacities $\nunu$) with quality $1$?\footnote{A reader who is familiar with this can skip to the definitions of the forward and reverse embedding directly.}

Embedding a graph into another is, at its core, a problem of finding replacement paths. Suppose, for every edge $e = (v,w)$ of $G$, we prescribe a replacement path $\mc P_{e}$ from $v$ to $w$ in $H$. For any flow that is sent along the edge $e$ in $G$, we instead use $\mc P_{e}$ to send the same flow in $H$.
Since the capacity of $e$ is $u_G(e)$, any multicommodity flow of congestion $1$ in $G$ can send at most $u_G(e)$ units of flow through $e$. Transferring this to $H$, at most $u_G(e)$ units of flow pass through the path $\mc P_e$, and this holds for any multicommodity demand in $G$ that can be routed with congestion $1$.

What is the flow along an edge $f$ in $H$ for this path routing? That is exactly the load
\[
\load(f) = \sum_{e \in E(G)} \sum_{f \in \mc P_e} u_G(e).
\]
Now, we claim that setting capacities $\nu(f) = \load(f)$ for every $f$ in $H$ suffices to show that $G \embedsinto{1} H_\nunu$ for the graph $H_\nunu$ being $H$ with capacities $\nunu$. Given any terminal multicommodity demand that can be routed in $G$ with congestion $1$, we route it in $H_\nunu$ by doing the following: take the optimal multicommodity flow in $G$ which routes this demand, and route each edge of this flow using $\mc P_e$. One can see that this results in a multicommodity flow in $H_\nunu$ that satisfies the same demand. The claim follows from the sequence of implications below.
\begin{align*}
&\text{multicommodity flow in $G$ is of congestion $1$} \\
\implies &\text{load on each edge $e$ of $G$ is at most $u_G(e)$} \\
\implies &\text{flow on each path $\mc P_e$ in $H$ is at most $u_G(e)$} \\
\implies &\text{load on each edge $f$ of $H$ is at most $\nu(f)$}
\end{align*}

Let us now generalize to the setting where the terminal set is a strict subset of all the vertices, $\terminalset \subsetneq V(G)$. We prescribe a projection map $\pi: V(G) \to V(H)$ that is identity on the terminal vertices. Now for an edge $(v, w)$ in $G$, we construct replacement paths $\mc P_e$ from $\pi(v)$ to $\pi(w)$. Note that these paths are prescribed only between pairs of vertices in $H$. Defining load exactly as earlier, and setting capacities to equal the load, the same sequence of implications shows that $G$ embeds into $H_\nunu$ with congestion $1$ in this setting as well.

There are two quantities here that can be fractionally allocated to reduce the load. First, instead of choosing a single replacement path, one can choose a fractional path that distributes the load more evenly across the edges. Formally, we choose a \emph{replacement flow} $\ff^e \in \R^{E(H)}$ that satisfies $B_H\tp \ff^e = \chichi_{\pi(v)} - \chichi_{\pi(w)}$ to embed an edge $e$ in $G$ into the graph $H$. Next, we can choose a fractional vertex assignment $\P: V(G) \to \Delta^{V(H)}$ that distributes a vertex $v$ in $G$ over multiple vertices in $H$.

In our paper, we choose the replacement flows using an electrical routing $C_H B_H L_H\pinv$, and the fractional vertex assignment is made using the demand projection operator\footnote{This is equivalent to performing a random walk starting at a vertex $v \in V(G)$ and choosing the first terminal vertex you hit.} $\P_{G \to V(H)}$. Since the demand of routing each edge $e$ in $G$ with capacity $u_G(e)$ can be written compactly as the multicommodity demand $B_G\tp U_G$, this gives the algebraic formulation below.

\paragraph*{Forward Embedding of $G$ into $H$.}
Given a capacitated graph $G$ and uncapacitated graph $H$, both with conductances, the forward electrical embedding of $G$ into $H$ is
\[
\E_{G \to H}
=
C_H B_H L_H\pinv
\P_{G \to V(H)}
B_G\tp U_G
.
\]
In words, this embedding takes the all-edge demand $B_G\tp U_G$ on $G$, then converts it to a demand on $V(H)$ using the demand projection operator. This demand is then solved on $H$ using the electrical routing operator $C_H B_H L_H \pinv$.

By the discussion above, we define the dominating capacities to be the load generated by the electrical embedding of $G$ into $H$.

\begin{definition}[Dominating Capacities]
\label{def:dominatingCapacities}
Given a capacitated graph $G$ and uncapacitated graph $H$, both with conductances, the dominating capacities $\nunu(G\to H) \in \R^{E(H)}_{>0}$ on $H$ are given by $ \nunu(G\to H) = \bar{\E}_{G \to H} \, \one$.
This gives the capacitated graph $H_\nunu$ which is $H$ along with capacities $\nunu$, where we use $\nunu$ as a shorthand for $\nunu(G \to H)$ when both graphs are clear from context. In particular, $H_\nunu$ retains the same edge set and conductances as $H$.
\end{definition}

We sometimes use $H(\nunu)$ to refer to $H_\nunu$ for notational convenience.
The fact that these capacities are large enough to certify the embeddability of $G$ into $H$ is clear from the above discussion, but is shown formally in the following lemma for completeness.

\begin{restatable}{lemma}{Gembeds}
\label{lem:Gembeds}
Given a capacitated graph $G$ and an uncapacitated graph $H$, both with conductances, it holds that $G \embedsinto{1} H_\nunu$ for dominating capacities $\nunu$.
\end{restatable}

We focus now on the second guarantee necessary to bound the quality of a flow sparsifier, namely the quality of embedding $H$ into $G$. This time, we do not have to define any capacities. All capacities have already been set, and we only need to figure out what the quality of the embedding is. The rest of the story follows exactly the same plot as in the previous embedding: we embed edges $f \in H$ into the graph $G$ using replacement paths $\mc P_f$, and the map $\pi: V(H) \to V(G)$ is just identity on the terminal set. Thus, we consider the all-edge demand $B_H\tp U_H$ (here, $U_H = \diag(\nunu)$ since the capacities were set by the forward embedding), extend it to a demand on $V(G)$ using $\P_{H \to V(G)}$ (this pads the demand with zeros on $V(G) \setminus \terminalset$), and then route it in $G$ using the electrical routing operator $C_G B_G L_G\pinv$.

\paragraph*{Reverse Embedding of $H$ into $G$.}
Given capacitated graphs $G$ and $H$ with conductances,
the reverse electrical embedding of $H$ into $G$ is given by
\[
\E_{H \to G}
=
C_G B_G L_G \pinv
P_{H \to V(G)}
B_H\tp U_H
\]
For the forward embedding, we had set capacities to equal the load to force unit congestion. Here, since both capacities were set in advance, we merely record the congestion as the load-to-capacity ratio on every edge, as shown next.

\paragraph*{Congestion Corresponding to the Reverse Embedding.}
Given capacitated graphs $G$ and $H$ with conductances, the congestion on $E(G)$ caused by the embedding $\E_{H \to G}$ is
\[
\first = U_G\inv\, \bar{\E}_{H \to G} \, \one \in \R^{E(G)}_{>0}.
\]

We formally show that this congestion is indeed an upper bound on the quality of the embedding.

\begin{restatable}{lemma}{congestionandquality}
\label{lem:congestionandquality}
Given capacitated graphs $G$ and $H$ with conductances, it holds that $H \embedsinto{q} G$ where $q = \| \first \|_\infty$.
\end{restatable}

Taken together, \Cref{lem:Gembeds} and \Cref{lem:congestionandquality} paint a full picture of the inner workings of each iteration of our algorithm. We assign conductances $\cc$ on $G$, compute the Schur complement of $G_\cc$ onto $\terminalset$, set dominating capacities $\nunu$ on this Schur complement graph, then estimate its quality as flow sparsifier by computing the congestions of its reverse embedding.

This, however, is still only a picture of \emph{one} iteration. The entire algorithm is composed of $T$ iterations, where we compute a different graph on the terminal set in each iteration. These graphs need to be combined into one flow sparsifier of a particular quality. This begs two questions.

First, if $G$ embeds into the graph from each iteration, does it embed into the final graph composed from all of these graphs? The answer is yes, as the following lemma shows.

\begin{restatable}{lemma}{convexembeds}
\label{lem:convexembeds}
For capacitated graphs $G$ and $H_1, \ldots, H_T$, if they satisfy $G \embedsinto{1} H_i$ for all $i$, then for any $\lambdalambda \in \Delta^T$, $G \embedsinto{1} H_\lambdalambda := \sum_{i=1}^T \lambda_i H_i$.
\end{restatable}

Next, our guarantee from the algorithm would be that the ``average'' congestion of all embeddings is low for every edge. The next lemma shows that this property transfers to the ``average'' graph.

\begin{restatable}{lemma}{convexsparsifies}
\label{lem:convexsparsifies}
Given capacitated graphs $G$ and $H_1, H_2, \ldots, H_T$ with conductances, if $\lambdalambda \in \Delta^T$ satisfies
\[
    \sum \lambda_i \cdot \cong_{H(i) \to G}(e) \le q \quad\text{ for all } e \in E(G),
\]
where the congestions are computed with respect to reverse embeddings $\E_i$ that satisfy $B_G \tp \E_i = \P_{H(i) \to V(G)} B_{H(i)} \tp U_i$,
then we have
\(
    H_\lambdalambda := \sum \lambda_i H_i \embedsinto{q} G.
\)
\end{restatable}

\section{MWU}
\label{sec:mwu}
In this section, we give an algorithm that runs in $\tO(m^{3/2} \log\, \mc U)$ time and computes an $O(\log^{2.5} k)$-flow sparsifier on terminal set $\terminalset$.
We resort to approximating various quantities to constrain the running time as detailed in \Cref{fig:apxOverview}, but ignoring that for a moment, the algorithm essentially solves an LP using the multiplicative weights update framework.
Our algorithm iteratively considers the graph $G$, equipped with different conductances $\cc \in \R^m_{>0}$ on its edges. 

We refer to this graph as $G_\cc$.
Each possible choice of conductances $\cc$ leads to a different Schur complement graph $\Schur(G_\cc, \terminalset)$ on the terminal set $\terminalset$.
We know from \Cref{lem:Gembeds} that the Schur complement when equipped with dominating capacities $\nunu(G_\cc \to \Schur(G_\cc, \terminalset))$, call it $H_{\nunu(\cc)}$, allows $G$ to embed into $H_{\nunu(\cc)}$. The quality of $H_{\nunu(\cc)}$ as a flow sparsifier of $G$ is given by the congestion of the reverse embedding of $H_{\nunu(\cc)}$ into $G$, as shown in \Cref{lem:congestionandquality}.

Our algorithm iteratively selects a graph from the space of all Schur complement graphs (with their corresponding dominating capacities) that arise from equipping $G$ with different conductances. Formally, consider searching over the space of Schur complements
\[
\mc H^0 = \left\{ H_{\nunu(\cc)} \mid H_{\nunu(\cc)} = \Schur(G_\cc, \terminalset) \text{ with dominating capacities } \nunu(\cc) \text{ for some } \cc \in \R^m_{>0} \right\}
\]
If we denote by $\bcong_{H(\nunu(\cc)) \to G}$ the congestion of the reverse embedding of $H_{\nunu(\cc)}$ back into $G$, the MWU framework solves the following LP over the variables $\{\lambda_\cc \mid \cc \in \R^m_{>0} \}$ and $q$.\footnote{Though this formulation has infinitely many variables, the algorithm ends up choosing a finite support, and we do not need to explicitly write down this LP.}
\begin{equation*}\label{ideallp}%
\begin{array}{@{}ll@{}rl}
 \text{min}  &  q &  &   \\[0.1cm]
 \text{s.t.}  & \forall e \quad  \quad &   \sum_{\cc} \nolimits \lambda_\cc \cdot \cong_{H({\nunu(\cc)})\to G}(e) &\leq q \\[0.2cm]
  & &  \sum_{\cc} \nolimits \lambda_\cc & = 1  \\[0.2cm]
  & \forall \cc \quad \quad &  \lambda_\cc & \geq 0\,.
\end{array}
\end{equation*}

While we want to find a single graph that is a good sparsifier, by \Cref{lem:convexembeds} and \Cref{lem:convexsparsifies}, it suffices to find a set of graphs $\{H_i\}$ such that the convex combination of the congestions of embedding all graphs $H_i$ back into $G$ is low.
Such a convex combination is obtained by producing a good set of primal variables $\{\lambda_\cc\}$.
Towards this goal, it is instructive to view the dual of this LP, which is the following LP on variables $\pp \in \Delta^m$.
\[
\max_{\pp \in \Delta^m} \min_{\cc} \sum_e p_e \cdot \cong_{H( \nunu(\cc) )\to G}(e).
\]

One can view this as an oracle problem: given as input a weighting over the edges of the graph (here, $\{p_e\}$), the goal is to return a single conductance $\cc$ such that the average congestion of routing $H_{\nunu(\cc)}$ back into $G$ is low, where the average is measured with respect to $\pp$. 

If we solve this oracle problem with quality $O(\log^{2.5} k)$, then for every set of dual variables $\pp$, we have shown that the optimal solution is upper bounded by $O(\log^{2.5} k)$.
Strong duality then shows the existence of primal variables $\{ \lambda_\cc \}$ that meet this bound.
Proving the desired bound on the oracle problem requires a localization theorem for Schur complements, which is discussed in \Cref{sec:localization-heat}.

\begin{algorithm2e}[t]
\SetAlgoLined
\DontPrintSemicolon
\caption{Algorithm to compute $O(\log^{2.5} k)$-approximate flow sparsifier.}
\label{alg:mwu}
\KwInput{Capacitated graph $G$, terminal set $\terminalset \subseteq V(G)$, failure probability $\delta \in (1/\poly(n), 1)$.}
\KwOutput{A flow sparsifier $H$ on $\terminalset$.}
Set Schur complement accuracy parameter  $\kappa \gets e^{1/4}$ \;
Set localization parameters $\Lambda_f \gets O(\sqrt{\kappa} \log^{1.5} k)$ and $\Lambda_r \gets O(\sqrt{\kappa} \log k)$ with constants from \Cref{thm:one-way-heat}\;
Set average and width parameters $\avgbound \gets 2\Lambda_f \Lambda_r$, $\rho \gets \sqrt{2\kappa m} \, \Lambda_f$\;
Set iteration count $T \gets \left\lceil\rho \log m / \avgbound \right\rceil$\;
Set per-iteration failure probability $\delta' \gets \delta/(6T)$\;
Initialize weights $w_e \iter 0 \leftarrow 1$ for all $e \in E$\;
\For{$t = 1, 2, \ldots, T$} {
    Set $p_e \iter t \leftarrow {w_e \iter{t-1}}/\, \|{\ww \iter{t-1}}\|_1$ for all $e \in E$\;
    Set $c_e \gets u_e^2 /(p_e \iter t + 1/m)$ for all $e \in E$\;
    Set $\apx H \gets \textsc{GetApproxSC}(G_\cc, \terminalset, \kappa, \delta')$  \algcomment{approx.~Schur Complement}
    Set $\apx \nunu \gets \textsc{GetApproxCapacities}(G_\cc, \apx H, \kappa, \delta')$ \algcomment{approx.~dom.~capacities on $\apx H$}
    Set $\bacong_{\apx H(\apx \nunu) \to G} \leftarrow \textsc{GetApproxCong}(G_\cc, \apx H (\apx \nunu), \delta')$ \algcomment{approx.~cong of $\E_{\apx H(\apx\nunu) \to G}$}
    Set $w_e \iter t \leftarrow w_e \iter {t-1} \cdot \left[ 1 + \frac{1}{\rho} \cdot \acong_{\apx H(\apx \nunu) \to G}(e) \right] $ for all $e \in E$\algcomment{update MWU weights}
    Set $\apx H_{\out} \iter t \gets \apx H (\apx \nunu)$ \algcomment{build output sparsifier.}
}
\Return{$\apx H_{\out} = T\inv \cdot \sum_{t} \apx H_{\out}\iter t$, merging parallel edges}
\end{algorithm2e}

Assuming we have such an oracle, it is utilized in the algorithmic framework of MWU to obtain the desired primal variables.
Starting with uniform weights $p_e = 1/m$,
each iteration of our algorithm returns a set of conductances $\cc$ on $G$ which certifies a solution to the oracle problem for the current choice of $\{p_e\}$ with quality $O(\log^{2.5} k)$.
The congestions $\bcong_{H( \nunu(\cc) ) \to G}$ are calculated for this graph, and this is used to update the weights $p_e$ for the next iteration.
Each iteration increases the weights on edges that are heavily used by the routing of that iteration, and the oracle problem is next solved with respect to the new weights. The oracle naturally tries to reduce the congestion on edges with high weight, since the weighted average is the quantity that needs to be minimized.

The guarantees of MWU show that iterating this for sufficiently long, and taking the convex combination of all sparsifiers returned by the algorithm, is an $O(\log^{2.5} k)$-quality flow sparsifier of $G$.
The number of iterations of the algorithm is bounded by the extent to which the inequality $\cong_{H( \nunu(\cc) ) \to G}(e) \le O(\log^{2.5} k)$ is violated in the oracle problem. In our case, this is $\tO(\sqrt{m})$. Together with a near-linear time oracle, this would lead to the desired runtime bound of $\tO(m^{3/2} \log \mc U)$.

\begin{figure}[!t]
\centering
\begin{tikzpicture}[
  every node/.style={font=\small},
  quantity/.style={inner sep=1.5pt},
  exact/.style={
    -{Latex[length=2.1mm]},
    line width=0.65pt
  },
  approx/.style={
    -{Latex[length=2.1mm]},
    line width=0.85pt,
    draw=red!70!black,
    decorate,
    decoration={
      snake,
      amplitude=0.55mm,
      segment length=4mm,
      post length=2mm
    }
  },
  explanation/.style={
    font=\scriptsize,
    align=center,
    text=black,
    fill=white,
    inner sep=2pt
  },
  approximate explanation/.style={
    explanation,
    text=red!70!black
  }
]
  \node[quantity] (Gc) at (0,0) {$G_\cc$};
  \node[quantity] (H) at (3.2,0) {$H$};
  \node[quantity] (Ht) at (3.2,-2)
    {$\widetilde H$};
  \node[quantity] (nu) at (6.8,-2) {$\nunu$};
  \node[quantity] (cnu) at (11.6,-2)
    {$\bcong_{\widetilde H(\nunu)\to G}$};
  \node[quantity] (tnu) at (6.8,-4)
    {$\widetilde\nunu$};
  \node[quantity] (ctnu) at (11.6,-4)
    {$\bcong_{\widetilde H(\widetilde\nunu)\to G}$};
  \node[quantity] (actnu) at (11.6,-6)
    {$\bacong_{\widetilde H(\widetilde\nunu)\to G}$};

  \draw[exact] (Gc) --
    node[explanation,above=2pt]
    {Schur Complement} (H);

  \draw[exact] (Ht) --
    node[explanation,above=2pt]
    {Dominating Capacities} (nu);

\draw[exact] (nu) --
  node[explanation, above=2pt] {Reverse Embedding}
  node[explanation, below=2pt] {Congestions} (cnu);

  \draw[exact] (tnu) -- (ctnu);

\draw[approx] (H) --
  node[approximate explanation, left=5pt]
  {Spectral\\Approximation} (Ht);

  \draw[approx] (nu) --
    node[approximate explanation,left=5pt]
    {Approximate\\Capacities} (tnu);

  \draw[approx] (ctnu) --
    node[approximate explanation,left=5pt]
    {Approximate\\Congestions} (actnu);

\end{tikzpicture}
\caption{An overview of the approximations used in a single iteration of \Cref{alg:mwu}. From $G_\cc$, an ideal algorithm would compute an exact Schur complement $H = \Schur(G_\cc, \terminalset)$. We approximate this spectrally with $\apx H$. From this, an ideal algorithm would compute dominating capacities $\nunu(G_\cc \to \apx H)$ and then its reverse embedding congestions $\bcong_{\apx H(\nunu) \to G}$. This is the ideal quantity that is bounded by \Cref{lem:mwuaverage,lem:mwuwidth}. We, however, approximate $\nunu$ with a $\apx \nunu$, and then further approximate the congestions of $\bcong_{\apx H(\apx \nunu) \to G}$ with $\bacong_{\apx H (\apx \nunu) \to G}$. The $\apx \nunu$\,s are the capacities of the sparsifiers returned by the algorithm, while the $\bacong$\,s determine the weight updates of MWU. Thus we need all three quantities on the right-most column in our analysis.}
\label{fig:apxOverview}
\end{figure}

Until now, we have discussed the ideal setting where we compute the Schur complement, its dominating capacities, and the congestions of the reverse embedding exactly.
If we wish to implement this, each iteration could take a long time to run. This standard implementation requires computing all edge-to-edge flows in each iteration, which leads to prohibitive runtimes of $\Omega(n^2)$. Since we want to perform each iteration in $\tO(m)$ time, we resort to approximations at all three levels.

\paragraph*{Approximate Schur Complements.}
State-of-the-art methods for computing an exact Schur complement take a prohibitive $\Omega(n^\omega)$ time.\footnote{$\omega$ here is the matrix multiplication exponent, currently $\le 2.26$~\cite{Shp26matmul}.} Further, the Schur complement graph could be dense even for sparse $G$, which would lead to $\Omega(n^2)$ running times even in the best case.
Thus, we compute approximate Schur complements instead of exact ones. This corresponds to considering the above LP where the space of sparsifiers we search over is expanded to the following set.
\[
\mathcal H^1 =  \{ \apx H_{\nunu} \mid \apx H_{\nunu} = \apx H \text{ with dom.~capacities } \nunu, \text{ where } \apx H \approx_{\kappa} \Schur(G_\cc, \terminalset) \text{ for some } \cc \in \R^m_{>0} \}
.
\]
Localization results on exact Schur complements do not transfer over to approximate Schur complements directly. One of our contributions in \Cref{sec:localization-heat} is showing that electrical flow localizes on spectral approximations as well.
Composing a localization statement on exact Schur complements with one on spectral approximations causes a quadratic loss in localization factor\footnote{Consider the case when all the graphs involved are $G$ itself.}, which would give us an $O(\log^2 k)$ guarantee for localization, and an $O(\log^4 k)$-quality flow sparsifier overall. The reason $\Lambda$ localization leads to $O(\Lambda^2)$ quality is because we have a forward and a reverse embedding, and we use localization in both directions. We directly work with localization of approximate Schur complements, and show a guarantee of $O(\log^{1.5} k)$ for the forward embedding and $O(\log k)$ for the reverse embedding in \Cref{sec:localization-heat}, which gives us an $O(\log^{2.5} k)$-quality sparsifier.

\begin{algorithm2e}[t]
\SetAlgoLined
\DontPrintSemicolon
\caption{\textsc{GetApproxCapacities}, to approximate dominating capacities $\nunu(G \to \apx H)$.}
\label{alg:apxCap}
\KwInput{Capacitated graph $G$ and uncapacitated graph $\apx H$ with conductances, approximation factor $\kappa > 0$, failure probability $\delta$.}
\KwOutput{Capacities on $E(\apx H)$.}
\tcc{Goal: calculate $\nu_f = c_{\apx H}(f) \, \|\bb_f\tp L_{\apx H}\pinv \P_{G \to \terminalset} B_G\tp U_G\|_1$ for all $f \in E(\apx H)$}
\tcc{We do this right-to-left by multiplying with a sketch matrix $Z$}
Set accuracy parameter $\eta_0 \gets u_{\min}(G) \cdot (16 n^{3/2} \cdot \sqrt{2 \|\cc_G\|_1 / c_{\min}(G)})\inv$\;
Set the Laplacians of $G$ and $\apx H$ as $L_G \gets B_G\tp C_G B_G$ and $L_{\apx H} \gets B_{\apx H}\tp C_{\apx H} B_{\apx H}$\;
Set $Z \gets \textsc{SketchMatrix}(m, 1/8, \delta/(2|E(\apx H)|))$ with rows $\ZZ \iter i$\;
Set $\ell \gets $ number of rows of $Z$\;
Set per-solve failure probability $\delta' = \delta/(4\ell)$\;
Set interior vertices $U \gets V \setminus \terminalset$\;
\For{$i \in [\ell]$}{
Set $\dd \gets B_G\tp U_G {\ZZ\iter i}\tp$\;
Represent it as $\dd = (\dd_\terminalset, \dd_U)$ \algcomment{next two lines compute $\P_{G \to S}$ and center it}
Set $\apx \phiphi_U \gets \textsc{SDDSolve}(L_{UU}, \dd_U, \eta_\phi, \delta')$ where $\eta_\phi \gets \eta_0 / \| \dd_U \|_2$\;
Set $\yy \gets \textsc{Center}(\dd_S - L_{SU} \apx \phiphi_U)$\;
Set $\apx \psipsi \gets \textsc{LapSolve}(L_{\apx H}, \yy, \eta_\psi, \delta')$ where $\eta_\psi \gets \eta_0 / (\kappa \|\yy\|_2) $\;
Set $\apx \PsiPsi \iter i = \apx \psipsi$\;
} 
\tcc{The $4/3$ below converts a two-sided approximation guarantee into a one-sided one.}
Set $\apx \nu_f \gets 4/3 \cdot c_{\apx H}(f) \cdot \textsc{RecoverNorm}(\apx \Psi \tp \bb_f)$ for all $f \in E(\apx H)$ where $\apx \Psi = [\apx \PsiPsi \iter 1, \ldots, \apx \PsiPsi \iter \ell]$\;
\textbf{Return} $\apx\nunu$\;
\end{algorithm2e}

\paragraph*{Approximate Dominating Capacities.}
Next, we need to compute the dominating capacities $\nunu$ on $\apx H$. A na\"ive way of doing this is by calculating, for each edge $f$ in $\apx H$, the load induced on that edge by routing all edges of $G$. This computation would take $\Omega(m|E(\apx H)|)$ time. Instead, we consider the matrix formulation of the capacity vector and use matrix sketching as in prior work~\cite{Sch18spanning,GHR24itcs} to speed up this computation.
We guarantee that the capacities $\apx \nunu$ are a $2$-flow sparsifier of the graph with exact dominating capacities.
Thus the final LP that we solve operates over the following space of sparsifiers:
\[
    \mathcal H^2 =  \{ \apx H_{\apx \nunu} \mid \apx H_{ \nunu} \embedsinto{1} \apx H_{\apx\nunu} \embedsinto{2} \apx H_{\nunu} \text{ for some } \apx H_{\nunu} \in \mathcal H^1 \}
    .
\]
The crucial lemma is the following.
\begin{restatable}{lemma}{apxCap}
\label{lem:apxCap}
Given a capacitated graph $G$ and an uncapacitated graph $\apx H$, both with conductances satisfying $ {\apx H} \approx_\kappa {\Schur(G, \terminalset)}$ for an accuracy parameter $\kappa > 1$, and a failure probability $\delta \in (0,1)$, let $\nunu$ be the corresponding dominating capacities on $\apx H$. Then, with probability $1-\delta$, \Cref{alg:apxCap} returns approximate capacities $\apx \nunu$ on $E(\apx H)$ such that
\[
    \nunu \le \apx \nunu \le 2 \nunu.
\]
In particular, $\apx H (\apx \nunu)$ is a $2$-flow sparsifier of $\apx H (\nunu)$.
\end{restatable}

\begin{algorithm2e}[t]
\SetAlgoLined
\DontPrintSemicolon
\caption{\textsc{GetApproxCong}, an algorithm to compute approximate congestions.}
\label{alg:apxCong}
\KwInput{Capacitated graphs $G$ and $\apx H$ with conductances, failure probability $\delta$.}
\KwOutput{Approximations to the congestion of electrically routing $\apx H$ into $G$.}
\tcc{Goal: calculate $\cong_{\apx H \to G}(e) = c_G(e) \, \|\bb_e\tp L_{G}\pinv \P_{\apx H \to V(G)} B_{\apx H}\tp U_{\apx H}\|_1 / u_G(e)$ for all $e \in G$}
\tcc{we do this right-to-left by multiplying with a sketch matrix $Z$}
Set accuracy parameter $\eta_0 \gets u_{\min}(G) \cdot (16 n^{3/2} \cdot \sqrt{2 \|\cc_G\|_1 / c_{\min}(G)})\inv$\;
Set the Laplacian of $G$ as $L_G \gets B_G\tp C_G B_G$\;
Set $Z \gets \textsc{SketchMatrix}(|E(\apx H)|, 1/8, \delta/(2m))$ with $\ell$ rows of the form $\ZZ\iter i$\;
\For{$i \in [\ell]$}{
Set $\yy \gets \P_{\apx H \to V(G)} B_{\apx H}\tp U_{\apx H} {\ZZ \iter i}\tp$\;
Set $\apx \phiphi \gets \textsc{LapSolve}(L_G, \yy, \eta, \delta/(2\ell))$ where $\eta \gets 2 \eta_0 / \|\yy\|_2$\;
Set $\apx \PhiPhi \iter i \gets \apx \phiphi$\;
}
Set $\apx \Phi = (\apx \PhiPhi \iter 1, \ldots, \apx \PhiPhi \iter \ell)$\;
Set $\acong_{\apx H \to G}(e) \gets \frac{4}{3} \cdot \left[ \frac{c_G(e)}{u_G(e)} \cdot \textsc{RecoverNorm}( \apx \Phi \tp \bb_e ) + \frac{1}{8} \right]$ for all $e \in E(G)$\;
\textbf{Return} $\bacong_{\apx H \to G}$\;
\end{algorithm2e}

\paragraph{Approximate Congestions.}
Lastly, each MWU iteration requires the congestions on each edge $e$ of $G$ induced by the reverse embedding of $\apx H ({\apx \nunu})$ into $G$, which would take $\Omega(m |E(\apx H)|)$ time in the worst case. We approximate this with matrix sketching as well.
The extra additive term of 1 in the approximation below comes from the fact that we cannot lower bound the additive error by a small factor of the multiplicative error as in the case of capacities above. While this makes the analysis more tedious, it only increases the congestion by a constant additive factor, which does not affect our sparsifier guarantees.

\begin{restatable}{lemma}{apxCong}
\label{lem:apxCong}
Given capacitated graphs $G$ and $\apx H$ with conductances, and a failure probability $\delta \in (0, 1)$, let $\second$ be the exact congestions of the reverse embedding of $\apx H$ into $G$. Then, with probability $1 - \delta$, \Cref{alg:apxCong} returns approximate congestions $\third$ on $E(G)$ such that
\[
\second \le \third \le 2 \, \second + \one.
\]
\end{restatable}

\Cref{fig:apxOverview} shows how the approximations play out in one iteration of our algorithm. If all quantities are computed exactly, we get the average-congestion guarantee from localization, and the worst-case congestion guarantee from regularizing the conductances. Plugging this into a standard MWU analysis then gives the required sparsifier guarantee. We try to separate the role of approximations from the exact quantities in the analysis to keep their roles distinct.

\section{Proof of Correctness}
\label{sec:correctness}

Our goal in this section is to show the following theorem.

\begin{restatable}{theorem}{mwucorrectness}
\label{thm:mwucorrectness}
\Cref{alg:mwu} computes an $O(\log^{2.5} k)$ flow sparsifier of $G$ with high probability.
\end{restatable}

We defer the proofs of the following bounds on the average congestion, max congestion, and the approximation guarantee, and first show the theorem assuming they hold. Recall that $\Lambda_f = O( \sqrt{\kappa} \log^{1.5}k)$ and $\Lambda_r = O(\sqrt{\kappa} \log k)$ are the localization factors for the forward and reverse embeddings from \Cref{thm:one-way-heat}.

\begin{restatable}{lemma}{mwuaverage}
\label{lem:mwuaverage}
For any $\pp \in \Delta^m$, define $c_e = u_e^2/(p_e + 1/m)$. Any graph $\apx H$ that $\kappa$-spectrally approximates $\Schur(G_\cc, \terminalset)$ also satisfies
\[
\inprod{\pp \, , \, \bcong_{\apx H(\nunu) \to G}} \le \avgbound = 2 \Lambda_f \Lambda_r,
\]
where $\apx H(\nunu)$ is the graph $\apx H$ with dominating capacities $\nunu (G_\cc \to \apx H)$.
\end{restatable}

\begin{restatable}{lemma}{mwuwidth}
\label{lem:mwuwidth}
For any $\pp \in \Delta^m$, define $c_e = u_e^2/(p_e + 1/m)$. Any graph $\apx H$ that $\kappa$-spectrally approximates $\Schur(G_\cc, \terminalset)$ also satisfies
\[
\| \bcong_{\apx H(\nunu) \to G} \|_\infty \le \rho = \sqrt{2\kappa m} \, \Lambda_f = \tO(\sqrt{m}),
\] 
where $\apx H(\nunu)$ is the graph $\apx H$ with dominating capacities $\nunu (G_\cc \to \apx H)$.
\end{restatable}

\begin{restatable}{lemma}{mwuapproximations}
\label{lem:mwuapproximations}
Given a capacitated graph $G$ and an uncapacitated graph $\apx H$, both with conductances satisfying $\apx H \approx_\kappa \Schur(G, \terminalset)$ for an accuracy parameter $\kappa > 1$, and a failure probability $\delta \in (0, 1)$, with probability at least $1 - 2 \delta$, the approximate dominating capacities $\apx \nunu$ calculated by \Cref{alg:apxCap} and the approximate congestions $\apx \bcong$ calculated by \Cref{alg:apxCong} together satisfy
\[
\bcong_{\apx H(\nunu) \to G}
\le \bacong_{\apx H(\apx \nunu) \to G}
\le 4 \, \bcong_{\apx H(\nunu) \to G} + \one
.
\]
\end{restatable}

Once we have these, the analysis of the multiplicative weights update framework is standard. We give an upper bound on $\|\ww \iter t\|_1$ and a lower bound on $w_e \iter t$, and show that for large enough $T$, \Cref{thm:mwucorrectness} holds. We follow the structure of the proof as in Goranci et al.~\cite{GHR24itcs}. In what follows, we condition on the event that the approximation guarantees succeed, which holds with probability $1 - \delta$.

\begin{restatable}{lemma}{xub}
\label{lem:xub}
At the end of the algorithm, it holds that
\[
\|\ww \iter T\|_1 \le m \cdot \exp \left( \frac{T}{\rho} \cdot \left( 4 \avgbound + 1 \right) \right) .
\]
\end{restatable}
\begin{proof}
We show a bound on the per iteration progress of the potential function $\|\ww \iter t\|_1$.
Denoting the approximate Schur complement in iteration $t$ by $\apx H$ and the approximate dominating capacities by $\apx \nunu$,
\begin{align*}
\|\ww \iter t\|_1
&= \inprod{\ww \iter{t-1} \, , \, \one + \frac{1}{\rho} \cdot \bacong_{\apx H(\apx \nunu) \to G}} \\
&= \|\ww \iter{t-1}\|_1 +  \frac{1}{\rho} \cdot \inprod{\ww \iter{t-1} \, , \, \bacong_{\apx H(\apx \nunu) \to G}} \\
&= \|\ww \iter{t-1}\|_1 +  \frac{1}{\rho} \cdot \|\ww \iter{t-1}\|_1 \cdot \inprod{\pp \iter{t} \, , \, \bacong_{\apx H(\apx \nunu) \to G}} \tag{since $\pp\iter t  = \ww\iter{t-1} / \|\ww\iter{t-1}\|_1$} \\
&\le \|\ww \iter{t-1}\|_1 +  \frac{1}{\rho} \cdot \|\ww \iter{t-1}\|_1 \cdot \inprod{\pp \iter{t} \, , \, 4\, \bcong_{\apx H(\nunu) \to G} + \one } \tag{by \Cref{lem:mwuapproximations}} \\
&\le \| \ww \iter{t-1} \|_1  \cdot \left( 1 + \frac{1}{\rho} \cdot \left( 4 \, \avgbound + 1 \right) \right) \tag{by \Cref{lem:mwuaverage}} \\
&\le \| \ww \iter{t-1} \|_1  \cdot \exp \left( \frac{1}{\rho} \cdot \left( 4 \, \avgbound + 1 \right) \right).
\end{align*}
The lemma follows by noting that $\|\ww \iter 0\|_1 = m$.
\end{proof}

For bounding the weight of a single edge in an iteration $t$, we first consider the graph $\apx H(\nunu) \iter t$ in iteration $t$ that arises from having exact dominating capacities on $\apx H$. Then the exact capacity comparison graph is given by $\apx H^* = T\inv \cdot \sum_t \apx H(\nunu)\iter t$.
Since each of these graphs has congestion of the reverse embeddings given by $\bcong_{\apx H ( \nunu)\iter t \to G}$, the average congestion of reverse embedding $\apx H^*$ into $G$ is given by $\bcong_{\apx H^* \to G} = T\inv \sum_t \bcong_{\apx H(\nunu) \iter t \to G}$.

\begin{restatable}{lemma}{xlb}
\label{lem:xlb}
Let $\bcong_{\apx H^* \to G}$ be as defined above.
At the end of the algorithm, for any edge $e \in E(G)$,
\[
w_e \iter T \ge \exp \left( \frac{T}{2\rho} \cdot \cong_{\apx H^* \to G}(e) \right).
\]
\end{restatable}
\begin{proof}
At any time step $t$ for an edge $e$, we have
\begin{align*}
w_e \iter T
&= \prod_{t \le T} \left( 1 + \frac{1}{\rho} \cdot  \acong_{ \apx H(\apx \nunu) \iter {t} \to G} (e) \right)  \\
&\ge \prod_{t \le T} \left( 1 + \frac{1}{\rho} \cdot \cong_{ \apx H(\nunu) \iter {t} \to G} (e) \right)  \tag{by \Cref{lem:mwuapproximations}} \\
&\ge \prod_{t \le T} \exp \left( \frac{1}{2\rho} \cdot \cong_{ \apx H(\nunu) \iter {t} \to G} (e) \right)  \tag{since $e^x \le 1 + 2x$ for $x \in (0, 1)$, and \Cref{lem:mwuwidth}} \\
&= \exp \left( \frac{1}{2\rho} \cdot \sum_{t \le T} \cong_{ \apx H(\nunu) \iter {t} \to G} (e) \right) \\
&= \exp \left( \frac{T}{2\rho} \cdot \cong_{ \apx H^* \to G} (e) \right)
. \tag*{\qedhere}
\end{align*}
\end{proof}

Armed with these two lemmas, we can now prove the claimed bound on the quality of the flow sparsifier returned by \Cref{alg:mwu}.

\mwucorrectness*
\begin{proof}
Combining \Cref{lem:xub} and \Cref{lem:xlb}, for any edge $e$,
\[
m \cdot \exp \left( \frac{T}{\rho} \cdot \left( 4 \avgbound + 1 \right) \right)
\ge \|\ww \iter T\|_1
\ge w_e \iter T
\ge \exp \left( \frac{T}{2\rho} \cdot\cong_{ \apx H^* \to G}(e) \right).
\]
Taking natural logarithms and rearranging, we get
\[
\cong_{ \apx H^* \to G} (e)
\le 8 \, \avgbound + 2 + \frac{2 \rho \log m}{T}
\le 10 \, \avgbound + 2
\]
by choice of $T = \left\lceil \frac{\rho \log m}{\avgbound} \right\rceil$.
Thus, we have that
\[
G \embedsinto{1} \apx H^*
\embedsinto{q} G
\]
for $q = 10\, \avgbound+2$,
where the quality of the first embedding follows from
\Cref{lem:Gembeds} and \Cref{lem:convexembeds},
and the latter quality follows from \Cref{lem:convexsparsifies}.
Thus $\apx H^*$ is an $O(\log^{2.5} k)$ flow sparsifier of $G$.

\Cref{lem:apxCap} gives us that $\apx H_{\out}$, which is the graph computed by our algorithm, is a $2$-flow sparsifier of $\apx H^*$.
Thus, $\apx H_{\out}$ is also an $O(\log^{2.5} k)$ flow sparsifier of $G$, as desired.
\end{proof}

\paragraph*{Useful characterizations for average and width bounds.}

To prove the average and width bounds,
we use the fact that we can express the embeddings in terms of the normalized transfer current matrices that show up in the localization bounds of \Cref{sec:localization-heat}.
Defining\footnote{The matrix $\Pi_{\apx H \to G}$ is defined differently in \Cref{sec:localization-heat} to simplify the analysis, but the equivalence between the definition here and the one there is given by \Cref{clm:}.}
\begin{align*}
\Pi_{G \to \apx H} 
&:= C_{\apx H}^{1/2} B_{\apx H} L_{\apx H}\pinv \P_{G \to V(\apx H)} B_G\tp C_G^{1/2} \\
\Pi_{\apx H \to G} 
&:= C_G^{1/2} B_G L_G\pinv \P_{\apx H \to V(G)} B_{\apx H}\tp C_{\apx H}^{1/2}
\end{align*}
we can express the forward embedding as
\[
\E_{G \to \apx H}
= C_{\apx H}^{1/2} \, \Pi_{G \to \apx H} \, C_G^{-1/2} U_G
\]
and the reverse embedding as
\[
\E_{\apx H \to G}
= C_G^{1/2} \, {\Pi}_{\apx H \to G} \, C_{\apx H}^{-1/2} U_{\apx H}
\]
Note that for the reverse embedding, the capacities in $\apx H$ are exactly the $\nunu$ calculated for the forward embedding.
Thus, since $U_{\apx H} = \diag(\nunu)$, we derive the following
using $x_e$ as a shorthand for $u_G(e)/\sqrt{c_G(e)} = \sqrt{p_e + 1/m}$.
\[
\nunu = C_{\apx H}^{1/2} \, \bar{\Pi}_{G \to \apx H} \, X \, \one
, \text{ and }
\bcong_{\apx H \to G} = X\inv \, \bar{\Pi}_{\apx H \to G} \, \bar{\Pi}_{G \to \apx H} \, X \, \one
.
\]

\subsection{Average load bound}

\mwuaverage*
\begin{proof}
Using the characterizations above, using $\pp/\xx$ for the vector with entries $p_e/x_e$, we have
\begin{align*}
\inprod{\pp \, , \, \bcong_{\apx H(\nunu) \to G}}
&= \inprod{ \frac{\pp}{\xx} \, , \, \bar{\Pi}_{\apx H \to G} \bar{\Pi}_{G \to \apx H} \xx} \\
&\le \inprod{ \xx \, , \, \bar{\Pi}_{\apx H \to G} \bar{\Pi}_{G \to \apx H} \xx}
\tag{since $p_e \le x_e^2 = p_e + 1/m$}
\\
&= \inprod{\bar{\Pi}_{\apx H \to G}^{\,\top}\xx
\, , \, \bar{\Pi}_{G\to \apx H}\xx}\\
&\le\left\|\bar{\Pi}_{\apx H\to G}^{\,\top}\xx\right\|_2 \left\|\bar{\Pi}_{G\to \apx H}\xx\right\|_2 \tag{by Cauchy-Schwarz} \\
&\le \|\bar{\Pi}_{\apx H\to G}^{\,\top}\|_2 \cdot \| \bar{\Pi}_{G\to \apx H}\|_2 \cdot \|\xx\|_2^2 \\
&\le\Lambda_f \Lambda_r \cdot \|\xx\|_2^2 \tag{by \Cref{thm:one-way-heat}} \\
&=2 \Lambda_f \Lambda_r \tag{since $\|\xx\|_2^2 = \sum_e (p_e + 1/m) = 2$}
\end{align*}
as required.
\end{proof}

\subsection{Width bound}

To prove the width bound, we need the following two bounds.
The first one bounds the energy on an approximate Schur complement induced by the potentials on the original graph.

\begin{restatable}{lemma}{pottransfer}
\label{lem:pottransfer}
For a graph $G$ and a $\kappa$-approximate Schur complement $\apx H$,
it holds that
\[
\P_{\apx H \to V(G)} L_{\apx H} \P_{\apx H \to V(G)}\tp
\preceq
\kappa L_G.
\]
\end{restatable}
\begin{proof}
We prove this by proving the following chain, where $H = \Schur(G, \terminalset)$ is the exact Schur complement.
\[
\P_{\apx H \to V(G)} L_{\apx H} \P_{\apx H \to V(G)}\tp
\preceq
\kappa \cdot \P_{H \to V(G)} L_{H} \P_{H \to V(G)}\tp
\preceq
\kappa \cdot  L_G.
\]
The first inequality follows from the guarantee that $L_{\apx H} \preceq \kappa L_{H}$, and the fact that $\P_{\apx H \to V(G)} = \P_{H \to V(G)}$.
For the other inequality, recall that the exact Schur complement preserves the energy of a minimum-energy routing, for any fixed terminal potentials. Thus, the quadratic form on the right side could have arbitrary non-terminal potentials while the left side ``extends'' to the non-terminal potentials with minimum energy. Formally, for any vector $\phiphi = (\phiphi_\terminalset, \phiphi_U) \in \R^n$ where the vertices are partitioned into $(\terminalset, U = V \setminus \terminalset)$, and for the harmonic extension $\hh_U = -L_{UU}\inv L_{US} \phiphi_S$,
\begin{align*}
\phiphi\tp L_G \phiphi
&= \phiphi_S \tp L_H \phiphi_S + (\phiphi_U - \hh_U)\tp L_{UU} (\phiphi_U - \hh_U) \\
&= \phiphi \tp \P_{H \to V(G)} L_H \P_{H \to V(G)} \tp \phiphi + (\phiphi_U - \hh_U)\tp L_{UU} (\phiphi_U - \hh_U) \tag{by definition of $\P_{H \to V(G)}$} \\
&\ge \phiphi \tp \P_{H \to V(G)} L_H \P_{H \to V(G)} \tp \phiphi \tag{since $L_{UU} \succeq 0$}
\end{align*}
as required.
\end{proof}

Using this, we get the following bound on the $\ell_2$ norm of each row of $\bar{\Pi}_{\apx H \to G}$.

\begin{restatable}{lemma}{rowbound}
\label{lem:rowbound}
For every edge $e \in E(G)$, we have that
\[
\|\bar{\Pi}_{\apx H \to G}(e, :)\|_2^2 \le \kappa.
\]
\end{restatable}
\begin{proof}
It is known that the square matrix
\[
    \Pi_{G\to G} := C_G^{1/2} B_G L_G\pinv B_G\tp C_G^{1/2}
\]
is an orthogonal projection matrix, and thus that $\Pi_{G \to G}(e,e) \le 1$ for all $e \in E$~\cite[Lemmas 4.6 and 4.7]{GHR24itcs}.
Thus, we have that
\begin{align*}
 \|\bar{\Pi}_{\apx H \to G}(e, :)\|_2^2 
&= \|\Pi_{\apx H \to G}(e, :)\|_2^2 \tag{since $\|\bar{\vv}\|_2 = \|\vv\|_2$ for any vector $\vv$} \\
&= (\Pi_{\apx H \to G}\cdot \Pi_{\apx H \to G}\tp)(e, e) \\
&= \left(C_G^{1/2} B_G L_G\pinv \P_{\apx H \to V(G)} L_{\apx H} \P_{\apx H \to V(G)}\tp L_G\pinv B_G\tp C_G^{1/2}\right)(e, e) \tag{by definition of $\Pi_{\apx H \to G}$} \\
&\le \kappa \cdot (C_G^{1/2} B_G L_G\pinv L_G L_G\pinv B_G\tp C_G^{1/2})(e, e) \tag{by \Cref{lem:pottransfer}} \\
&= \kappa \cdot \Pi_{G \to G}(e, e) \tag{by definition of $\Pi_{G \to G}$} \\
&\le \kappa \tag{since $\Pi_{G \to G}(e, e) \le 1$}
\end{align*}
as required.
\end{proof}

The width bound follows from these.
\mwuwidth*
\begin{proof}
For any edge $e$, we have that
\begin{align*}
\cong_{\apx H \to G} (e)
&= \frac{1}{x_e} \cdot \inprod{\bar{\Pi}_{\apx H \to G}(e,:), \bar{\Pi}_{G\to \apx H} \xx} \tag{by characterization of $\bcong_{\apx H( \to G}$} \\
&\le \frac{1}{x_e} \cdot \| \bar{\Pi}_{\apx H \to G}(e,:) \|_2 \| \bar{\Pi}_{G\to \apx H} \xx \|_2 \tag{by Cauchy-Schwarz} \\
&\le \frac{1}{x_e} \cdot \sqrt{\kappa} \cdot \Lambda_f \|\xx\|_2 \tag{by \Cref{lem:rowbound} and \Cref{thm:one-way-heat}} \\
&= \frac{1}{x_e} \cdot \sqrt{2\kappa} \cdot \Lambda_f \tag{since $\|\xx\|_2 = \sqrt{2}$} \\
&\le \sqrt{2\kappa m}\,\Lambda_f \tag{since $x_e = \sqrt{p_e + 1/m} \ge 1/\sqrt{m}$}
\end{align*}
as desired.
\end{proof}

We defer the proof of the approximation bound to \Cref{sec:approx_bounds}.

\section{Running Time}
\label{sec:runningtime}

We show that each iteration of MWU runs in $\tO(m \log \, \mc U)$ time, which shows the claim.
For this we first need to show that all the quantities that show up within the logarithms in the running times are polynomially bounded, whose proof we defer to \Cref{sec:runtimeproofs}.

\begin{restatable}{lemma}{solverAccuracy}
\label{lem:solverAccuracy}
With probability $1-\delta$, every solver accuracy in \Cref{alg:apxCap} and \Cref{alg:apxCong} satisfies
\[
\log (1/\eta) = O \left( \log \frac{mnT}{\delta} + \log \mc U \right)
.
\]
\end{restatable}

Using this, we bound the running time of all three algorithms.

\begin{restatable}{lemma}{apxCapruntime}
\label{lem:apxCapruntime}
Each call to \Cref{alg:apxCap} runs in $\tO(m \log \, \mc U)$ time.
\end{restatable}
\begin{proof}
Constructing the Laplacians of $G$ and $\apx H$ takes $O(m + |E(\apx H)|)$ time. Computing the sketch matrix $Z$ takes $O(\ell m) = \tO(m)$ time.  For each of the $O(\ell)$ iterations of the for loop, computing $\dd$ involves finding the divergence of each row of $Z$ with respect to $G$, which takes $O(m)$ time. Solving the SDD system takes $\tO(m \log \, \mc U)$ time for the given choice of $\eta$. Creating $\yy$ takes $O(m + k)$ time. Finally, the Laplacian solve to obtain $\apx \psipsi$ takes $\tO(|E(\apx H)| \log \, \mc U)$ time.
Finding $\apx \Psi\tp \bb_f$ and calculating \textsc{RecoverNorm} take $O(\ell)$ time for each edge $f \in E(\apx H)$, which proves the lemma.
\end{proof}

\begin{restatable}{lemma}{apxCongruntime}
\label{lem:apxCongruntime}
Each call to \Cref{alg:apxCong} runs in $\tO(m \log \, \mc U)$ time.
\end{restatable}
\begin{proof}
Constructing the Laplacian of $G$ takes $O(m)$ time. Computing the sketch matrix $Z$ takes $O(\ell |E(\apx H)|)$ time.
For each of the $\ell$ iterations, computing $\yy$ takes $O(|E(\apx H)| + n)$ time since it involves scaling each entry of a row of $Z$ by $U_{\apx H}$, then computing its divergence with respect to $H$, both of which run in $O(|E(\apx H)|)$ time. Extending it to a demand on $G$ takes $O(n)$ time. Finally, the Laplacian solve to obtain $\apx \phiphi$ takes $\tO(m \log \, \mc U)$ time for each column.
Finding $\apx \Phi \tp \bb_e$ and calculating \textsc{RecoverNorm} take $O(\ell)$ time for each edge $e \in E(G)$, which proves the lemma.
\end{proof}

\begin{restatable}{lemma}{mwuRuntime}
\label{lem:mwuRuntime}
\Cref{alg:mwu} runs in $\tO(m^{3/2} \log \, \mc U)$ time.
\end{restatable}
\begin{proof}
There are a total of $T = \tO(\sqrt{m})$ iterations in \Cref{alg:mwu}, so we only need to show that each iteration runs in $\tO(m \log \, \mc U)$ time. Since every line that is not a call to a different algorithm performs a constant-time operation for each edge in $G$, these lines take $O(m)$ time. The calls to \textsc{GetApproxCapacities} and \textsc{GetApproxCong} are bounded by $\tO(m \log \, \mc U)$ using \Cref{lem:apxCapruntime} and \Cref{lem:apxCongruntime} respectively. So we are only left with \textsc{GetApproxSC}, which takes $\tO(m)$ time by \Cref{lem:SchurApprox}.
Finally, combining the graphs constructed in each iteration into one sparsifier and returning this graph takes $O( T k \log(n))$ time.
\end{proof}

 \section{Localization Using Heat Kernel}
 \label{sec:localization-heat}
 
In this section, we prove \Cref{thm:one-way-heat}.

\begin{restatable}{theorem}{onewayheat} \label{thm:one-way-heat}
    Let $G$ be a graph with conductances, let $S \subseteq V(G)$ with $|S| \geq 2$, and let $\kappa \geq 1$.
    Let $H = \Schur(G,S)$ be the Schur complement of $G$ onto $S$, as defined in \Cref{def:Schur-complement}.
    Let $\Htil$ be any graph on $S$ satisfying
    \[
        \kappa^{-1} L_{H} \preccurlyeq L_{\Htil} \preccurlyeq \kappa L_{H}.
    \]
    Let $D_G \coloneq  C_{G}^{1/2} B_G$ be the weighted incidence matrix of $G$, as defined in \Cref{def:DG}.
    Define
    \[
        \Pi_{G \to \Htil}
        \coloneq
        D_{\Htil} L_{\Htil}\pinv \P_{G \to S} D_G\tp 
        \qquad
        \text{and}
        \qquad
        \Pi_{\Htil \to G}
        \coloneq
        D_{G} \P_{G \to S}\tp L_{H}\pinv D_{\Htil}\tp ,
    \]
    where $\P_{G \to S}$ is the Schur projection from $V(G)$ to $S$, as defined in \Cref{def:maps}.
    Then, we have
    \[
        \left\| \overbar \Pi_{G \to \Htil}  \right\|\sb{2}
        =
        O\left(\sqrt{\kappa} \log^{3/2} |S|\right) 
        \qquad
        \text{and}
        \qquad
        \left\| \overbar \Pi_{\Htil \to G}  \right\|\sb{2}
        =
        O\left(\sqrt{\kappa} \log |S|\right).
    \]
\end{restatable}

We first provide some intuition for heat transfer in \Cref{subsec:heat-transfer} and define the related terms used in this section.
In \Cref{subsec:mapping-intuition}, we define the terms appearing in \Cref{thm:one-way-heat}.
Then, in \Cref{subsec:technique-overview}, we provide an overview of the results proved in this section and sketch the proof of \Cref{thm:one-way-heat}.
The structure of the remainder of the section is discussed at the end of \Cref{subsec:technique-overview}.
We use the notion of a demand vector from the preliminaries.

\subsection{Heat Transfer} \label{subsec:heat-transfer}

In this subsection, we provide the definitions and intuition behind the concept of heat transfer.

\begin{definition}[Temperature vector $\TT_t$] \label{def:temperature}
    Given a graph $G$ with conductances and time $t \geq 0$, we define the vector $\TT_t \in \mathbb{R}^{V(G)}$ as the temperature on $V(G)$ at time $t$.
    For every vertex $v \in V(G)$, $T_t(v)$ is measured relative to the fixed reference temperature $\Tref$.
\end{definition}

\begin{definition}[Heat capacity $\mumu$ and matrix $M$] \label{def:heat-capacity}
    Given a graph $G$ with conductances, we define the vector $\mumu \in \mathbb{R}^{V(G)}_{>0}$ with $\mumu\tp \one = 1$ as the heat capacity vector on $V(G)$.
    Intuitively, for every vertex $v \in V(G)$, $\mu(v)$ is the energy needed to increase the temperature of $v$ by one unit. We define $M \coloneq \diag(\mumu)$.
\end{definition}

\begin{definition}[Energy $\qq_t$] \label{def:energy}
    Given a graph $G$ with conductances and time $t \geq 0$, we define the energy vector $\qq_t \in \mathbb{R}^{V(G)}$ on $V(G)$ at time $t$ by $\qq_t \coloneq M \TT_t$.
    i.e., for every vertex $v \in V(G)$, the energy of $v$ at time $t$ is $q_t(v) = \mu(v)T_t(v)$.
\end{definition}

\begin{definition}[Heat demand rate $\rr_t$] \label{def:heat-demand-rate}
    Given a graph $G$ with conductances and time $t \geq 0$, we define the heat demand rate vector $\rr_t \in \mathbb{R}^{V(G)}$ on $V(G)$ at time $t$ by
    \[
        \rr_t \coloneq - \frac{d}{dt} \qq_t = -M \frac{d}{dt} \TT_t.
    \]
    i.e., for every vertex $v \in V(G)$, $r_t(v) = - \mu(v) \frac{d}{dt} T_t(v)$ indicates the rate at which energy leaves $v$ at time $t$.\footnote{Thus, a positive value of $r_t(v)$ means that $v$ loses energy at time $t$.}
\end{definition}

\begin{definition}[Heat flow $\JJ_t$] \label{def:heat-flow}
    Given a graph $G$ with conductances and a time $t \geq 0$, we define the heat flow vector $\JJ_t \in \mathbb{R}^{E(G)}$ on $E(G)$ at time $t$ by $\JJ_t \coloneq C_GB_G\TT_t$,
    i.e., for every edge $uv \in E(G)$, we define
    \[
        J_t(uv) = c_G(uv) \Bigl( T_t(u) - T_t(v) \Bigr)
    \]
    as the amount of energy transferred from $u$ to $v$ per unit time at time $t$.
\end{definition}

\begin{definition}[Transferred heat $\QQ_t$] \label{def:transfered-heat}
    Given a graph $G$ with conductances and a time $t \geq 0$, we define the transferred heat vector $\QQ_t \in \mathbb{R}^{E(G)}$ on $E(G)$ at time $t$ by
    \[
        Q_t(uv) = \int_0^t J_s(uv) \diff s
    \]
    for every edge $uv \in E(G)$.
    i.e., $Q_t(uv)$ is the net heat transferred from $u$ to $v$ through the edge $uv$ up to time $t$.
\end{definition}

\begin{remark} \label{rmk:Q-infinitesimal}
    Using infinitesimal notation, the net heat transferred along the edge $uv$ during the time interval $[t,t+\diff t]$ is
    \[
        \diff Q_t(uv) = J_t(uv) \diff t = c_G(uv) \Bigl( T_t(u) - T_t(v) \Bigr) \diff t.
    \]
\end{remark}

Our goal remains the localization bound in \Cref{thm:one-way-heat}.
We use heat transfer because the electrical-flow mappings in that theorem can be expressed as time integrals of heat flows; bounding the accumulated flows will give the required norm bounds (see \Cref{lem:heat-kernel,subsec:technique-overview}).
To set up this representation, we first determine how the temperature $\TT_t$ evolves for $t \geq 0$ from a given initial energy $\qq_0$.
The setting is as follows.
We fix a heat capacity $\mumu$ on $V(G)$
and place the initial energy $\qq_0$ on $V(G)$.
The graph is then isolated (i.e., there is no further interaction with the outside world for $t>0$).
By \Cref{def:energy}, $\TT_0 = M^{-1}\qq_0$.

Intuitively, the temperatures on $V(G)$ change over time so that the temperature at hotter vertices decreases and the temperature at cooler vertices increases, until we reach the stationary state at $t = \infty$, where the temperatures of all vertices are equal.
For every edge $uv \in E(G)$, two factors determine the role of $uv$ in changing the temperatures at $u$ and $v$: (1) the temperature difference $T_t(u) - T_t(v)$; and (2) how quickly this temperature difference can change $T_t(u)$ and $T_t(v)$, as measured by the heat conductance $c_{G}(uv)$.
In fact, these two factors determine the rate of energy transfer along $uv$; for each vertex $u$, the heat capacity $\mu(u)$ determines how much the total energy transferred to $u$ (through all edges incident to $u$) influences the current temperature at $u$.
By \Cref{def:heat-capacity}, for the same total energy change at $u$, the change in its temperature is larger when $u$ has a smaller $\mu(u)$.

To formulate these intuitions mathematically in terms of $\TT_t$, we use Fourier's equation, stated below.

\begin{definition}[Fourier's equation for heat transfer] \label{def:Fourier}
    Given a graph $G$ with conductances, a temperature vector $\TT_t$ on $V(G)$ at time $t \geq 0$, and a vertex $u \in V(G)$, the rate of change of the energy $q_t(u)$ is given by
    \[
        \frac{d}{d t} q_t(u) = \mu(u) \frac{d}{d t} T_t(u)
        = \sum_{uv \in E(G)} c_{G}(uv) \Bigl(T_t(v)-T_t(u)\Bigr).
    \]
\end{definition}
For the whole graph, Fourier's equation is formulated as
\begin{equation} \label{eqn:Fourier}
    \rr_t = - M \frac{d}{d t} \TT_t =  L_G \TT_t,
\end{equation}
where $L_G$ is the Laplacian of $G$.
As we explain in \Cref{subsec:heat-kernel}, \Cref{eqn:Fourier} has a unique solution (see \Cref{rmk:unique}) given by
\begin{equation} \label{eqn:temperature-solution}
    \TT_t = e^{-tM^{-1}L_G}\TT_0,
\end{equation}
where $e^{tA}=\sum_{j=0}^{\infty}t^jA^j/j!$ is the matrix exponential with $A^0=I$.

\begin{remark} \label{rmk:rate-Fourier}
    We remark that, by \Cref{def:heat-flow,def:heat-demand-rate}, we have $\rr_t =  B_G\tp \JJ_t$.
    By the definition of $\JJ_t$, this gives Fourier's equation in matrix form
    \[
        \rr_t = B_G\tp \JJ_t =  B_G\tp \Bigl(C_GB_G\TT_t\Bigr) = L_G\TT_t.
    \]
\end{remark}

\begin{remark} \label{rmk:rate-demand}
    Using \Cref{rmk:rate-Fourier}, it follows that $\rr_t$ is a demand vector.
    i.e., 
    \[
        \one\tp \rr_t = \one\tp \Bigl( L_G \TT_t \Bigr) = 0.
    \]
\end{remark}

To provide some intuition behind the temperature evolution, consider the simple case where $G$ is a two-vertex graph with edge $uv$ of conductance $1$.
Set the heat capacity to $\mu(u) = 3/4$ and $\mu(v) = 1/4$.
Assume that the initial energy is $q_0(u) = 1/2$ and $q_0(v) = -1/2$; the minus sign indicates that the temperature $T_0(v)$ is below the reference temperature $\Tref$ of \Cref{def:temperature}.
It follows that $T_0(u) = 2/3$ and $T_0(v) = -2$, and so the graph evolves by decreasing the temperature of $u$ and increasing the temperature of $v$.
See \Cref{fig:overview-localization-heat-initial} for the initial setting.
By \Cref{eqn:temperature-solution}, the temperature as a function of time is
\[
    T_t(u) = \frac{2}{3} e^{-16t/3}, \quad T_t(v) = -2 e^{-16t/3}.
\]
Thus, at time $t = \frac{3}{16} \log 2$, the temperature gap between $u$ and $v$ is halved (compared with the gap at $t = 0$), as depicted in \Cref{fig:overview-localization-heat-gap-halved}.
Finally, as $t \rightarrow \infty$, we converge to the stationary state where $T_{\infty}(u) = T_{\infty}(v) = 0$ (see \Cref{fig:overview-localization-heat-stationary}).
As we will see later, the total energy remains unchanged because the graph is isolated (see \Cref{cor:energy-conservation}).
The temperature functions $T_t(u)$ and $T_t(v)$ are depicted in \Cref{fig:overview-localization-temperatures}.

Finally, using \Cref{eqn:temperature-solution}, we define the \emph{heat kernel operator} $H_t \in \mathbb{R}_{\geq 0}^{V(G)\times V(G)}$ in \Cref{subsec:heat-kernel}, which takes the initial energy $\qq_0$ as input and outputs the temperature $\TT_t$.
i.e., $H_t$ is defined as
\[
    H_t \coloneq e^{-tM^{-1}L_G}M^{-1},
\]
so that $\TT_t = H_t \qq_0$.

We conclude this subsection with the following observation, which provides another interpretation of $H_t$ that we will use later.
\begin{observation} \label{obs:heat-kernel}
    Let $\rr_0$ be the heat demand rate vector on $V(G)$ at time zero, as defined in \Cref{def:heat-demand-rate}.
    Then,
    \[
        H_t \rr_0 = e^{-tM^{-1}L_G}M^{-1} \Bigl( L_G \TT_0 \Bigr) = \frac{d}{dt} \left( -e^{-tM^{-1}L_G} \TT_0  \right) = - \frac{d}{dt} \TT_t.
    \]
    Thus, $H_t$ is the operator that maps $\rr_0$ to the rate of temperature decrease at time $t$.
\end{observation}
\begin{remark} \label{rmk:q-infinitesimal}
    By \Cref{obs:heat-kernel},
    \[
        -H_t \left.\frac{d}{ds}\qq_s\right|_{s=0} = H_t \rr_0 = -\frac{d}{dt}\TT_t.
    \]
    In infinitesimal notation, with $\diff\qq_0\coloneq \left.\frac{d}{ds}\qq_s\right|_{s=0}\diff t$ and $\diff\TT_t\coloneq\frac{d}{dt}\TT_t\diff t$, this becomes
    \[
        H_t \diff \qq_0 = \diff \TT_t.
    \]
\end{remark}

\subsection{The Mappings} \label{subsec:mapping-intuition}

In this subsection, we discuss the intuition behind the mappings defined in \Cref{thm:one-way-heat}.
Recall the definition of a Schur complement and Schur projections.

\begin{definition}[Schur complement] \label{def:Schur-complement}
    Let $L_G$ be the Laplacian of a graph $G$ with conductances.
    For a nonempty proper subset $S \subset V(G)$, set $U = V(G) \setminus S$, order the vertices as $(S,U)$, and write
    \[
        L_G =
        \begin{bmatrix}
            L_{SS} & L_{SU} \\
            L_{US}  & L_{UU}
        \end{bmatrix}.
    \]
    The Schur complement of $G$ onto $S$ is the Laplacian
    \[
        L_{\Schur(G,S)} \coloneq L_{SS} - L_{SU}L_{UU}^{-1}L_{US} .
    \]
    We write $\Schur(G,S)$ for the corresponding graph on $S$.
    For $S = V(G)$, we set $\Schur(G,S)=G$.
\end{definition}

\begin{definition}[Schur projection and harmonic extension] \label{def:maps}
    With the block notation of \Cref{def:Schur-complement}, the Schur projection is
    \[
        \P_{G \to S} \coloneq
        \begin{bmatrix}
            I & -L_{SU}L_{UU}^{-1}
        \end{bmatrix}
        \in \mathbb{R}^{S\times V(G)},
    \]
    which projects demands on $V(G)$ onto $S$ after eliminating $U=V(G)\setminus S$.
    
    The harmonic extension map is defined as
    \[
        \P_{G \to S} \tp  =
        \begin{bmatrix}
            I \\
            -L_{UU}^{-1}L_{US} 
        \end{bmatrix} \in \mathbb{R}^{V(G) \times S},
    \]
    which extends the boundary values on $S$ to $V(G)$.

    For the special case $S = V(G)$, we define
    \[
        \P_{G \to S} = \P_{G \to S}\tp = I.
    \]
\end{definition}

\begin{remark} \label{rmk:harmonicity}
    The harmonicity of the extension on $U$ has the following interpretations.
    \begin{itemize}
        \item 
            In the electrical flow setting, we extend the boundary voltages on $S$ to the voltages $\phiphi$ on $V(G)$ using $\P_{G \to S}\tp$.
            Harmonicity then implies that the net electrical demand on any $u \in U$ is zero.
            i.e.,
            \[
                \sum_{uv \in E(G)} c_{G}(uv) \Bigl( \phi(u) - \phi(v) \Bigr) = 0,
            \]
            where $\cc_{G}$ is the electrical conductance on $E(G)$.

        \item 
            In the heat transfer setting, we extend the boundary temperatures on $S$ to the temperatures $\TT$ on $V(G)$ using $\P_{G \to S}\tp$.
            Harmonicity then implies that the net heat demand rate on any $u \in U$ is zero.
            i.e.,
            \[
                \sum_{uv \in E(G)} c_{G}(uv) \Bigl( T(u) - T(v) \Bigr) = 0,
            \]
            where $\cc_{G}$ is the heat conductance on $E(G)$.
    \end{itemize}
\end{remark}

In the rest of this subsection, we provide some intuition behind the definitions of the mappings $\Pi_{G \to \Htil}$ and $\Pi_{\Htil \to G}$.
Roughly speaking, $\Pi_{G \to \Htil}$ maps normalized flows on $E(G)$ to normalized flows on $E(\Htil)$, and $\Pi_{\Htil \to G}$ maps normalized flows on $E(\Htil)$ to normalized flows on $E(G)$.

We first provide some intuition and define normalized flows.

\paragraph{Normalized Flow.}
The electrical flow problem on $G$ aims to obtain the flow $\ff_{\dd}$ on $E(G)$ that routes the demand vector $\dd$ in $G$ while minimizing the total energy.
i.e., $\ff_{\dd}$ satisfies
\begin{equation} \label{eqn:electrical-flow}
    \Ecal_{G}(\ff_{\dd}) = \min_{B_G\tp \ff = \dd} \Ecal_{G}(\ff) = \min_{B_G\tp \ff = \dd} \ff\tp C_G^{-1} \ff.
\end{equation}
With the normalized coordinates $\ff^N = C_G^{-1/2} \ff$, the energy of $\ff$ on $G$ is
\[
    \Ecal_{G}(\ff) = \sum_{e\in E(G)}  \frac{f(e)^2}{c_G(e)} = \sum_{e\in E(G)} \Bigl( f^N(e) \Bigr)\sp{2} = \left\|\ff^N\right\|\sb{2}^{2}.
\]
Thus, the electrical flow problem in \Cref{eqn:electrical-flow} is equivalent to solving the problem
\begin{equation} \label{eqn:electrical-flow-normalized}
    \min_{D_G\tp \ff^N = \dd} \| \ff^N \|_2^2,
\end{equation}
where $D_G$ is the weighted incidence matrix defined as $D_G \coloneq C_G^{1/2}B_G$.
Geometrically, the change of coordinates from $\ff$ to $\ff^N$ transforms the equal-energy sets from ellipsoids in \Cref{eqn:electrical-flow} into spheres in \Cref{eqn:electrical-flow-normalized}.

We now formalize the notion of a normalized flow.

\begin{definition} \label{def:normalized-flow}
    Given a graph $G$ with conductances and a flow $\ff$ on $E(G)$, the normalized flow $\ff^N$ associated with $\ff$ is defined as
    \[
        \ff^N \coloneq C_G^{-1/2} \ff.
    \]
\end{definition}

We now discuss the intuition behind the weighted incidence matrix $D_G$ and its transpose $D_G\tp$.
Let $\phiphi \in \mathbb{R}^{V(G)}$ be a voltage vector, and set $\dd=L_G\phiphi$.
Then, we have
\[
    D_G\phiphi = C_G^{1/2} B_G \phiphi = C_G^{-1/2} C_G B_G \phiphi = C_G^{-1/2} \ff_{\dd} = \ff_{\dd}^N.
\]
Thus, $D_G$ is the operator that maps the voltage vector $\phiphi$ to the normalized electrical flow $\ff_{\dd}^N$ corresponding to $\phiphi$.
A similar observation holds in the heat setting; for the temperature vector $\TT_t$, by \Cref{def:heat-flow}, we have
\[
    D_G\TT_t = C_G^{1/2} B_G \TT_t = C_G^{-1/2} C_G B_G \TT_t = C_G^{-1/2} \JJ_t = \JJ_t^N,
\]
where $\JJ_t^N$ is the normalized flow associated with $\JJ_t$.

On the other hand, we have
\[
    D_G\tp \ff_{\dd}^N = \Bigl(B_G\tp C_G^{1/2}\Bigr) \Bigl(C_G^{-1/2} \ff_{\dd}\Bigr) = B_G\tp \ff_{\dd} = B_G\tp \Bigl(C_GB_G L_G\pinv \dd\Bigr) = L_G L_G\pinv \dd = \dd.
\]
Thus, $D_G\tp$ is the operator that maps the normalized electrical flow $\ff_{\dd}^N$ to its corresponding demand $\dd$ on $V(G)$.
Similarly, in the heat setting, we have
\[
    D_G\tp \JJ_t^N = \Bigl(B_G\tp C_G^{1/2}\Bigr) \Bigl(C_G^{-1/2} \JJ_t\Bigr) = B_G\tp \JJ_t = B_G\tp \Bigl(C_GB_G \TT_t\Bigr) = L_G \TT_t = \rr_t.
\]

We now formalize the definition of $D_G$ below.

\begin{definition}[Weighted Incidence Matrix $D_G$] \label{def:DG}
    Given a graph $G$ with conductances, the weighted incidence matrix is defined as
    \[
        D_G \coloneq C_G^{1/2}B_G \in \mathbb{R}^{E(G) \times V(G)}.
    \]
\end{definition}

\begin{remark} \label{rmk:DG-operator}
    The matrices $D_G$ and $D_G\tp$ can be interpreted as operators as follows.
    \begin{itemize}
        \item
            In the electrical setting, $D_G$ maps a voltage vector $\phiphi$ on $V(G)$ to the normalized electrical flow $\ff_{\dd}^N$ on $E(G)$ corresponding to $\phiphi$.
            Moreover, $D_G\tp$ maps the normalized electrical flow $\ff_{\dd}^N$ to the corresponding demand vector $\dd$.
        \item
            In the heat setting, $D_G$ maps a temperature vector $\TT_t$ on $V(G)$ to the normalized heat flow $\JJ_t^N$ on $E(G)$ corresponding to $\TT_t$.
            Moreover, $D_G\tp$ maps the normalized heat flow $\JJ_t^N$ to the corresponding heat-demand-rate vector $\rr_t$.
    \end{itemize}
\end{remark}

\begin{remark} \label{rmk:DG-infinitesimal}
    Write $\QQ_t^N\coloneq C_G^{-1/2}\QQ_t$ for the normalized transferred heat.
    Using infinitesimal notation, by \Cref{def:transfered-heat}, we have
    \[
        D_G\tp \diff \QQ_t^N = D_G\tp \JJ_t^N \diff t = \rr_t \diff t = - \diff \qq_t.
    \]
    Thus, $D_G\tp$ is the operator that maps the change in the normalized transferred heat $\diff \QQ_t^N$ along each edge of $G$ during $[t,t+\diff t]$ to the net energy decrease $-\diff \qq_t$ at each vertex of $G$ during $[t,t+\diff t]$.

    Moreover, since $D_G\TT_t = \JJ_t^N$, we have
    \[
        D_G \diff \TT_t = \diff \JJ_t^N.
    \]
    Thus, $D_G$ is the operator that maps the change in the temperature $\diff \TT_t$ on each vertex of $G$ during $[t,t+\diff t]$ to the change in the normalized heat flow $\diff \JJ_t^N$ on each edge of $G$ during $[t,t+\diff t]$.
\end{remark}

\medskip
We now provide the intuition behind the mappings $\Pi_{G \to \Htil}$ and $\Pi_{\Htil \to G}$.
At the end of the subsection, we explain how normalization helps us establish the bound in \Cref{thm:one-way-heat}.

\paragraph{Mapping $\Pi_{G \to \Htil}$.}
For now, assume that both $G$ and $\Htil$ are unweighted. The matrix $B_G\tp$ maps flows on $E(G)$ to their demands on $V(G)$.
i.e., for every flow $\ff_G$ on $E(G)$, $B_G\tp \ff_G$ is its corresponding demand.
We first map these demands using the demand projection $\P_{G \to S}$.
Now, to compute the flow on $E(\Htil)$ corresponding to the mapped demand, we first obtain the voltages on $S$ corresponding to the demand, and then take the voltage difference along every edge of $\Htil$.
Since $\Htil$ is unweighted, the voltage difference along every edge is also the value of the flow on that edge.
Thus, the matrix
\[
    B_{\Htil} L_{\Htil}\pinv
    \P_{G \to S} B_G\tp 
\]
represents this mapping.
As an operator, this mapping takes the flow $\ff_G$ on $E(G)$ and returns the electrical flow $\ff_{\Htil}$ on $E(\Htil)$ corresponding to $\ff_G$.
For the general capacitated case, we use the normalized version of this operator.
i.e., the normalized operator $\Pi_{G \to \Htil}$ takes the normalized flow $\ff_G^N$ on $E(G)$ and returns the normalized flow $\ff_{\Htil}^N$ on $E(\Htil)$ corresponding to $\ff_G^N$.
In other words, the normalized operator is defined as 
\[
    \Pi_{G \to \Htil}
    \coloneq
    D_{\Htil} L_{\Htil}\pinv
    \P_{G \to S} D_G\tp
    =
    C_{\Htil}^{1/2} B_{\Htil} L_{\Htil}\pinv
    \P_{G \to S} B_G\tp  C_{G}^{1/2}.
\]

\paragraph{Mapping $\Pi_{\Htil \to G}$.}
Again, first assume that both $G$ and $\Htil$ are unweighted.
Since $S\subseteq V(G)$, the demands given by the columns of $B_{\Htil}\tp$ can be extended by zero to $V(G)$ and routed in $G$.
We will show that this is equivalent to the following routing.
First, for each column of $B_{\Htil}\tp$, we obtain the corresponding voltage vector on $V(H)=S$ using $L_H\pinv$.
Then, we extend the voltages using the harmonic extension $\P_{G \to S}\tp$.
Finally, the corresponding flow on $E(G)$ is the voltage difference along every edge of $G$.
Thus, the matrix
\begin{equation} \label{eqn:mapping-Htil-G-unweighted}
    B_{G} \P_{G \to S}\tp  L_{H}\pinv B_{\Htil}\tp 
\end{equation}
is the corresponding mapping from flows on $E(\Htil)$ to flows on $E(G)$.
This mapping is the operator that maps the flow $\ff_{\Htil}$ on $E(\Htil)$ to its corresponding electrical flow $\ff_G$ on $E(G)$.
For the general capacitated case, we define the mapping $\Pi_{\Htil \to G}$ as the operator that maps the normalized flow $\ff_{\Htil}^N$ on $E(\Htil)$ to its corresponding normalized electrical flow $\ff_G^N$ on $E(G)$.
i.e., 
\[
    \Pi_{\Htil \to G}
    \coloneq
    C_{G}^{1/2} B_{G} \P_{G \to S}\tp  L_{H}\pinv
    B_{\Htil}\tp  C_{\Htil}^{1/2}.
\]

We now show that this construction gives the same electrical flow as routing the terminal demand directly in $G$.
\begin{claim} \label{clm:}
    Using the notation of \Cref{def:Schur-complement}, let $H=\Schur(G,S)$, and let $\dd \in \mathbb{R}^{S}$ be a demand vector on $S \subseteq V(G)$.
    Then, $C_GB_{G} \P_{G \to S}\tp  L_{H}\pinv \dd$ produces exactly the same electrical flow as routing the demand vector $\begin{pmatrix}\dd & \zero \end{pmatrix}\tp  \in \mathbb{R}^{V(G)}$ in $G$.
\end{claim}
\begin{proof}
    Compute the voltage vector $\uu = L_H\pinv\dd$ on $S$ and extend it harmonically to the voltage vector $\vv$ on $V(G)$.
    i.e.,
    \[
        \vv= \P_{G \to S}\tp \uu = \begin{pmatrix}\uu\\-L_{UU}^{-1}L_{US} \uu\end{pmatrix}.
    \]
    Since the extension is harmonic, $\left.(L_G\vv)\right|_U=\zero$.
    Direct multiplication then gives
    \[
        L_G\vv
        =\begin{pmatrix}(L_{SS}-L_{SU}L_{UU}^{-1}L_{US} )\uu\\\zero\end{pmatrix}
        =\begin{pmatrix}L_H (L_H\pinv\dd) \\\zero\end{pmatrix}
        =\begin{pmatrix}\dd\\\zero\end{pmatrix}.
    \]
    We define $\ff_{\dd}^{(1)}$ as the electrical flow computed using this approach.
    i.e., $\ff_{\dd}^{(1)} = C_G B_G \vv$.

    For the second approach, we extend $\dd$ to $V(G)$ by putting zeros on the vertices in $U$.
    Thus, the voltage on $V(G)$ is
    \[
        \ww = L_G\pinv \begin{pmatrix}\dd\\\zero\end{pmatrix}.
    \]
    We define $\ff_{\dd}^{(2)}$ as the electrical flow computed using this approach.
    i.e., $\ff_{\dd}^{(2)} = C_G B_G \ww$.
    
    The equality $\ff_{\dd}^{(1)} = \ff_{\dd}^{(2)}$ then follows from
    \[
        \ff_{\dd}^{(2)}
        = C_G B_G L_G\pinv \begin{pmatrix}\dd\\\zero\end{pmatrix}
        = C_G B_G L_G\pinv (L_G \vv)
        = C_G B_G \vv
        = \ff_{\dd}^{(1)}.
    \qedhere
    \]
\end{proof}

\paragraph{The 2-Norms of the Mappings.}
Since $\overbar\Pi_{G\to\Htil}$ is entrywise nonnegative, its spectral norm can be tested on nonnegative unit vectors.
Consequently,
\begin{equation} \label{eq:norm-extended-G}
    \left\|\overbar \Pi_{G \to \Htil} \right\|\sb{2}
    =
    \sup_{\xx \in \Ucal(\Htil), \; \yy \in \Ucal(G)}
        \xx\tp  \overbar \Pi_{G \to \Htil} \yy
    =
    \sup_{\xx \in \Ucal(\Htil), \; \yy \in \Ucal(G)}
        \xx\tp  \left|D_{\Htil}L_{\Htil}\pinv \P_{G \to S} D_G\tp \right|\yy,
\end{equation}
where
\[
    \Ucal(G) \coloneq \left\{ \xx \in \R^{E(G)}_{\ge 0} \mathrel{\Big|} \|\xx\|\sb{2} = 1 \right\}
\]
is the set of all nonnegative vectors on $E(G)$ with unit $2$-norm.

Similarly, for $\overbar\Pi_{\Htil\to G}$,
\begin{equation} \label{eq:norm-extended-Htil}
    \left\|\overbar \Pi_{\Htil \to G} \right\|\sb{2}
    =
    \sup_{\xx \in \Ucal(G), \; \yy \in \Ucal(\Htil)}
    \xx\tp  \left|D_{G} \P_{G\to S}\tp L_{H}\pinv D_{\Htil}\tp \right|\yy.
\end{equation}

\paragraph{The Role of Normalization.}
Recall that our goal is to embed $G$ into $\Htil$ and then embed $\Htil$ back into $G$ using electrical flows.
Using the notation introduced above, this is equivalent to the mapping
\[
    \Phi \coloneq 
    C_{G} B_{G} \P_{G \to S}\tp  L_{H}\pinv B_{\Htil}\tp  
    C_{\Htil}
    B_{\Htil} L_{\Htil}\pinv \P_{G \to S} B_G\tp C_{G}
    =
    C_{G}^{1/2} \Pi_{\Htil \to G} \Pi_{G \to \Htil} C_{G}^{1/2}.
\]
Thus, our goal is to upper bound
\begin{align*}
    \left\| \overbar \Phi \right\|\sb{2} 
    & = 
    \sup_{\xx,\;\yy\in\Ucal(G)}
    \xx\tp \left| C_{G}^{1/2} \Pi_{\Htil \to G} \Pi_{G \to \Htil} C_{G}^{1/2} \right| \yy
    \\ & \leq
    \left\|\overbar \Pi_{\Htil \to G} \right\|\sb{2}
    \left\|\overbar \Pi_{G \to \Htil} \right\|\sb{2}
    \left\|C_G \right\|\sb{2},
\end{align*}
which involves upper-bounding $\left\|\overbar \Pi_{\Htil \to G} \right\|\sb{2}$ and $\left\|\overbar \Pi_{G \to \Htil} \right\|\sb{2}$.

Moreover, normalization is what enables us to obtain the bounds in \Cref{thm:one-way-heat} for $\left\|\overbar \Pi_{\Htil \to G} \right\|\sb{2}$ and $\left\|\overbar \Pi_{G \to \Htil} \right\|\sb{2}$; for the natural mapping
\[
    \Phi_{G \to \Htil} \coloneq C_{\Htil} B_{\Htil} L_{\Htil}\pinv \P_{G \to S} B_G\tp , 
\]
the spectral norm $\left\| \overbar \Phi_{G \to \Htil} \right\|\sb{2}$ could be very large.
As an example, consider the following setting.
Let $G$ be the graph with $V(G) = \{ u,v,w_1,w_2,\dots,w_l \}$, where $E(G)$ consists of the edges $uw_i$ and $w_iv$ for every $1 \leq i \leq l$.
Write $n=|V(G)|=l+2$.
For convenience, assume that $c_G(e) = 1$ for every $e\in E(G)$.
Let $S = \{u,v\}$ and let $\Htil = H$ be the exact Schur complement of $G$ on $S$.
It is easy to see that eliminating every vertex $w_i$ adds a parallel edge between $u$ and $v$ with conductance $1/2$.
Therefore, $\Htil$ is the two-vertex graph with $c_{\Htil}(uv) = l/2$.
Moreover, every flow on the path $u-w_i-v$ in $G$ directly translates to the flow on the parallel edge in $\Htil$ corresponding to the elimination of $w_i$.
Since $uw_i$ and $w_iv$ carry the same flow, this means that
\[
    \Phi_{G \to \Htil} = \begin{pmatrix} \frac{1}{2} & \frac{1}{2} & \dots & \frac{1}{2} \end{pmatrix}. 
\]
But $\left\| \overbar \Phi_{G \to \Htil} \right\|\sb{2} = \sqrt{l/2}$, which is $O(\sqrt{n})$.
On the other hand, \Cref{thm:one-way-heat} guarantees that $\left\| \overbar \Pi_{G \to \Htil} \right\|\sb{2} = O(1)$ because $|S|=2$ in this example.

\subsection{Overview of Techniques} \label{subsec:technique-overview}
In this subsection, we provide an overview of the techniques used to bound the norms in \Cref{eq:norm-extended-G,eq:norm-extended-Htil}.
For brevity, we focus only on bounding $\left\|\overbar \Pi_{G \to \Htil} \right\|\sb{2}$, where our goal is to upper bound the pairing $\xx\tp  \left|D_{\Htil}L_{\Htil}\pinv \P_{G \to S} D_G\tp \right|\yy$ for vectors $\xx \in \mathbb{R}_{\geq 0}^{E(\Htil)}$ and $\yy \in \mathbb{R}_{\geq 0}^{E(G)}$ with $\|\xx\|\sb{2} = \|\yy\|\sb{2} = 1$.

\subsubsection{Bridging the Electrical Flow and Heat Kernel}
We first show that the electrical currents $D_{\Htil}L_{\Htil}\pinv \P_{G \to S} D_G\tp $ can be computed as an integral of heat kernels.
Formally, we show that
\begin{equation} \label{eq:heat-kernel-integral}
    D_{\Htil}L_{\Htil}\pinv \P_{G \to S} D_G\tp 
    =\int_0^{\infty}D_{\Htil}H_t \P_{G \to S} D_G\tp \,\diff t,
\end{equation}
where $H_t$ is the heat kernel operator on $\Htil$.

We now provide some intuition for \Cref{eq:heat-kernel-integral}.
Recall that the left-hand side of the equation is the operator that maps the normalized flow $\ff_G^N$ on $E(G)$ to the corresponding normalized electrical flow $\ff_{\Htil}^N$ on $E(\Htil)$.
The right-hand side of the equation can be interpreted as the following operator.
Consider $\ff_G^N$ as the normalized heat flow at time zero.
i.e., set $\JJ_0^N = \ff_G^N$.
By \Cref{rmk:DG-infinitesimal}, $D_G\tp$ maps the normalized heat flow $\JJ_0^N \diff t$ transferred during $[0, \diff t]$ to the net energy decrease $- \diff \qq_0$ at each vertex during $[0, \diff t]$.
We map this energy decrease from $V(G)$ to $V(\Htil)=S$ using the projection operator $\P_{G\to S}$.
By \Cref{obs:heat-kernel}, applying $H_t$ to $- \P_{G\to S} \diff \qq_0$ gives the temperature decrease $- \diff \TT_t$ on $V(\Htil)$ during $[t, t+\diff t]$.
Now, by \Cref{rmk:DG-infinitesimal}, applying $D_{\Htil}$ to $-\diff \TT_t$ gives the decrease $-\diff \JJ_t^N$ in the normalized heat flow on $E(\Htil)$ during $[t, t+\diff t]$.
Therefore, \Cref{eq:heat-kernel-integral} states that the electrical flow on any edge is equal to the accumulation of the heat flow change during heat transfer (i.e., from time $t=0$ to time $t = \infty$).

An important observation behind \Cref{eq:heat-kernel-integral} is its independence from the heat capacity distribution $\mumu$.
Recall that $H_t$ is defined as
\[
    H_t \coloneq e^{-tM^{-1}L_{\Htil}}M^{-1},
\]
where $M \coloneq \diag(\mumu)$.
Nevertheless, \Cref{eq:heat-kernel-integral} holds for any choice of $\mumu$, as long as $\mumu$ is a strictly positive probability distribution.
We will later explain how to exploit this freedom by choosing $\mumu$ in a way that yields the guarantees of \Cref{thm:one-way-heat}.

We prove \Cref{eq:heat-kernel-integral} in \Cref{subsec:heat-kernel} (see \Cref{lem:heat-kernel}).

\subsubsection{Employing the Heat Kernel Properties}

An important property of $H_t$ that we employ to further simplify \Cref{eq:heat-kernel-integral} is the semigroup property (see \Cref{clm:heat-kernel-properties}).
In particular, for $s > 0$, we have
\[
    H_{2s} = H_s M H_s.
\]
Intuitively, to compute the temperatures at time $2s$, we can either apply $H_{2s}$ directly to the initial energy $\qq_0$, or first compute $\TT_s=H_s\qq_0$, convert it to the energy $\qq_s=M\TT_s$, and then apply $H_s$ to $\qq_s$.

Since
\[
    H_sMH_s
    =\sum_{v\in S}\mu(v)H_s\bb_v\bb_v\tp H_s
    =\sum_{v\in S}\mu(v)\hh_{s,v}\hh_{s,v}\tp ,
\]
where $\bb_v$ is the standard basis vector at vertex $v$ and $\hh_{s,v}$ is the column of $H_s$ corresponding to $v$ (see \Cref{def:htv}), we can rewrite \Cref{eq:heat-kernel-integral} as
\[
    D_{\Htil}L_{\Htil}\pinv \P_{G\to S} D_G\tp = 2 \int_0^\infty\sum_{v\in S}\mu(v)
       D_{\Htil}\hh_{s,v}\hh_{s,v}\tp \P_{G\to S} D_G\tp  \diff s.
\]
Therefore, we have
\begin{equation} \label{eqn:hsv}
\begin{split}
    \xx\tp \left|D_{\Htil}L_{\Htil}\pinv \P_{G\to S} D_G\tp \right|\yy
    &\leq2\int_0^\infty\sum_{v\in S}\mu(v)
        \xx\tp \left|D_{\Htil}\hh_{s,v}\hh_{s,v}\tp \P_{G\to S} D_G\tp \right|\yy\,\diff s\\
    &=2\sum_{v\in S}\mu(v)\int_0^\infty
        \left(\xx\tp |D_{\Htil}\hh_{s,v}|\right)
        \left(\yy\tp |D_G \P_{G\to S}\tp \hh_{s,v}|\right)\,\diff s.
\end{split}
\end{equation}

Since $\hh_{s,v} = H_s \bb_v$, we can interpret $\hh_{s,v}$ as the temperature on $S$ at time $s$ when the initial internal energy is one at vertex $v$ and zero at every other vertex. 
Thus, $D_{\Htil}\hh_{s,v}$ is a normalized heat flow and $\xx\tp |D_{\Htil}\hh_{s,v}| \leq \|D_{\Htil}\hh_{s,v}\|_2 $.
Using this perspective, we can employ the concept of \emph{KL divergence} to
bound $\xx\tp |D_{\Htil}\hh_{s,v}|$ and $\yy\tp |D_G \P_{G\to S}\tp \hh_{s,v}|$, as discussed
below. %

\subsubsection{KL divergence and Potential}
To upper bound $\xx\tp |D_{\Htil}\hh_{s,v}|$ and $\yy\tp |D_G \P_{G\to S}\tp \hh_{s,v}|$, we measure how quickly an energy distribution loses its concentration relative to its stationary state.

Recall that $\hh_{s,v} = H_s \bb_v$, and since the total energy of the system does not change, we can focus on the case in which the total initial energy is one.
Assume that the heat capacity $\mumu$ is chosen so that $\mumu\tp  \one = 1$ (we explain later in \Cref{subsub:sketch} how to choose such a $\mumu$).
Since the total energy is conserved, we have
\[
    1 = \sum_{v\in S} T_{\infty}(v) \mu(v) = T_{\infty} \sum_{v\in S} \mu(v) = T_{\infty}.
\]
Therefore, the stationary temperature is one, and the stationary energy at every vertex $v \in S$ is $q_{\infty}(v) = \mu(v)$.

We use KL divergence to quantify the deviation of the energy distribution
$\qq_t$ from its stationary state $\qq_{\infty}=\mumu$:
\[
    \KL(\qq_t\|\mumu)
    \coloneq
    \sum_{v\in S} q_t(v)\log\frac{q_t(v)}{\mu(v)},
\]
with the convention $0\log 0=0$.

Since $q_t(v)=\mu(v)T_t(v)$, this quantity can equivalently be
expressed in terms of temperatures. This representation is convenient
because our heat flow estimates involve temperature differences.
Accordingly, we define the \emph{potential} of $\TT_t$ with respect to
$\mumu$ (see \Cref{def:relative-entropy}) by
\[
    \Phi_{\mumu}(\TT_t)
    \coloneq
    \sum_{v\in S}\mu(v)T_t(v)\log T_t(v)
    =
    \KL(\qq_t\|\mumu).
\]
The potential is nonnegative and vanishes exactly at the stationary
state, i.e., when $\TT_t=\one$.
As heat diffuses, the potential is nonincreasing and converges to zero.
Its total decrease will provide the dissipation budget used in our analysis.

The two factors in \Cref{eqn:hsv} measure weighted magnitudes of
normalized heat flows. To control their product over the entire
evolution, we relate these instantaneous quantities to the rate
at which the potential decreases.

Along the heat evolution on $\Htil$, the \emph{potential dissipation}
defined in \Cref{def:relative-entropy-dissipation} satisfies
\[
    \Ical_{\Htil}(\TT_t)
    = -\frac{d}{dt}\Phi_{\mumu}(\TT_t).
\]
Since $\Phi_{\mumu}(\TT_{\infty})=0$, integrating this identity suggests
\[
    \int_0^{\infty}\Ical_{\Htil}(\TT_t)\diff t
    = \Phi_{\mumu}(\TT_0),
\]
which we prove rigorously in \Cref{lem:integrated-dissipation}.
Thus, the initial potential provides a budget for the total
dissipation throughout the evolution.

For the unit energy pulse at $v$, whose temperature at time $s$
is $\hh_{s,v}$, the initial energy is $q_0(v)=1$ and $q_0(u)=0$
for every $u\neq v$. Hence,
\[
    \Phi_{\mumu}(\hh_{0,v})
    = \KL(\bb_v\|\mumu)
    = \log\frac{1}{\mu(v)},
\]
and therefore
\begin{equation} \label{eqn:unit-energy-bound-simplified}
    \int_0^{\infty}\Ical_{\Htil}(\hh_{s,v})\diff s
    = \log\frac{1}{\mu(v)}.
\end{equation}

To see why dissipation controls heat flow, recall its edgewise form
\[
    \Ical_{\Htil}(\hh)
    =
    \sum_{uv\in E(\Htil)} c_{\Htil}(uv)
    \Bigl(h(u)-h(v)\Bigr)
    \Bigl(\log h(u)-\log h(v)\Bigr).
\]
Each summand contains the same temperature difference that drives
the flow across the corresponding edge.
For positive temperatures $a,b$, the logarithmic-mean inequality (see \Cref{lem:logarithmic-mean}) gives
\[
    (a-b)^2
    \leq
    \frac{a+b}{2}\,
    (a-b)(\log a-\log b).
\]
This relates the squared temperature difference to its contribution
to dissipation, with an additional factor measuring the local
temperature scale.
Applying Cauchy--Schwarz to the weighted edge sums makes this
connection precise. As shown in \Cref{lem:entropy-bound}, with
$\gg_{s,v}=\one+\hh_{s,v}$,
\[
    \left(\xx\tp|D_{\Htil}\hh_{s,v}|\right)^2
    \leq
    (\alphaalpha\tp\hh_{s,v})\Ical_{\Htil}(\hh_{s,v}),
\]
and
\[
    \left(\yy\tp|D_G\P_{G\to S}\tp\hh_{s,v}|\right)^2
    \leq
    (\betabeta\tp\gg_{s,v})\Ical_H(\gg_{s,v}),
\]
where $\alphaalpha$ and $\betabeta$ are the probability distributions
defined in that lemma.

Our choice of heat capacities, described below, ensures that
$\alphaalpha\tp\hh_{s,v}\leq3$ and
$\betabeta\tp\gg_{s,v}\leq4$.
Moreover, \Cref{lem:spectral-entropy} compares
$\Ical_H(\gg_{s,v})$ with $\Ical_{\Htil}(\hh_{s,v})$ at a cost of
$O\left(\kappa\log|S|\right)$.
Together, these estimates give
\begin{align} \label{eqn:entropy-bound-simplified}
    \begin{split}
    \left(\xx\tp|D_{\Htil}\hh_{s,v}|\right)^2
    &= O\left(\Ical_{\Htil}(\hh_{s,v})\right),\\
    \left(\yy\tp|D_G\P_{G\to S}\tp\hh_{s,v}|\right)^2
    &= O\left(\kappa\log|S|\,
              \Ical_{\Htil}(\hh_{s,v})\right).
    \end{split}
\end{align}
Consequently, the product of the two flow terms is bounded by
$O(\sqrt{\kappa\log|S|})$ times
$\Ical_{\Htil}(\hh_{s,v})$.
We can therefore control its time integral using the initial-potential
budget in \Cref{eqn:unit-energy-bound-simplified}.

\subsubsection{Putting It All Together} \label{subsub:sketch}

We now provide a sketch of the bound on $\left\|\overbar \Pi_{G \to \Htil} \right\|\sb{2}$ in \Cref{thm:one-way-heat}.

Using the upper bounds from \Cref{eqn:entropy-bound-simplified} in \Cref{eqn:hsv}, we have
\begin{align*}
    \xx\tp \left|D_{\Htil}L_{\Htil}\pinv \P_{G\to S} D_G\tp \right|\yy
    & = O\left( \sqrt{\kappa} \log^{1/2}{|S|} \right) \sum_{v\in S}\mu(v)\int_0^\infty
        \Ical_{\Htil}(\hh_{s,v}) \diff s \\
    & = O\left( \sqrt{\kappa} \log^{1/2}{|S|} \right) \sum_{v\in S}\mu(v) \log{\frac{1}{\mu(v)}} \tag{By \Cref{eqn:unit-energy-bound-simplified}} \\
    & = O\left( \sqrt{\kappa} \log^{3/2}{|S|} \right).
\end{align*}

The last equality in the sketch above follows from the standard upper bound on the Shannon entropy (see \Cref{lem:Shannon-entropy-bound}), which states that, for any probability distribution $\mumu$,
\[
    \sum_{v\in S}\mu(v) \log{\frac{1}{\mu(v)}} \leq \log{|S|}.
\]
This is a crucial step in our analysis; any heat capacity $\mumu$ gives the same upper bound as long as $\mumu$ is a strictly positive probability distribution.
This freedom enables us to choose $\mumu$ based on the vectors $\xx$ and $\yy$.
To define $\mumu$, we first define probability distributions $\alphaalpha \in \mathbb{R}_{\geq 0}^S$ and $\nunu \in \mathbb{R}_{\geq 0}^{V(G)}$ by
\begin{align*}
    \alpha(v) &\coloneq \frac12\sum_{\substack{e\in E(\Htil)\\v\in e}}x(e)^2
    \quad \text{for every $v\in S$,}
    \\
    \nu(v) &\coloneq \frac12\sum_{\substack{e\in E(G)\\v\in e}}y(e)^2
        \quad \text{for every $v\in V(G)$.}
\end{align*}
Since $\mumu$ is defined on $S$, we first map the distribution $\nunu$ to $S$ and set
\[
    \betabeta\coloneq\P_{G\to S}\nunu\in\mathbb{R}_{\geq0}^{S}.
\]
We show that $\alphaalpha$ and $\betabeta$ are probability distributions (see \Cref{lem:entropy-bound}), and define
\[
    \mumu\coloneq\frac{\alphaalpha+\betabeta+\one/|S|}{3}.
\]
The uniform component $\one/|S|$ ensures that $\mu(v) \geq 1/(3|S|)$ for every $v \in S$.
See \Cref{lem:spectral-entropy} for more technical details on our choice of $\mumu$ and \Cref{rmk:mass} for further discussion of the freedom in choosing $\mumu$.

\subsubsection{Structure of the Section}
We define the heat kernel in \Cref{subsec:heat-kernel}, where we also prove \Cref{eq:heat-kernel-integral}.
We then define the potential and its dissipation in \Cref{subsec:entropy}.
The bounds in \Cref{eqn:entropy-bound-simplified} are proved in \Cref{subsec:bound,subsec:spectral-bound}.
Finally, we prove \Cref{thm:one-way-heat} in \Cref{subsec:proof-one-way-heat}.

\subsection{The Heat Propagator and Heat Kernel} \label{subsec:heat-kernel}

In this subsection, we prove the following lemma.

\begin{restatable}{lemma}{heatkernel} \label{lem:heat-kernel}
    In the setting of \Cref{thm:one-way-heat,def:DG}, choose any fixed heat capacity $\mumu$ on $S$, and let $H_t$ be the resulting heat kernel of $\Htil$.
    Then
    \[
        D_{\Htil}L_{\Htil}\pinv \P_{G\to S} D_G\tp 
        =\int_0^{\infty}D_{\Htil}H_t \P_{G\to S} D_G\tp \,\diff t.
    \]
    
    Similarly, for the heat kernel $H_t$ of $H$,
    \[
        D_{G}\P_{G\to S}\tp L_{H}\pinv D_{\Htil}\tp 
        =\int_0^{\infty}D_{G}\P_{G\to S}\tp H_tD_{\Htil}\tp \,\diff t.
    \]
\end{restatable}

This identity connects two familiar processes.
In an electrical network, a fixed demand induces a steady flow on each edge.
In an isolated heat system, we deposit energy once and observe the system evolve until the temperatures become equal.
\Cref{lem:heat-kernel} states that integrating the corresponding heat flows recovers the electrical response.

The heat kernel $H_t$ maps the initial energy on the vertices to their temperatures at time $t$.
To understand this operator, first consider a single vertex $u\in V(G)$ with heat capacity $\mu(u)$.
Its energy is $\mu(u)T_t(u)$, so the same energy deposit produces a larger temperature increase when the heat capacity is smaller.
Along an edge $uv$, energy enters $u$ from $v$ at rate $c_{G}(uv)(T_t(v)-T_t(u))$,
i.e., energy moves from hotter vertices to cooler ones, with the conductance controlling how readily it crosses an edge.
Summing these contributions gives Fourier's heat equation at $u$ as
\[
    \mu(u) \frac{d}{d t} T_t(u)
    = \sum_{v\neq u} c_{G}(uv) \Bigl(T_t(v)-T_t(u)\Bigr)
    = -\bigl(L_G \TT_t\bigr)(u).
\]
For the whole graph, this becomes \Cref{eqn:Fourier},
\[ 
    M \frac{d}{d t} \TT_t = - L_G \TT_t.
\]

\subsubsection{The Heat Propagator}

To solve \Cref{eqn:Fourier}, we first rearrange it as
\begin{equation} \label{eqn:Q}
    \frac{d}{d t} \TT_t = Q \TT_t
    \quad \text{where} \quad Q = -M^{-1} L_G.
\end{equation}
The solution is
\[
    \TT_t = P_t\TT_0
    \quad \text{where} \quad P_t \coloneq e^{tQ} = e^{-tM^{-1}L_G}.
\]
We call $P_t$ the \emph{heat propagator}, formalized below.

\begin{restatable}[Heat propagator]{definition}{heatpropagatordef} \label{def:heat-propagator}
    Given a graph $G$ with conductances, let
    $\mumu \in \mathbb{R}_{>0}^{V(G)}$ be the heat capacity. %
    Write $M=\diag(\mumu)$ and $Q=-M^{-1}L_G$.
    For time $t \geq 0$, the heat propagator is
    \begin{equation} \label{eqn:heat-propagator}
        P_t \coloneq e^{tQ}=e^{-tM^{-1}L_G},
    \end{equation}
    which maps an initial temperature vector $\TT_0$ to the temperature vector $\TT_t=P_t\TT_0$ at time $t$.

    Here, $e^{tQ}=\sum_{j=0}^{\infty}t^jQ^j/j!$ is the matrix exponential with $Q^0=I$.
\end{restatable}

\begin{remark} \label{rmk:unique}
We remark that the vector $\TT_t=P_t\TT_0$ is the unique solution to \Cref{eqn:Fourier} with initial temperature vector $\TT_0$.
Indeed, if $\SS_t$ is any such solution, then, by \Cref{eqn:Q},
\[
    \frac{d}{dt}\left(e^{-tQ}\SS_t\right)
    = -Qe^{-tQ}\SS_t + e^{-tQ}\frac{d}{dt} \SS_t
    = -Qe^{-tQ}\SS_t + e^{-tQ}Q\SS_t = 0.
\]
Hence, $e^{-tQ}\SS_t=\TT_0$, and therefore $\SS_t=e^{tQ}\TT_0$.
\end{remark}

The following two properties show the averaging and time-evolution behavior of the heat propagator.
As we discuss after the proof, they also lead to a random-walk interpretation of $P_t$.

\begin{claim} \label{clm:probablity-matrix-Pt}
    Let $P_t$ be the heat propagator of $G$, as defined in \Cref{def:heat-propagator}.
    For $s,t\geq 0$, the following properties hold.
    \begin{enumerate}
        \item
            $P_t$ is a probability matrix.
            i.e., $P_t\one=\one$ and $P_t(u,v)\geq 0$ for all vertices $u,v \in V(G)$.
        \item
            Evolving for time $t$ and then for time $s$ is the same as evolving for time $t+s$.
            i.e., $P_{t+s}=P_sP_t$.
    \end{enumerate}
\end{claim}

\begin{proof}
    We prove the two properties in order.
    \begin{enumerate}
        \item
            Define
            \[
                r(u)\coloneq \frac{\sum_{v\neq u}c_{G}(uv)}{\mu(u)}.
            \]
            By \Cref{eqn:Q}, $Q(u,u)=-r(u)$ and $Q(u,v)=c_{G}(uv)/\mu(u)$ for $v\neq u$.
            Choose $a>0$ with $a\geq\max_x r(x)$.
            Then $R\coloneq I+Q/a$ is entrywise nonnegative, and $R\one=\one$ since $Q\one=0$.
            For any vector $\ff\in\mathbb R^{V(G)}$,
            \[
                \bigl(R\ff\bigr)(u)
                =\left(1-\frac{r(u)}a\right)f(u)
                +\sum_{v\neq u}\frac{c_{G}(uv)}{a\mu(u)}f(v)
                = f(u) + \frac{1}{a\mu(u)} \sum_{v\neq u} c_{G}(uv) \Bigl( f(v) - f(u) \Bigr).
            \]
            Thus, $(R\ff)(u)$ is a weighted average of the values at $u$ and its neighbors; $R$ redistributes the values of $\ff$ among the vertices of the network.
            Consequently, every power $R^k$, including $R^0=I$, is entrywise nonnegative and satisfies $R^k\one=\one$.

            Substituting $Q=a(R-I)$ into \Cref{eqn:heat-propagator} gives
            \[
                P_t=e^{at(R - I)} = e^{-at} \sum_{k=0}^{\infty}\frac{(at)^k}{k!}R^k.
            \]
            In particular, since $R^k\one=\one$, we have
            \[
                P_t\one=e^{-at}\sum_{k=0}^{\infty}\frac{(at)^k}{k!}\one=\one.
            \]
        \item
            Since both factors are exponentials of the same matrix,
            \[
                P_{t+s}=e^{(t+s)Q}=e^{sQ}e^{tQ}=P_sP_t.
            \qedhere
            \]
    \end{enumerate}
\end{proof}

The expansion in the proof of \Cref{clm:probablity-matrix-Pt} gives a useful random-walk interpretation.
Use $R=I+Q/a$ as the transition matrix; from vertex $u$, one step moves to vertex $v$ with probability $R(u,v)$.
In particular, the walk stays at $u$ with probability $1-r(u)/a$.
There are two equivalent ways to describe the walk up to time $t$.
\begin{enumerate}
    \item
        Draw $k$ from the Poisson distribution $\Poisson(at)$, and then take $k$ steps according to $R$.
        The transition matrix from time $0$ to time $t$ is
        \[
            e^{-at}\sum_{k=0}^{\infty}\frac{(at)^k}{k!}R^k= e^{-at} e^{atR} = P_t.
        \]
    \item
        Run a clock with independent waiting times drawn from the distribution $\Exp(a)$.
        Whenever the clock rings, take one step according to $R$; stop observing at time $t$.
        Each waiting time has mean $1/a$, so the expected number of clock rings by time $t$ is $at$.
        The number of rings has distribution $\Poisson(at)$, giving the first description.
\end{enumerate}

\begin{observation} \label{obs:random-walk-Pt}
    The heat propagator $P_t$ of \Cref{def:heat-propagator} has the following random-walk interpretation.
    For vertices $u,v\in V(G)$, $P_t(u,v)$ is the probability that either of the walks above is at $v$ at time $t$, having started at $u$ at time $0$.
\end{observation}

This immediately gives the following corollary.

\begin{corollary} \label{cor:Pt-row-sum-one}
    Each row of $P_t$ is a probability distribution, and each temperature $T_t(u)$ of $u$ at time $t$ is a weighted average of the initial temperature $\TT_0$.
    Moreover, by the connectedness of the graph, every entry of $P_t$ is strictly positive for every $t > 0$.
\end{corollary}

The following corollary is consistent with the physical intuition that the evolved temperature in an isolated graph cannot exceed the maximum initial temperature or fall below the minimum initial temperature.

\begin{corollary}[Maximum principle] \label{cor:maximum-principle}
    For every $t\geq 0$ and $u\in V(G)$,
    \[
        \min_{v \in V(G)} T_0(v)\leq T_t(u)\leq\max_{v\in V(G)} T_0(v).
    \]
\end{corollary}

The matrix $P_t$ need not be symmetric when the heat capacities differ.
Nevertheless, its asymmetry is exactly balanced by these heat capacities, as formalized below.

\begin{claim} \label{clm:asymmetric-Pt}
    With the notation of \Cref{def:heat-propagator},
    \begin{equation} \label{eqn:asymmetric-Pt}
        MP_t=P_t\tp M.
    \end{equation}
    Equivalently, $\mu(u)P_t(u,v)=\mu(v)P_t(v,u)$ for all vertices $u,v$.
\end{claim}
\begin{proof}
    By \Cref{eqn:Q} and the symmetry of $L_G$,
    \[
        MQ=-L_G=Q\tp M.
    \]
    Induction gives $MQ^j=(Q\tp )^jM$ for every integer $j\geq 0$.
    Expanding the matrix exponential of \Cref{def:heat-propagator} therefore gives
    \[
        MP_t
        =\sum_{j=0}^{\infty}\frac{t^jMQ^j}{j!}
        =\sum_{j=0}^{\infty}\frac{t^j(Q\tp )^jM}{j!}
        =P_t\tp M.
        \qedhere
    \]
\end{proof}

This balance also shows that there is no loss of energy in an isolated system, as formulated below.

\begin{corollary}[Energy Conservation] \label{cor:energy-conservation}
    For every $t\geq 0$, the total energy stored on $V(G)$ is conserved.
    i.e.,
    \[
        \mumu\tp P_t=\mumu\tp .
    \]
    Specifically, the total energy remains unchanged.
    i.e., $\mumu\tp \TT_t = \mumu\tp \TT_0$ at every time $t \geq 0$.
\end{corollary}
\begin{proof}
    By Item~1 of \Cref{clm:probablity-matrix-Pt} and \Cref{clm:asymmetric-Pt},
    \[
        \mumu\tp P_t=\one\tp MP_t=\one\tp P_t\tp M
        =(P_t\one)\tp M=\one\tp M=\mumu\tp .
    \]
    Energy conservation then follows by multiplying the above equation by $\TT_0$ from the right-hand side and using \Cref{def:heat-propagator}.
\end{proof}

\subsubsection{The Heat Kernel}
As discussed above, $P_t$ need not be symmetric, and using it in our computations may cause difficulties.
To overcome this issue, we define the heat kernel below.

\begin{restatable}[Heat Kernel]{definition}{heatkerneldef} \label{def:heat-kernel}
    In the setting of \Cref{def:heat-propagator}, the heat kernel is
    \[
        H_t\coloneq P_tM^{-1}=e^{tQ}M^{-1},
    \]
    which maps the initial energy vector $M\TT_0$ to the temperature vector $\TT_t$.
\end{restatable}
\begin{remark} \label{rmk:Ht-symmetric}
Unlike $P_t$, the heat kernel is symmetric since, by \Cref{eqn:asymmetric-Pt},
\[
    H_t\tp =M^{-1}P_t\tp 
    =M^{-1}(MP_tM^{-1})=P_tM^{-1}=H_t.
\]
\end{remark}
We will frequently use the individual columns of $H_t$, each of which represents the response to a single initial energy deposit, as defined below.

\begin{restatable}[Vector $\hh_{t,v}$]{definition}{htvdef} \label{def:htv}
    For a vertex $v\in V(G)$ and time $t\geq0$, define
    \[
        \hh_{t,v}\coloneq H_t\bb_v\in\mathbb{R}_{\geq0}^{V(G)},
    \]
    where $\bb_v$ is the standard basis vector at $v$.
    Thus, $\hh_{t,v}$ is the column of $H_t$ indexed by $v$.
    Equivalently, $\hh_{t,v}$ records the temperatures at time $t$ after placing one unit of energy at $v$ and no energy elsewhere at time $0$.
\end{restatable}

The following properties describe how these responses to a single initial energy deposit combine and how they settle over time.

\begin{restatable}[Heat Kernel Properties]{claim}{heatkernelproperties} \label{clm:heat-kernel-properties}
    In the setting of \Cref{def:heat-kernel}, for $s,t\geq0$,
    \begin{enumerate}
        \item $H_t$ is entrywise nonnegative.
        \item $H_{t+s}=H_tMH_s$.
            In particular, $H_{2s}=H_sMH_s$.
        \item Each column of $H_t$ has total energy one.
            i.e., $\mumu\tp H_t=\one\tp $.
            Consequently, for all $u,v \in V(G)$,
            \begin{equation} \label{eqn:Ttv-bound}
                \mumu\tp \hh_{t,v}=1,
                \qquad
                0\leq h_{t,v}(u)\leq\frac1{\mu(u)}.
            \end{equation}
        \item $H_t\to\one\one\tp $ and $\hh_{t,v}\to\one$ as $t\to\infty$.
    \end{enumerate}
\end{restatable}

\begin{proof}
    We prove the properties in order.
    \begin{enumerate}
        \item
            Both $P_t$ and $M^{-1}$ are entrywise nonnegative, so their product $H_t=P_tM^{-1}$ is also entrywise nonnegative.
        \item
            By \Cref{def:heat-propagator,def:heat-kernel} and Item~2 of \Cref{clm:probablity-matrix-Pt},
            \[
                H_tMH_s=(P_tM^{-1})M(P_sM^{-1})
                =P_tP_sM^{-1}=H_{t+s}.
            \]
        \item
            By \Cref{cor:energy-conservation},
            \[
                \mumu\tp H_t=\mumu\tp P_tM^{-1}
                =\mumu\tp M^{-1}=\one\tp .
            \]
            Thus, $\mumu\tp \hh_{t,v}=1$ for every $v \in V(G)$ since $\hh_{t,v}$ is a column of $H_t$.
            Since all entries of $\hh_{t,v}$ are nonnegative, each contribution satisfies
            $\mu(u)h_{t,v}(u)\leq 1$, proving \Cref{eqn:Ttv-bound}.
        \item
            Consider any initial temperature vector $\TT_0$.
            Let $T_t^{\max}$ and $T_t^{\min}$ be the maximum and minimum temperatures at time $t$, and write
            $\Delta T_t\coloneq T_t^{\max}-T_t^{\min}$.
            We show that this gap shrinks geometrically over time.

            First, note that $P_1(u,v)>0$ for every pair of vertices $u,v \in V(G)$ by \Cref{cor:Pt-row-sum-one}.
            
            With $n=|V(G)|$, define
            \[
                \theta\coloneq n\min_{u,v}P_1(u,v).
            \]
            Since $P_1$ has positive entries, we have $\theta > 0$.

            We first show that $\theta \leq 1$.
            For every $u,v \in V(G)$, define $r_{uv}$ by
            \[
                P_1(u,v)=\frac{\theta}{n}+r_{uv},
                \qquad r_{uv}\geq 0.
            \]
            Moreover, by \Cref{cor:Pt-row-sum-one}, every row of $P_1$ sums to one.
            Thus,
            \begin{equation} \label{eqn:rxy}
                1 = \sum_{v \in V(G)} P_1(u,v) = \theta + \sum_{v \in V(G)} r_{uv}.
            \end{equation}
            Since $\sum_{v \in V(G)} r_{uv} \geq 0$, it follows that $\theta \leq 1$.
 
            Now, since
            \[
                \TT_{t+1} = P_{t+1}\TT_0 = P_1 P_t \TT_0 = P_1 \TT_t,
            \]
            it follows that
            \[
                T_{t+1}(u)
                =\sum_{v \in V(G)} P_1(u,v)T_t(v)
                =\theta\sum_v\frac{T_t(v)}n+\sum_v r_{uv}T_t(v).
            \]
            The first term is shared by every vertex $u \in V(G)$.
            For the second term, using \Cref{eqn:rxy}, we have
            \begin{align*}
                \sum_{v\in V(G)} r_{uv} T_t(v) & \leq  \sum_{v\in V(G)} r_{uv} T_t^{\max} = (1 - \theta) T_t^{\max},
                \\
                \sum_{v\in V(G)} r_{uv} T_t(v) & \geq  \sum_{v\in V(G)} r_{uv} T_t^{\min} = (1 - \theta) T_t^{\min}.
            \end{align*}
            Thus,
            \[
                \theta\sum_v\frac{T_t(v)}n+(1-\theta)T_t^{\min}
                \leq T_{t+1}(u)
                \leq\theta\sum_v\frac{T_t(v)}n+(1-\theta)T_t^{\max}.
            \]
            Subtracting the lower endpoint from the upper endpoint gives
            \[
                \Delta T_{t+1}\leq(1-\theta)\Delta T_t.
            \]
            Iteration results in geometric decay at integer times.
            Hence, together with the maximum principle between integer times, $\Delta T_t\to 0$ as $t\to\infty$.

            Energy conservation and \Cref{cor:maximum-principle} identify the common limiting temperature; since $\mumu\tp \one=1$, the fixed weighted average $\mumu\tp \TT_0$ lies between $T_t^{\min}$ and $T_t^{\max}$.
            Every temperature therefore approaches $\mumu\tp \TT_0$ as the gap shrinks.
            For $\hh_{t,v}$, this average is $1$ by Item~3 of this claim.
            Hence $\hh_{t,v}\to\one$.
            Applying this to every column gives $H_t\to\one\one\tp $.
        \qedhere
    \end{enumerate}
\end{proof}

We conclude by connecting the random-walk probabilities of $P_t$ to the internal energies at time $t$.

\begin{observation}
    With the notation of \Cref{def:heat-propagator,def:heat-kernel}, for vertices $u,v\in V(G)$, \Cref{clm:asymmetric-Pt} gives
    \[
        P_t(u,v)=\frac{\mu(v)}{\mu(u)}P_t(v,u)
        =\mu(v)H_t(v,u).
    \]
    Thus, $P_t(u,v)$ is both the probability that the walk started at $u$ is at $v$ at time $t$ and the energy stored at $v$ at time $t$ after depositing one unit of energy at $u$ at time $0$.
\end{observation}

\subsubsection{Proof of Lemma~\ref{lem:heat-kernel}}

We are now ready to prove \Cref{lem:heat-kernel}.
For the two identities, we use the heat kernels of $\Htil$ and $H$, respectively; both graphs have vertex set $S$.
Note that the pairs of outer factors $D_{\Htil},\P_{G\to S}D_G\tp$ and $D_G\P_{G\to S}\tp,D_{\Htil}\tp$ are essential, since the integral of $H_t$ alone diverges because its limit is the nonzero constant matrix $\one\one\tp $ (by Item~4 of \Cref{clm:heat-kernel-properties}).

\heatkernel*

\begin{proof}
    For the first equality, \Cref{def:heat-kernel} gives
    \begin{align*}
        \frac{d}{dt}\left(L_{\Htil}\pinv M H_t\right) & = \frac{d}{dt}\left[L_{\Htil}\pinv M \Bigl( \sum_{j=0}^{\infty} \frac{t^j (-M^{-1}L_{\Htil})^j}{j!} \Bigr) M^{-1}\right]
        \\
        &= L_{\Htil}\pinv M \Bigl( \sum_{j=1}^{\infty} \frac{t^{j-1} (-M^{-1}L_{\Htil})^j}{(j-1)!} \Bigr) M^{-1}
        \\
        &= L_{\Htil}\pinv M (-M^{-1}L_{\Htil}) \Bigl( \sum_{j=0}^{\infty} \frac{t^{j} (-M^{-1}L_{\Htil})^j}{j!} \Bigr) M^{-1}
        \\
        &=  - L_{\Htil}\pinv L_{\Htil} H_t.
    \end{align*}
    Since $L_{\Htil}\pinv L_{\Htil}$ is the orthogonal projection onto $\one^\perp$ and $D_{\Htil}\one=0$, we have $D_{\Htil}L_{\Htil}\pinv L_{\Htil}=D_{\Htil}$.
    Thus,
    \[
        \frac{d}{dt} \left( D_{\Htil}L_{\Htil}\pinv  MH_t \P_{G\to S} D_G\tp  \right) = - D_{\Htil}H_t \P_{G\to S} D_G\tp .
    \]
    Integrating from $0$ to $T$ and using $M H_0 = I$, we have
    \begin{align*}
        \int_{0}^{T} D_{\Htil}H_t \P_{G\to S} D_G\tp  \diff t 
        & = D_{\Htil}L_{\Htil}\pinv  MH_0 \P_{G\to S} D_G\tp  - D_{\Htil}L_{\Htil}\pinv  MH_T \P_{G\to S} D_G\tp  
        \\
        &= D_{\Htil}L_{\Htil}\pinv \P_{G\to S} D_G\tp  - D_{\Htil}L_{\Htil}\pinv  MH_T \P_{G\to S} D_G\tp .
    \end{align*}
    By \Cref{clm:heat-kernel-properties}, $H_t\rightarrow\one\one\tp $.
    Since $D_G\one=0$ and $\P_{G\to S}\tp\one=\one$, the last term converges to zero as $T\rightarrow\infty$.
    Hence,
    \[
        \int_{0}^{\infty} D_{\Htil}H_t \P_{G\to S} D_G\tp  \diff t = D_{\Htil}L_{\Htil}\pinv \P_{G\to S} D_G\tp .
    \]
    
    The second equality follows by the same argument: the heat kernel $H_t$ of $H$ converges to $\one\one\tp $, $M H_0 = I$, and the corresponding gradient matrices annihilate $\one$ by \Cref{def:DG}.
\end{proof}

\subsection{Potential and Its Dissipation} \label{subsec:entropy}

In this subsection, we prove the following lemma.
The key idea is that heat diffusion expends a finite entropy budget; the total dissipation over the entire evolution equals the potential of the initial state.

\begin{restatable}[\protect{Integrated Dissipation \cite[Lemma 3.3]{Gurel-Gurevich:2026aa}, rephrased}]{lemma}{integrateddissipation} \label{lem:integrated-dissipation}
    For a graph $G$ with conductances, fix a heat capacity vector $\mumu$ on $V(G)$ with $\mumu\tp \one=1$, and let $\TT_0\in\mathbb{R}_{\geq0}^{V(G)}$ satisfy $\mumu\tp \TT_0=1$.
    For the temperature vector $\TT_t=P_t\TT_0$ defined in \Cref{def:heat-propagator},
    \[
        \int_0^\infty\Ical_G(\TT_t)\,\diff t
        =\int_0^\infty\Ical_G(P_t\TT_0)\,\diff t
        =\Phi_{\mumu}(\TT_0),
    \]
    where $\Phi_{\mumu}(\TT_0)$ is the potential of $\TT_0$ with respect to $\mumu$, as defined in \Cref{def:relative-entropy}, and $\Ical_G(\TT_t)$ is the potential dissipation of $G$, as defined in \Cref{def:relative-entropy-dissipation}.

    In particular, for the unit energy pulse at $u \in V(G)$ with temperature $\hh_{t,u}$ at time $t$,
    \begin{equation} \label{eqn:unit-energy-bound}
        \int_0^\infty\Ical_G(\hh_{t,u})\,\diff t
        =\int_0^\infty\Ical_G(H_t\bb_u)\,\diff t
        =\log\frac1{\mu(u)}.
    \end{equation}
\end{restatable}

We first recall the \emph{Shannon entropy}.
For a probability distribution $\mumu$, Shannon entropy measures how spread out $\mumu$ is.
It is zero when all the probability is concentrated at a single vertex and maximal when every vertex receives the same share.
Equivalently, it measures the uncertainty in the location of a vertex drawn from the probability distribution $\mumu$.

\begin{definition}[Shannon Entropy] \label{def:Shannon-entropy}
    Given a probability distribution $\mumu \in \mathbb{R}_{\geq 0}^{V(G)}$ with $\mumu\tp \one=1$, its Shannon entropy is
    \[
        \Ent(\mumu) \coloneq \sum_{v\in V(G)} \mu(v) \log{\frac{1}{\mu(v)}},
    \]
    where a term with $\mu(v)=0$ is interpreted as zero.
\end{definition}

The following bound shows that the uniform distribution has the largest entropy.

\begin{lemma}[\cite{Shannon:1948aa}] \label{lem:Shannon-entropy-bound}
    Using the terminology of \Cref{def:Shannon-entropy}, for an $n$-vertex graph $G$,
    \[
        0 \leq \Ent(\mumu) \leq \log n.
    \]
\end{lemma}

In our setting, the energy at vertex $v$ is $q_t(v)=\mu(v)T_t(v)$.
At the stationary state, all temperatures are equal to one, so the energy at stationarity is $\mumu$, which need not be uniform.
Thus, the Shannon entropy of $\qq_t$ need not increase during diffusion.
The quantity that tracks progress toward the stationary state is instead the potential of $\qq_t$ with respect to $\mumu$.
As we will see later, Shannon entropy enters the proof through the budget obtained by averaging.

We now define the potential, also called the \emph{Kullback-Leibler (KL) divergence}.
It compares the current energy $\qq_t$ with the stationary energy $\mumu$.
Since $q_t(v)/\mu(v)=T_t(v)$, this comparison can also be written directly in terms of the temperatures.

\begin{restatable}[Potential $\Phi_{\mumu}(\TT_t)$]{definition}{relativeentropydef} \label{def:relative-entropy}
    Let $\qq_t\in\mathbb{R}_{\geq0}^{V(G)}$ be an energy distribution with $\qq_t\tp \one=1$, and let $\mumu\in\mathbb{R}_{>0}^{V(G)}$ be a heat capacity vector with $\mumu\tp \one=1$.
    The potential of $\TT_t$ with respect to $\mumu$ is
    \[
        \Phi_{\mumu}(\TT_t) \coloneq 
        \sum_{v \in V(G)} q_t(v)\log\frac{q_t(v)}{\mu(v)}
        =\sum_{v \in V(G)} \mu(v)T_t(v)\log T_t(v),
    \]
    with the convention $0\log0=0$.
\end{restatable}

\begin{remark} \label{rmk:potential}
    The potential is nonnegative; by the nonnegativity of the function $F(u)\coloneq u\log u-u+1$ for $u\geq0$,
    \begin{align*}
        \Phi_{\mumu}(\TT_t)
        &=\sum_{v \in V(G)} \mu(v)T_t(v)\log T_t(v)
          -\sum_{v \in V(G)} \mu(v)T_t(v)+\sum_{v \in V(G)}\mu(v)\\
        &=\sum_{v \in V(G)} \mu(v)F\bigl(T_t(v)\bigr)\\
        &\geq0.
    \end{align*}
    Since every $\mu(v)$ is positive, equality holds exactly when $\TT_t=\one$, or equivalently when $\qq_t=\mumu$.
    Thus, potential measures the divergence from the stationary state.
\end{remark}

Energy diffusion decreases potential, even though individual terms in its defining sum may increase.
To see why, consider an edge $uv$ with $T_t(u)>T_t(v)>0$.
Differentiating $\mu(u)T_t(u)\log T_t(u)$ in \Cref{def:relative-entropy} with respect to the energy $\mu(u)T_t(u)$ gives $\log T_t(u)+1$; if energy moves from $u$ to $v$ at rate $\delta$, the contribution of this transfer across $uv$ to the entropy derivative is
\[
    -\delta\Bigl(\log T_t(u)+1\Bigr)
    +\delta\Bigl(\log T_t(v)+1\Bigr)
    =-\delta\Bigl(\log T_t(u)-\log T_t(v)\Bigr)<0.
\]
The heat capacity factors therefore cancel.
By Fourier's equation in \Cref{eqn:Fourier}, the transfer rate is
\[
    \delta=c_{G}(uv)\Bigl(T_t(u)-T_t(v)\Bigr).
\]
Summing over all edges gives the total rate of entropy loss
\[
    \sum_{uv\in E(G)}c_{G}(uv)
    \Bigl(T_t(u)-T_t(v)\Bigr)
    \Bigl(\log T_t(u)-\log T_t(v)\Bigr).
\]
This is the \emph{potential dissipation}.

\begin{restatable}[Potential Dissipation]{definition}{relativeentropydissipation} \label{def:relative-entropy-dissipation}
    For a strictly positive vector $\ff\in\mathbb{R}_{>0}^{V(G)}$, define the potential dissipation by
    \[
        \Ical_G(\ff)\coloneq\ff\tp L_G\log\ff,
    \]
    where the logarithm is taken entrywise.
    Along the heat evolution $\TT_t=P_t\TT_0$ of a nonnegative initial temperature vector with $\mumu\tp\TT_0=1$, this functional satisfies, for $t>0$,
    \begin{equation} \label{eqn:relative-entropy-derivative}
        \Ical_G(\TT_t) = -\frac{d}{dt}\Phi_{\mumu}(\TT_t).
    \end{equation}
    i.e., $\Ical_G(\TT_t)$ is the rate at which the potential $\Phi_{\mumu}(\TT_t)$ of $G$ decreases at time $t$.
\end{restatable}

\begin{remark} \label{rmk:relative-entropy-dissipation}
    By the discussion above, for $t>0$ we have
    \[
        \Ical_G(\TT_t)
        =\TT_t\tp L_G\log\TT_t
        =\sum_{uv\in E(G)}c_{G}(uv)
        \Bigl(T_t(u)-T_t(v)\Bigr)
        \Bigl(\log T_t(u)-\log T_t(v)\Bigr),
    \]
    where the logarithm is taken entrywise.
    Moreover, since $\Ical_G(\TT_t) \geq 0$ by the equation above, it follows from \Cref{def:relative-entropy-dissipation} that $\Phi_{\mumu}(\TT_t)$ is nonincreasing.
\end{remark}

We can now integrate this identity to obtain the entropy budget for the entire evolution.
This proves \Cref{lem:integrated-dissipation}.

\begin{proof}[Proof of \Cref{lem:integrated-dissipation}]
    By integrating \Cref{eqn:relative-entropy-derivative} from time $T = 0$ to $T = \infty$, we obtain
    \[
        \int_{0}^{\infty} \Ical_G(\TT_t) \diff t = \Phi_{\mumu} (\TT_0) - \Phi_{\mumu} (\TT_{\infty}) = \Phi_{\mumu} (\TT_0),
    \]
    where the last equality follows since $\TT_t \rightarrow \one$ as $t \rightarrow \infty$, and thus $\Phi_{\mumu} (\TT_{\infty}) = 0$.

    The second equation follows from the discussion above since $\hh_{t,u} \rightarrow \one$ as $t \rightarrow \infty$ and
    \[
        \Phi_{\mumu} (\hh_{0,u}) = \sum_{v \in V(G)} \mu(v)h_{0,u}(v) \log{h_{0,u}(v)} = - \log{\mu(u)}.
    \qedhere
    \]
\end{proof}

\begin{remark} \label{rmk:mass}
    Write $n=|V(G)|$. The heat capacity $\mumu$ influences both the speed of diffusion and the entropy budget of an individual pulse; by \Cref{eqn:unit-energy-bound}, a pulse at $v$ has total dissipation $-\log\mu(v)$, which can exceed $\log n$.
    However, its average, when the initial vertex is drawn according to $\mumu$, always satisfies
    \[
        \sum_{v\in V(G)} \mu(v)\int_0^\infty\Ical_G(\hh_{t,v})\diff t
        =\Ent(\mumu)\leq\log n.
    \]
    This is the bound used in the proof of \Cref{thm:one-way-heat}.
    We are free to choose any heat capacity with $\mumu\tp \one=1$, provided it is fixed before the heat evolution begins.
    In particular, the choice used in the proof of \Cref{thm:one-way-heat} satisfies $\mu(v)\geq1/(3|S|)$ on the $k=|S|$ terminals, so each pulse also has total dissipation at most $\log(3k)$.
\end{remark}

\subsection{Proving the Bounds} \label{subsec:bound}

We now prove the upper bounds in \Cref{eqn:entropy-bound-simplified} in this subsection and the next.
Specifically, we prove the following lemma in this subsection.

\begin{restatable}{lemma}{entropybound} \label{lem:entropy-bound}
    In the setting of \Cref{thm:one-way-heat,def:DG}, let $\xx\in\mathbb{R}_{\geq0}^{E(\Htil)}$ and $\yy\in\mathbb{R}_{\geq0}^{E(G)}$ be vectors satisfying $\|\xx\|\sb{2}=\|\yy\|\sb{2}=1$.
    Define $\alphaalpha\in\mathbb{R}_{\geq0}^{S}$ and $\nunu\in\mathbb{R}_{\geq0}^{V(G)}$ by
    \begin{align*}
        \alpha(v) & \coloneq\frac12\sum_{\substack{e\in E(\Htil)\\v\in e}}x(e)^2
        \qquad \text{for every $v\in S$, and}
        \\
        \nu(v) & \coloneq\frac12\sum_{\substack{e\in E(G)\\v\in e}}y(e)^2
        \qquad \text{for every $v\in V(G)$.}
    \end{align*}
    Set
    \[
        \betabeta\coloneq\P_{G\to S}\nunu\in\mathbb{R}_{\geq0}^{S}.
    \]
    For any fixed heat capacity distribution on $S$, let $\hh_t \in \mathbb{R}^{S}_{> 0}$ be a positive vector and put $\gg_t=\one+\hh_t$.
    Then $\alphaalpha\tp \one=\nunu\tp \one=\betabeta\tp \one=1$, and for $t>0$,
    \begin{enumerate}
        \item 
            $\left(\xx\tp |D_{\Htil}\hh_t|\right)^2 \leq(\alphaalpha\tp \hh_t)\Ical_{\Htil}(\hh_t)$,
        \item 
            $\left(\yy\tp |D_G \P_{G\to S}\tp \hh_t|\right)^2 \leq(\betabeta\tp \gg_t)\Ical_H(\gg_t)$, and
        \item 
            $\left(\xx\tp |D_{\Htil}\hh_t|\right)^2 \leq 4\kappa (\alphaalpha\tp \hh_t)\Ical_{H}(\hh_t)$.
    \end{enumerate}
\end{restatable}

The key is to split each temperature difference into two factors: one records the local temperature scale, and the other records its contribution to dissipation.
The logarithmic mean gives exactly this factorization.

\begin{lemma}[\protect{Logarithmic Mean \cite[Lemma 3.2]{Gurel-Gurevich:2026aa}, rephrased}] \label{lem:logarithmic-mean}
    For $a,b>0$, define the logarithmic mean by
    \[
        \Lambda(a,b)=
        \begin{cases}
            \dfrac{a-b}{\log a-\log b},&a\ne b,\\[6pt]
            a,&a=b.
        \end{cases}
    \]
    Then
    \begin{equation}
        \Lambda(a,b)\leq\frac{a+b}{2}.
    \end{equation}
\end{lemma}

The definition of the logarithmic mean also gives the following identity.

\begin{corollary} \label{cor:logarithmic-mean}
    With the notation of \Cref{lem:logarithmic-mean}, for $a,b \geq 0$,
    \begin{equation}
        \frac{(a-b)^2}{\Lambda(a,b)}=(a-b)(\log a-\log b).
    \end{equation}
\end{corollary}

To prove \Cref{lem:entropy-bound}, we first establish a similar estimate on an arbitrary graph in the following claim.
The claim also motivates the definitions of the vectors $\alphaalpha$ and $\nunu$ in \Cref{lem:entropy-bound}.

\begin{claim} \label{clm:rho}
    Let $\ww\in\mathbb{R}_{\geq0}^{E(G)}$ satisfy $\|\ww\|\sb{2}=1$, and let $D\coloneq C_G^{1/2}B_G$.
    Define $\rhorho\in\mathbb{R}_{\geq0}^{V(G)}$ by
    \[
        \rho(v) \coloneq\frac12\sum_{e\in E(G):v\in e}w(e)^2
        \qquad \text{for every $v\in V(G)$.}
    \]
    Then $\rhorho\tp \one=1$, and for every strictly positive vector $\ff\in\mathbb{R}_{>0}^{V(G)}$,
    \begin{equation}
        \left(\ww\tp \left|D\ff\right|\right)^2
        \leq(\rhorho\tp \ff)\Ical_G(\ff).
    \end{equation}
\end{claim}
\begin{proof}
    Each edge contributes its squared weight twice to the sum over vertices, so
    \[
        \rhorho\tp \one=\frac12\sum_{v\in V(G)}\sum_{\substack{e\in E(G)\\v\in e}}w(e)^2
        =\sum_{e\in E(G)}w(e)^2=1.
    \]
    Next, write
    \[
        \ww\tp |D\ff|
        =\sum_{uv\in E(G)}w(uv)\sqrt{c_{G}(uv)}|f(u)-f(v)|
        =\sum_{uv\in E(G)}
        w(uv)\sqrt{\Lambda(f(u),f(v))}
        \frac{\sqrt{c_{G}(uv)}|f(u)-f(v)|}{\sqrt{\Lambda(f(u),f(v))}}.
    \]
    By Cauchy-Schwarz, followed by \Cref{lem:logarithmic-mean,cor:logarithmic-mean}, we obtain
    \begin{align*}
        \left(\ww\tp |D\ff|\right)^2
        &\leq
        \left(\sum_{uv\in E(G)}w(uv)^2\Lambda\Bigl(f(u),f(v)\Bigr)\right)
        \left(\sum_{uv\in E(G)}\frac{c_{G}(uv)\Bigl(f(u)-f(v)\Bigr)^2}{\Lambda\Bigl(f(u),f(v)\Bigr)}\right)\\
        &\leq
        \left(\frac12\sum_{uv\in E(G)}w(uv)^2\Bigl(f(u)+f(v)\Bigr)\right)
        \left(\sum_{uv\in E(G)}c_{G}(uv)\Bigl(f(u)-f(v)\Bigr)\Bigl(\log f(u)-\log f(v)\Bigr)\right)\\
        &=\left(\rhorho\tp \ff\right)\Ical_G\left(\ff\right).
    \end{align*}
    The last equality uses the definition of $\rhorho$ and \Cref{rmk:relative-entropy-dissipation}.
\end{proof}

We will also use the following claim.
For a graph $G$ and a vector $\ff$ on $V(G)$, we write $\Ecal_G(\ff)\coloneq\ff\tp L_G\ff$ for its Dirichlet energy.

\begin{claim} \label{clm:energy-dissipation}
    Let $U\geq1$.
    For $1\leq a,b\leq U$,
    \[
        (\sqrt a-\sqrt b)^2
        \leq(a-b)(\log a-\log b)
        \leq(4+\log U)(\sqrt a-\sqrt b)^2.
    \]
    The lower bound holds for all $a,b\geq 0$.
    In particular, for the positive vector $\hh_t$ of \Cref{lem:entropy-bound},
    \[
        \Ecal_{\Htil}(\sqrt{\hh_t})\leq\Ical_{\Htil}(\hh_t).
    \]
    The same inequality holds on any graph, including $H$.
\end{claim}

\begin{proof}
    If $a=b$, both sides are zero. Otherwise, by symmetry, assume $a>b$ and set $r\coloneq\sqrt{a/b}>1$. Then
    \begin{align*}
        \frac{(a-b)(\log a-\log b)}{(\sqrt a-\sqrt b)^2}
        &=\frac{\sqrt a+\sqrt b}{\sqrt a-\sqrt b}(\log a-\log b)\\
        &=\frac{r+1}{r-1}\,2\log r\\
        &=2\log r+4\frac{\log r}{r-1}.
    \end{align*}
    For $r \geq 1$, we use the inequalities
    \[
        \frac{r-1}{2(r+1)}\leq\log r\leq r-1.
    \]
    Thus,
    \[
        2\log r+4\frac{\log r}{r-1}
        \geq\frac{r-1}{r+1}+\frac{2}{r+1}=1,
    \]
    while, under the additional assumption $1\leq a,b\leq U$, we have
    \[
        2\log r+4\frac{\log r}{r-1}
        \leq2\log r+4\leq\log U+4.
    \]
    This proves the scalar inequalities. Summing the lower bound over the edges of $\Htil$ gives
    \begin{align*}
        \Ecal_{\Htil}(\sqrt{\hh_t})
        &=\sum_{uv\in E(\Htil)}c_{\Htil}(uv)
        \Bigl(\sqrt{h_t(u)}-\sqrt{h_t(v)}\Bigr)^2\\
        &\leq\sum_{uv\in E(\Htil)}c_{\Htil}(uv)
        \Bigl(h_t(u)-h_t(v)\Bigr)
        \Bigl(\log h_t(u)-\log h_t(v)\Bigr)\\
        &=\Ical_{\Htil}(\hh_t).
        \qedhere
    \end{align*}
\end{proof}

We now prove \Cref{lem:entropy-bound}.

\begin{proof}[Proof of \Cref{lem:entropy-bound}]
    The same endpoint-counting argument as in \Cref{clm:rho} gives
    $\alphaalpha\tp \one=\nunu\tp \one=1$.
    Moreover, $\betabeta=\P_{G\to S}\nunu$ is nonnegative, and the identity
    $(\P_{G\to S})\tp \one=\one$ gives
    \[
        \betabeta\tp \one
        =\nunu\tp (\P_{G\to S})\tp \one
        =\nunu\tp \one=1.
    \]
    Thus, $\alphaalpha$ and $\betabeta$ are probability distributions. We now prove the three estimates for $t>0$.
    \begin{enumerate}
        \item
            Apply \Cref{clm:rho} to $\Htil$ with $\ww=\xx$, $D = C_{\Htil}^{1/2} B_{\Htil} = D_{\Htil}$, and $\ff=\hh_t$.
            The vector $\hh_t$ is strictly positive by assumption.
            Thus,
            \[
                \left(\xx\tp |D_{\Htil}\hh_t|\right)^2
                \leq(\alphaalpha\tp \hh_t)\Ical_{\Htil}(\hh_t).
            \]
        \item
            Apply \Cref{clm:rho} to $G$ with $\ww=\yy$, $D= C_G^{1/2}B_G$, and
            $\ff=(\P_{G\to S})\tp \gg_t = \P_{G \to S}\tp \gg_t$.
            This is the harmonic voltage extension of $\gg_t$ from $S$ to $V(G)$.
            Since $\gg_t=\one+\hh_t\geq\one$, the nonnegativity of $(\P_{G\to S})\tp $ and
            $(\P_{G\to S})\tp \one=\one$ imply $\ff\geq\one$, so \Cref{clm:rho} applies.
            By the definition of $D_G$ and the fact that $D_G\one=0$,
            \[
                \left(\ww\tp |D\ff|\right)^2
                =\left(\yy\tp \left|C_G^{1/2}B_G \P_{G\to S}\tp \gg_t\right|\right)^2
                =\left(\yy\tp |D_G \P_{G\to S}\tp \gg_t|\right)^2
                =\left(\yy\tp |D_G \P_{G\to S}\tp \hh_t|\right)^2.
            \]
            The first factor on the right-hand side of \Cref{clm:rho} is
            \[
                \rhorho\tp  \ff = \nunu\tp \P_{G\to S}\tp \gg_t=\betabeta\tp \gg_t.
            \]
            For the $\Ical_{G}(\ff)$ factor, harmonicity gives
            \[
                L_G \P_{G \to S}\tp \gg_t = L_G\P_{G\to S}\tp \gg_t
                =\begin{bmatrix}L_H\gg_t\\0\end{bmatrix}.
            \]
            In other words, the extended voltage creates no demand at the eliminated vertices. Its terminal values remain $\gg_t$, and hence
            \begin{align*}
                \Ical_G(\ff)
                &= \left(L_G \ff \right)\tp  \log{\ff}\\
                &=\Bigl(L_G \P_{G\to S} \tp \gg_t\Bigr)\tp 
                \log\Bigl( \P_{G\to S} \tp \gg_t\Bigr)\\
                &=\begin{bmatrix}L_H\gg_t\\0\end{bmatrix}\tp
                \log\Bigl( \P_{G\to S} \tp \gg_t\Bigr)\\
                &=(L_H\gg_t)\tp \log\gg_t\\
                &=\Ical_H(\gg_t).
            \end{align*}
            Substituting these identities into \Cref{clm:rho} gives
            \[
                \left(\yy\tp |D_G \P_{G\to S}\tp \hh_t|\right)^2
                \leq(\betabeta\tp \gg_t)\Ical_H(\gg_t).
            \]
        \item 
            We use an approach similar to the proof of \Cref{clm:rho}.
            We have
            \begin{align*}
            \xx\tp \left|D_{\Htil}\hh_t\right|
            & =\sum_{uv\in E(\Htil)}x(uv)\sqrt{c_{\Htil}(uv)}\left|h_t(u)-h_t(v)\right| \\
            &=\sum_{uv\in E(\Htil)}
            x(uv)\sqrt{c_{\Htil}(uv)} \Bigl(\sqrt{h_t(u)}+\sqrt{h_t(v)}\Bigr) \left|\sqrt{h_t(u)}-\sqrt{h_t(v)}\right|.
            \end{align*}
            By Cauchy-Schwarz, the spectral approximation guarantee, and \Cref{clm:energy-dissipation}, we obtain
            \begin{align*}
                \left(\xx\tp \left|D_{\Htil}\hh_t\right|\right)^2
                &\leq
                \left(\sum_{uv\in E(\Htil)}x(uv)^2 \Bigl(\sqrt{h_t(u)}+\sqrt{h_t(v)}\Bigr)^2 \right)
                \left(\sum_{uv\in E(\Htil)} c_{\Htil}(uv) \Bigl(\sqrt{h_t(u)}-\sqrt{h_t(v)}\Bigr)^2 \right)\\
                &\leq
                \left(2\sum_{uv\in E(\Htil)}x(uv)^2\Bigl(h_t(u)+h_t(v)\Bigr)\right) \Ecal_{\Htil}\left(\sqrt{\hh_t}\right) \\
                &\leq
                4\kappa\left(\alphaalpha\tp \hh_t\right)\Ecal_{H}\left(\sqrt{\hh_t}\right) \\
                &\leq 
                4\kappa\left(\alphaalpha\tp \hh_t\right)\Ical_{H}\left(\hh_t\right).
            \end{align*}
            The second inequality uses the inequality $\left(\sqrt{h_t(u)}+\sqrt{h_t(v)}\right)^2 \leq 2\left(h_t(u) + h_t(v)\right)$.
        \qedhere
    \end{enumerate}
\end{proof}

\subsection{Spectral Bound for Potential Dissipation} \label{subsec:spectral-bound}

In this subsection, we show how the potential dissipations of $H$ and $\Htil$ are related to each other.

\begin{restatable}{lemma}{spectralentropy} \label{lem:spectral-entropy}
    In the setting of \Cref{thm:one-way-heat}, let $k=|S|$, and let $\alphaalpha,\betabeta$ be the distributions from \Cref{lem:entropy-bound}.
    Choose the fixed heat capacity distribution
    \[
        \mumu\coloneq\frac{\alphaalpha+\betabeta+\one/k}{3}.
    \]
    Let $\hh_t$ be a column of the heat kernel of $\Htil$ with this heat capacity distribution, and set $\gg_t=\one+\hh_t$.
    Then $\mumu\tp \one = 1$, and for $t>0$,
    \[
        \Ical_H(\gg_t)
        \leq O\Bigl(\kappa\log k\Bigr)\Ical_{\Htil}(\hh_t).
    \]
\end{restatable}

We use the following claim.

\begin{claim} \label{clm:entropy-energy}
    Let $\gg_t\coloneq\one+\hh_t$ be as in \Cref{lem:spectral-entropy}, and suppose $g_t(v)\leq U$ for every $v\in V(\Htil)$.
    Then
    \[
        \Ical_{\Htil}(\gg_t)\leq O(\log U)\Ecal_{\Htil}(\sqrt{\gg_t}),
    \]
    where the energy of a vector $\xx\in\mathbb{R}^{V(\Htil)}$ on $\Htil$ is
    \[
        \Ecal_{\Htil}(\xx)\coloneq\xx\tp L_{\Htil}\xx.
    \]
\end{claim}

\begin{proof}
    Since $\gg_t=\one+\hh_t$ and $\hh_t\geq0$, each entry of $\gg_t$ lies in $[1,U]$.
    Applying the upper bound of \Cref{clm:energy-dissipation} to each edge of $\Htil$ gives
    \begin{align*}
        \Ical_{\Htil}(\gg_t)
        &=\sum_{uv\in E({\Htil})}c_{\Htil}(uv)
        \Bigl(g_t(u)-g_t(v)\Bigr)
        \Bigl(\log g_t(u)-\log g_t(v)\Bigr)\\
        &\leq(4+\log U)\sum_{uv\in E({\Htil})}c_{\Htil}(uv)
        \Bigl(\sqrt{g_t(u)}-\sqrt{g_t(v)}\Bigr)^2\\
        &=(4+\log U)\Ecal_{\Htil}(\sqrt{\gg_t}).
    \qedhere
    \end{align*}
\end{proof}

We now prove \Cref{lem:spectral-entropy}.

\begin{proof}[Proof of \Cref{lem:spectral-entropy}]
    Using \Cref{lem:entropy-bound}, we have
    \[
        \mumu\tp \one = \frac{1}{3} \alphaalpha\tp \one + \frac{1}{3} \betabeta\tp \one + \frac{1}{3k} \one\tp \one = \frac{1}{3} + \frac{1}{3} + \frac{1}{3} = 1.
    \]

    By the definition of $\mumu$, every $u\in S$ satisfies $\mu(u)\geq1/(3k)$.
    Therefore, $h_t(u)\leq1/\mu(u)\leq3k$, and by Item~3 of \Cref{clm:heat-kernel-properties}, we may take $U=1+3k$.
    Applying the edgewise estimate in the proof of \Cref{clm:entropy-energy} on $H$, followed by the spectral approximation guarantee and \Cref{clm:energy-dissipation}, gives
    \begin{align*}
        \Ical_H(\gg_t)
        &\leq O\Bigl(\log(1+3k)\Bigr)\Ecal_H(\sqrt{\gg_t})\\
        &\leq \kappa O\bigl(\log k \bigr)\Ecal_{\Htil}(\sqrt{\gg_t})\\
        &\leq O\Bigl( \kappa \log k \Bigr) \Ical_{\Htil}(\gg_t).
    \end{align*}
    It remains to reduce $\Ical_{\Htil}(\gg_t)$ to $\Ical_{\Htil}(\hh_t)$. For positive $a,b$, adding $1$ leaves $a-b$ unchanged and reduces the magnitude of the logarithmic difference. Thus,
    \[
        (a-b)\Bigl(\log(1+a)-\log(1+b)\Bigr)
        \leq(a-b)(\log a-\log b).
    \]
    Since $\hh_t$ is strictly positive for $t>0$, we can apply this inequality edge by edge.
    We have
    \begin{align*}
        \Ical_{\Htil}(\gg_t)
        &=\sum_{uv\in E(\Htil)}c_{\Htil}(uv)
        \Bigl((1+h_t(u))-(1+h_t(v))\Bigr)
        \Bigl(\log(1+h_t(u))-\log(1+h_t(v))\Bigr)\\
        &\leq\sum_{uv\in E(\Htil)}c_{\Htil}(uv)
        \Bigl(h_t(u)-h_t(v)\Bigr)
        \Bigl(\log h_t(u)-\log h_t(v)\Bigr)\\
        &=\Ical_{\Htil}(\hh_t).
    \end{align*}
    Combining the estimates proves
    \[
        \Ical_H(\gg_t)
        \leq O\Bigl(\kappa\log k\Bigr)\Ical_{\Htil}(\hh_t).
    \qedhere
    \]
\end{proof}

\subsection{Proof of Theorem~\ref{thm:one-way-heat}}
\label{subsec:proof-one-way-heat}

We now prove \Cref{thm:one-way-heat}.

\onewayheat*

\begin{proof}
    We prove each bound separately.
    Throughout, let $k = |S|$.

    \paragraph{\underline{The bound for $\left\|\overbar \Pi_{G \to \Htil} \right\|\sb{2}$.}}
    Let $H_t$ denote the heat kernel of $\Htil$.
    Fix nonnegative unit vectors $\xx\in\mathbb{R}^{E(\Htil)}$ and $\yy\in\mathbb{R}^{E(G)}$ with $\|\xx\|\sb{2} = \|\yy\|\sb{2} = 1$.
    Define the probability distributions $\alphaalpha,\nunu,\betabeta$ as in \Cref{lem:entropy-bound}, and choose the heat capacity
    \[
        \mumu\coloneq\frac{\alphaalpha+\betabeta+\one/k}{3} \in \mathbb{R}_{>0}^{S}.
    \]
    These heat capacities are fixed throughout the heat evolution.
    Clearly, $\one\tp \mumu = 1$, and so we can use the results we proved in this section.

    By \Cref{lem:heat-kernel} and Item~2 of \Cref{clm:heat-kernel-properties},
    \[
        D_{\Htil}L_{\Htil}\pinv \P_{G\to S} D_G\tp 
        =\int_0^\infty D_{\Htil}H_t \P_{G\to S} D_G\tp \,\diff t
        =2\int_0^\infty D_{\Htil}H_sMH_s \P_{G\to S} D_G\tp \,\diff s.
    \]
    Taking entrywise absolute values inside the integral gives
    \begin{equation} \label{eqn:one}
        \xx\tp \left|D_{\Htil}L_{\Htil}\pinv \P_{G\to S} D_G\tp \right|\yy
        \leq2\int_0^\infty
        \xx\tp \left|D_{\Htil}H_sMH_s \P_{G\to S} D_G\tp \right|\yy\,\diff s.
    \end{equation}
    Thus we have
    \[
        H_sMH_s= \sum_{v\in S} \mu(v) H_s \bb_v \bb_v\tp  H_s = \sum_{v\in S}\mu(v)\hh_{s,v}\hh_{s,v}\tp.
    \]
    By \Cref{def:htv,cor:Pt-row-sum-one}, $\hh_{s,v}$ is the column of $H_s$ indexed by $v$; it is strictly positive for every $s>0$.
    Thus, the triangle inequality and \Cref{lem:entropy-bound,lem:spectral-entropy}, with $\gg_{s,v} = \one + \hh_{s,v}$, imply
    \begin{align*}
        \xx\tp \left|D_{\Htil}L_{\Htil}\pinv \P_{G\to S} D_G\tp \right|\yy
        &\leq2\sum_{v\in S}\mu(v)\int_0^\infty
            \left(\xx\tp |D_{\Htil}\hh_{s,v}|\right)
            \left(\yy\tp |D_G \P_{G\to S}\tp \hh_{s,v}|\right)\,\diff s\\
        &\leq2\sum_{v\in S}\mu(v)\int_0^\infty
            \sqrt{(\alphaalpha\tp \hh_{s,v})\Ical_{\Htil}(\hh_{s,v})}
            \sqrt{(\betabeta\tp \gg_{s,v})\Ical_H(\gg_{s,v})}\,\diff s\\
        &\leq O\bigl(\sqrt{\kappa} \log^{1/2} k\bigr)
            \sum_{v\in S}\mu(v)\int_0^\infty
            \sqrt{(\alphaalpha\tp \hh_{s,v})(\betabeta\tp \gg_{s,v})}
            \Ical_{\Htil}(\hh_{s,v})\,\diff s.
    \end{align*}

    We next bound $\sqrt{(\alphaalpha\tp \hh_{s,v})(\betabeta\tp \gg_{s,v})}$ before integrating.
    Put $a=\alphaalpha\tp \hh_{s,v}$ and $b=\betabeta\tp \hh_{s,v}$.
    Since $\alphaalpha+\betabeta\leq3\mumu$ entrywise and $\hh_{s,v}\geq \zero$, conservation of energy (see \Cref{cor:energy-conservation}) gives
    \[
        a+b = (\alphaalpha + \betabeta)\tp  \hh_{s,v} \leq3\mumu\tp \hh_{s,v}=3.
    \]
    Also, $\betabeta\tp \gg_{s,v}=b+1$ since $\betabeta$ is a probability distribution.
    Hence
    \begin{equation} \label{eq:alpha-beta-constant}
        \sqrt{(\alphaalpha\tp \hh_{s,v})(\betabeta\tp \gg_{s,v})}
        =\sqrt{a(1+b)}
        \leq\frac{a+b+1}{2}
        \leq2.
    \end{equation}
    Substituting this bound into the integral and applying \Cref{lem:integrated-dissipation}, we obtain
    \begin{align*}
        \xx\tp \left|D_{\Htil}L_{\Htil}\pinv \P_{G\to S} D_G\tp \right|\yy
        &\leq O\bigl(\sqrt{\kappa} \log^{1/2}k \bigr)
            \sum_{v\in S}\mu(v)\int_0^\infty
            \Ical_{\Htil}(\hh_{s,v})\,\diff s\\
        &=O\bigl(\sqrt{\kappa} \log^{1/2}k \bigr)
            \sum_{v\in S}\mu(v)\log\frac1{\mu(v)}\\
        &\leq O\bigl(\sqrt{\kappa}\,\log^{3/2}k\bigr),
    \end{align*}
    where the last step is the well-known Shannon entropy bound (see \Cref{lem:Shannon-entropy-bound}).
    Using \Cref{eq:norm-extended-G}, this gives
    \[
        \left\|\overbar \Pi_{G \to \Htil} \right\|\sb{2}
    =
    \sup_{\xx \in \Ucal(\Htil),\; \yy \in \Ucal(G)}
        \xx\tp  \left|D_{\Htil}L_{\Htil}\pinv \P_{G\to S} D_G\tp \right|\yy
    =
    O\bigl(\sqrt{\kappa}\,\log^{3/2} k\bigr).
    \]
    
    \paragraph{\underline{The bound for $\left\|\overbar \Pi_{\Htil \to G} \right\|\sb{2}$.}}
    Now let $H_t$ denote the heat kernel of $H$.
    Fix nonnegative unit vectors $\xx\in\mathbb{R}^{E(G)}$ and $\yy\in\mathbb{R}^{E(\Htil)}$ with $\|\xx\|\sb{2} = \|\yy\|\sb{2} = 1$.
    Define $\alphaalpha$ from $\yy$, define $\nunu$ from $\xx$, and set $\betabeta=\P_{G\to S}\nunu$, using the formulas in \Cref{lem:entropy-bound}.
    Choose the heat capacity
    \[
        \mumu\coloneq\frac{\alphaalpha+\betabeta+\one/k}{3} \in \mathbb{R}_{>0}^{S}.
    \]

    By \Cref{lem:heat-kernel} and Item~2 of \Cref{clm:heat-kernel-properties},
    \[
        D_{G}\P_{G\to S}\tp L_{H}\pinv D_{\Htil}\tp 
        =\int_0^\infty D_{G}\P_{G\to S}\tp H_tD_{\Htil}\tp \,\diff t
        =2\int_0^\infty D_{G}\P_{G\to S}\tp H_sMH_sD_{\Htil}\tp \,\diff s.
    \]
    Taking entrywise absolute values inside the integral gives
    \begin{equation} \label{eqn:two}
        \xx\tp \left|D_{G}\P_{G\to S}\tp L_{H}\pinv D_{\Htil}\tp \right|\yy
        \leq2\int_0^\infty
        \xx\tp \left|D_{G}\P_{G\to S}\tp H_sMH_sD_{\Htil}\tp \right|\yy\,\diff s.
    \end{equation}
    
    Note that, here, $H_t$ is the heat kernel of $H$ (and not $\Htil$ as in the proof of the bound for $\left\|\overbar \Pi_{G \to \Htil} \right\|\sb{2}$).
    To distinguish these columns from those used in the previous part, write $\overbar \hh_{s,v}$ for the column of $H_s$ indexed by $v$.
    We similarly define $\overbar \gg_{s,v} \coloneq \overbar \hh_{s,v} + \one$.
    Thus, we have
    \[
        \xx\tp \left|D_{G}\P_{G\to S}\tp L_{H}\pinv D_{\Htil}\tp \right|\yy
        \leq2\sum_{v\in S}\mu(v)\int_0^\infty
            \left(\yy\tp |D_{\Htil}\overbar\hh_{s,v}|\right)
            \left(\xx\tp |D_G \P_{G\to S}\tp \overbar\hh_{s,v}|\right)\,\diff s.
    \]
    Applying Items~2 and~3 of \Cref{lem:entropy-bound} gives
    \[
        \xx\tp \left|D_{G}\P_{G\to S}\tp L_{H}\pinv D_{\Htil}\tp \right|\yy
        \leq O\bigl(\sqrt{\kappa}\bigr)
            \sum_{v\in S}\mu(v)\int_0^\infty
            \sqrt{(\alphaalpha\tp \overbar \hh_{s,v})(\betabeta\tp \overbar \gg_{s,v})}
            \Ical_{H}(\overbar \hh_{s,v})\,\diff s.
    \]
    Here we also use $\Ical_H(\overbar \gg_{s,v})\leq\Ical_H(\overbar \hh_{s,v})$, which follows by adding $1$ to each entry and comparing the logarithmic differences edge by edge. 
    The same argument as in \Cref{eq:alpha-beta-constant} gives $\sqrt{(\alphaalpha\tp \overbar \hh_{s,v})(\betabeta\tp \overbar \gg_{s,v})}\leq2$.
    Combining this bound with \Cref{lem:integrated-dissipation}, we obtain
    \begin{align*}
        \xx\tp \left|D_{G}\P_{G\to S}\tp L_{H}\pinv D_{\Htil}\tp \right|\yy
        &\leq O\bigl(\sqrt{\kappa}\bigr)
            \sum_{v\in S}\mu(v)\int_0^\infty
            \Ical_{H}(\overbar \hh_{s,v})\,\diff s\\
        &=O\bigl(\sqrt{\kappa}\bigr)
            \sum_{v\in S}\mu(v)\log\frac1{\mu(v)}\\
        &\leq O\bigl(\sqrt{\kappa}\,\log k\bigr),
    \end{align*}
    where the last step is the well-known Shannon entropy bound (see \Cref{lem:Shannon-entropy-bound}).
    Using \Cref{eq:norm-extended-Htil}, this gives 
    \[
    \left\|\overbar \Pi_{\Htil \to G} \right\|\sb{2}
    =
    \sup_{\xx \in \Ucal(G),\; \yy \in \Ucal(\Htil)}
    \xx\tp  \left|D_{G}\P_{G\to S}\tp L_{H}\pinv D_{\Htil}\tp \right|\yy
    =
    O\bigl(\sqrt{\kappa}\,\log k\bigr).
    \qedhere
    \]
\end{proof}

\clearpage
\section*{Acknowledgements}

\noindent\begin{minipage}[t]{\dimexpr\linewidth-5.5cm\relax}%
\vspace{0pt}%
\indent This research was supported by the European Research Council (ERC) under the European Union's Horizon 2020 research and innovation programme (Grant agreement No.\ 101019564), and the Austrian Science Fund (FWF) under grant DOI 10.55776/Z422.
\end{minipage}
\begin{minipage}[t]{5cm}%
\vspace{0pt}%
\includegraphics[width=5cm]{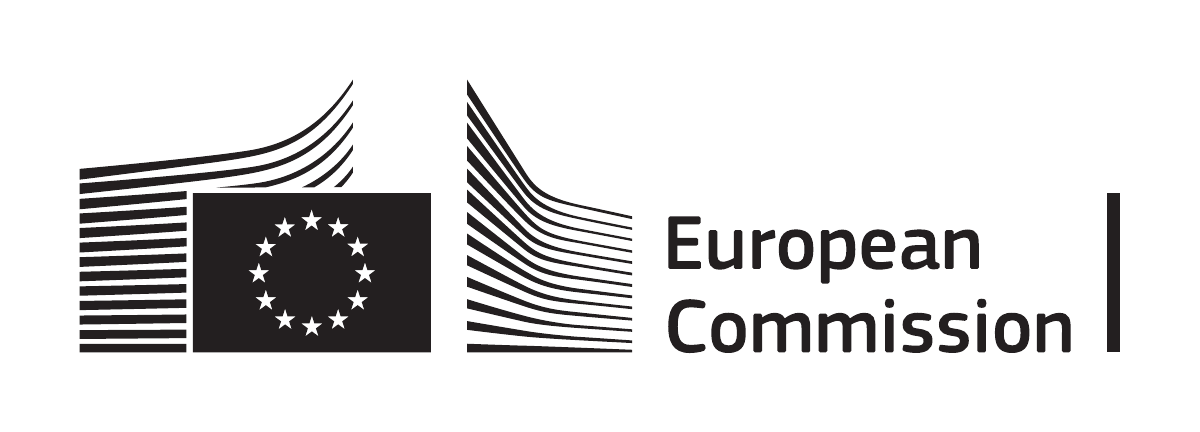}%
\end{minipage}

\smallskip
\noindent For open access purposes, the authors have applied a CC BY public copyright license to any author-accepted manuscript version arising from this submission. Views and opinions expressed are however those of the author(s) only and do not necessarily reflect those of the European Union or the European Research Council Executive Agency. Neither the European Union nor the granting authority can be held responsible for them.

We thank Richard Peng, Thatchaphol Saranurak, and Adrian Vladu for numerous discussions over the years on fast constructions of vertex sparsifiers. 

\section*{AI Acknowledgments} 
The central idea of using localization of approximate Schur complements to speed up the construction of flow sparsifiers originated entirely with the authors.
OpenAI’s ChatGPT (versions 5.5, 5.6, and 6) was then used during the development of this work to assist with technical details and calculations. 
The authors have verified all AI-generated content, and have simplified and rewritten the proofs. 
The authors take full responsibility for the correctness of all results presented in this paper.

\appendix
\crefalias{section}{appendix}

\section{Deferred Proofs of Embeddings}
\label{sec:embeddingProofs}
\Gembeds*
\begin{proof}
We will take a terminal demand $\mcdemand_G$ that is routed with congestion $1$ in $G$, and show how to route it with congestion $1$ in $H_\nunu$.
Since it is a terminal demand, it is zero on all non-terminal rows, i.e., $\mcdemand_G = \P_{H \to V(G)} \mcdemand_\terminalset$.

Let $\mcflow$ be the multicommodity flow in $G$ of congestion $1$ satisfying $\mcdemand_G$.
Thus $B_G \tp \mcflow = \mcdemand_G$, and $\bar{\mcflow} \one \le \uu_G$.
We show that $\E_{G \to H} U_G\inv \mcflow$ routes the demand $\mcdemand_\terminalset$ in $H_\nunu$ with congestion one. It routes the demand, since
\begin{align*}
B_H\tp \E_{G \to H} U_G \inv \mcflow
&= B_H\tp (C_H B_H L_H\pinv \P_{G \to V(H)} B_G\tp U_G) U_G \inv \mcflow
\tag{by definition of $\E_{G \to H}$} \\
&= L_H L_H\pinv \P_{G \to V(H)} \mcdemand_G
\tag{since $L_H = B_H\tp C_H B_H$ and $B_G\tp \mcflow = \mcdemand_G$} \\
&= L_H L_H\pinv \P_{G \to V(H)}
 \P_{H \to V(G)} \mcdemand_\terminalset
\tag{since $\mcdemand_G = \P_{H \to V(G)} \mcdemand_\terminalset$} \\
&= \mcdemand_\terminalset
\tag{by \Cref{fac:demandProjection}}
\end{align*}
It has congestion one, since
\begin{align*}
\bar{\E_{G \to H} U_G\inv \mcflow} \, \one
&\le \bar{\E_{G\to H}U_G\inv} \cdot \bar{\mcflow} \, \one  \\
&\le \bar{\E_{G\to H} U_G \inv} \, \uu_G \tag{since $\mcflow$ has congestion $1$} \\
&= \bar{\E}_{G\to H} \, \one
= \nunu
\tag*{\qedhere}
\end{align*}
\end{proof}

\convexembeds*
\begin{proof}
Take a terminal demand $\mcdemand_G$ that is routed with congestion $1$ in $G$. Since $G$ embeds into each $H_i$ with quality $1$, there exist multicommodity flows $\mcflow_1, \ldots, \mcflow_T$ such that $B_{H(i)}\tp \mcflow_i = \mcdemand_\terminalset$ and $\bar{\mcflow}_i \one \le \uu_{H(i)}$ for all $i$. Pad the flows by $0$ on the edges missing from $E(H_\lambdalambda) = \cup_i E(H_i)$. Then they satisfy $B_{H(\lambdalambda)} \tp \mcflow_i = \mcdemand_\terminalset$ for all $i$. Then $\mcflow_\lambdalambda := \sum_i \lambda_i \mcflow_i$ routes the demand, since
\[
B_{H(\lambdalambda)}\tp \mcflow_\lambdalambda
= B_{H(\lambdalambda)}\tp \sum_i \lambda_i \mcflow_i
= \sum_i \lambda_i B_{H(\lambdalambda)} \tp \mcflow_i
= \mcdemand_\terminalset
.
\]
It has congestion one, since
\[
\abs{\sum_i \lambda_i \mcflow_i} \one
\le \sum_i \lambda_i \bar{\mcflow_i} \one
\le \sum_i \lambda_i \uu_{H(i)}
= \uu_{H(\lambdalambda)}.
\qedhere
\]
\end{proof}

\congestionandquality*
\begin{proof}
We will take a terminal demand $\mcdemand_H$ that is routed with congestion $1$ in $H$, and show how to route it with congestion $q$ in $G$. We can extend the demand to a demand on $G$ using $\mcdemand_V = \P_{H \to V(G)} \mcdemand_H$.

Let $\mcflow$ be the multicommodity flow in $H$ of congestion $1$ satisfying $\mcdemand_H$.
Thus $B_H\tp \mcflow = \mcdemand_H$, and $\bar{\mcflow} \one \le \uu_H$.
We show that $\E_{H \to G} U_H\inv \mcflow$ routes the demand $\mcdemand_V$ in $G$ with congestion $q$.
It routes the demand, since
\begin{align*}
B_G\tp \E_{H \to G} U_H\inv \mcflow
&= B_G\tp (C_G B_G L_G\pinv \P_{H \to V(G)} B_H\tp U_H) U_H\inv \mcflow
\tag{by definition of $\E_{H \to G}$} \\
&= L_G L_G\pinv \P_{H \to V(G)} \mcdemand_H
\tag{since $L_G = B_G\tp C_G B_G$ and $B_H\tp \mcflow = \mcdemand_H$} \\
&= \mcdemand_V
\tag{since $\mcdemand_V = \P_{H \to V(G)} \mcdemand_H$}
\end{align*}
It has congestion at most $q$, since
\begin{align*}
\bar{\E_{H \to G} U_H\inv \mcflow} \, \one
&\le 
\bar{\E_{H \to G} U_H\inv} \cdot \bar{\mcflow} \, \one \\
&\le \bar{\E}_{H \to G} U_H\inv \, \uu_H
\tag{since $\mcflow$ has congestion $1$ in $H$} \\
&= \bar{\E}_{H \to G} \, \one \le q \cdot \uu_G
\end{align*}
which proves that the electrical routing is an embedding of quality $q$.
\end{proof}

\convexsparsifies*
\begin{proof}
We will take a terminal demand $\mcdemand_{H(\lambdalambda)}$ that is routed with congestion $1$ in $H_{\lambdalambda}$, and show how to route it with congestion $q$ in $G$. We can extend $\mcdemand_{H(\lambdalambda)}$ to a demand on $G$ using $\mcdemand_V = \P_{H(\lambdalambda) \to V(G)} \mcdemand_{H(\lambdalambda)}$.
Let $\mcflow$ be the multicommodity flow in $H_\lambdalambda$ of congestion $1$ satisfying $\mcdemand_{H(\lambdalambda)}$. Thus $B_{H(\lambdalambda)}\tp \mcflow = \mcdemand_{H(\lambdalambda)}$ and $\bar{\mcflow} \one \le \uu_{H(\lambdalambda)}$.

For each edge in $H_\lambdalambda$, split the flow $\mcflow$ into flows on all the constituent graph edges in $\{ H_i \}$ in proportion to $\lambda_i \uu_{H(i)}$, and let $\mcflow_i$ be the resulting flow in graph $H_i$, which satisfy some multicommodity demand $\mcdemand_i$. These satisfy $\sum_i \mcdemand_i = \mcdemand_{H(\lambdalambda)}$, and $\bar{\mcflow_i} \one \le \lambda_i \uu_{H(i)}$.

We show that $\mcflow_G = \sum_i \E_i U_{H(i)} \inv \mcflow_i$ routes $\mcdemand_V$ in $G$ with congestion $q$.
The flow routes the demand, since
\begin{align*}
B_G\tp \mcflow_G
&= B_G\tp \sum_i \E_i U_{H(i)}\inv \mcflow_i \\
&= \sum_i \P_{H(i) \to V(G)} B_{H(i)}\tp \mcflow_i \\ 
\tag{by assumption on $B_G\tp \E_i$} \\
&= \sum_i \P_{H(i) \to V(G)} \mcdemand_i
= \mcdemand_V
\end{align*}
It has congestion $q$, since
\begin{align*}
U_G \inv \bar{\mcflow_G} \, \one
&\le U_G \inv  \sum_i \bar{\E_i U_{H(i)}\inv \mcflow_i} \, \one
\\
&\le U_G \inv  \sum_i \bar{\E}_i U_{H(i)}\inv \, (\lambda_i \uu_{H(i)})
\tag{since $\mcflow_i$ has congestion $\lambda_i$ in $H_i$} \\
&\le U_G \inv \sum_i \lambda_i  \bar{\E}_i \, \one \\
&= \sum_i \lambda_i \, \bcong_{H(i) \to G}
\le q \cdot \one
\end{align*}
which proves, with \Cref{lem:congestionandquality}, that $H_\lambdalambda \embedsinto{q} G$.
\end{proof}

\section{Approximation Bound for MWU}
\label{sec:approx_bounds}

We first state the guarantees of the solvers and the sketch that are useful intermediate lemmas in both proofs.
The first one converts the solver error to an $\ell_1$ bound on the residual error.

\begin{restatable}{lemma}{SolvertoResidual}
\label{lem:SolvertoResidual}
Let $A \in \R^{n \times n}$ be a positive semi-definite matrix, and let $\bb \in \text{range}(A)$. If $\xx \in \R^n$ satisfies
\[
\|\xx - A\pinv \bb\|_A \le \eta \cdot \|A\pinv \bb\|_A,
\]
then we have that
\[
\|\bb - A\xx\|_1 \le \eta \cdot \sqrt{n} \cdot \sqrt{\frac{\lambda_{\max}(A)}{\lambda_{\min}(A)}} \cdot \|\bb\|_2
\]
where $\lambda_{\max}$ and $\lambda_{\min}$ are the largest and smallest positive eigenvalues of $A$ respectively.
\end{restatable}

Since this needs a bound on the eigenvalues, we show the following lemma.

\begin{restatable}{lemma}{eigenvalueBounds}
\label{lem:eigenvalueBounds}
Let $L$ be the Laplacian of a graph $G$ with conductances, and let $K \subseteq V$. If $M = L_{KK}$ with $K \neq V$ or $M = L_{\Schur(G, K)}$, i.e., $M$ is a principal submatrix of $L$ or a Schur complement, and a matrix $A$ satisfies
\[
\kappa\inv M \preceq A \preceq \kappa M
\]
for some $\kappa \ge 1$, then every positive eigenvalue of $A$ lies in the interval
\[
\left[ \frac{c_{\min}}{\kappa n^2}, 2 \kappa \|\cc_G\|_1 \right]
\]
where $c_{\min} = \min_{e \in G} c_G(e)$.
\end{restatable}

Finally, we also need to show that \textsc{RecoverNorm} is stable in the following sense.

\begin{restatable}[{\cite[Lemma~A.4]{GHR24itcs}}]{lemma}{RecoverNormStability}
\label{lem:RecoverNormStability}
Let $a \in \R$ and $\xx \in \R^\ell$ satisfy
\[
\abs{\textsc{RecoverNorm}(\xx) - a}
\le \eps a.
\]
Then for any $\yy \in \R^\ell$ such that $\| \yy - \xx \|_\infty \le t$, it holds that
\[
\abs{\textsc{RecoverNorm}(\yy) - a}
\le \eps a + t.
\]
\end{restatable}

\subsubsection{Approximate Capacities}

We prove in this section that \Cref{alg:apxCap} returns the correct approximations to the dominating capacities on $\apx H$.
Recall that the exact dominating capacity for an edge $f \in E(\apx H)$ is given by
\[
\nu_f = c_{\apx H}(f) \cdot \|\vv_f\|_1
\quad \text{where} \quad
\vv_f := U_G B_G \P_{G \to \terminalset}\tp L_{\apx H}\pinv \bb_f.
\]

\apxCap*

We will show that the matrix $\apx \Psi$ satisfies the following guarantee, conditioning on the event that all sketch and solver calls succeed.

\begin{restatable}{lemma}{Wguarantee}
\label{lem:Wguarantee}
Assuming that all sketch and solver guarantees hold,
for the matrix $\apx \Psi$ computed by \Cref{alg:apxCap},
it holds for all $f \in E(\apx H)$ that
\[
\|\apx \Psi\tp \bb_f - Z\vv_f\|_\infty \le \|\vv_f\|_1/8.
\]
\end{restatable}
With this, we can now prove the lemma.

\begin{proof}[Proof of \Cref{lem:apxCap}]

Fix an edge $f \in E(\apx H)$, and use $a = \|\vv_f\|_1$ as a shorthand.
By guarantees of sketching, we have that for the exact vector $\vv_f$,
\[
\abs{\textsc{RecoverNorm}(Z\vv_f) - a}
\le \frac{1}{8} \cdot a
\]
Since $\|\apx \Psi\tp \bb_f - Z\vv_f\|_\infty \le a/8$ by \Cref{lem:Wguarantee}, it holds that
\begin{align*}
\abs{\textsc{RecoverNorm}(\apx \Psi\tp \bb_f) - a}
&\le a/8 + a/8
\tag{by \Cref{lem:RecoverNormStability} with $t = a/8$} \\
&= a/4
\end{align*}
This gives the bound
\[
\frac{3}{4} \cdot a \le \textsc{RecoverNorm}(\apx \Psi\tp \bb_f) \le \frac{5}{4} \cdot a.
\]
Multiplying throughout by $4 c_{\apx H}(f)/3$ gives the required accuracy guarantee.
The sketching guarantee fails with probability $\le \delta/2$, and each solver fails with probability $\le \delta/(4\ell)$. A union bound over all $2\ell$ Laplacian and SDD solver calls, and the one sketching matrix call gives the lemma.
\end{proof}

We now prove the claimed intermediate lemma, fixing an edge $f \in E(\apx H)$ for what follows.
Since our goal is to approximate the norm of $\vv_f = U_G B_G \P_{G \to \terminalset}\tp L_{\apx H}\pinv \bb_f$, the following potentials naturally arise in the proof.
\[
\psipsi := L_{\apx H}\pinv \bb_f, \quad\text{and}\quad \phiphi := \P_{G \to \terminalset}\tp \psipsi
\]
Here, $\psipsi$ are the potentials on $\apx H$ for routing edge $f$, and $\phiphi$ is its harmonic extension of these potentials to $G$.
This in particular also gives that $\vv_f = U_G B_G \phiphi$.
Since adding a constant vector does not affect the potentials, we can additionally choose $\psipsi$ such that $\psipsi\tp \one = 0$.
We will show the following guarantee on the potentials.

\begin{restatable}{lemma}{potentialBound}
\label{lem:potentialBound}
Let $f \in E(\apx H)$. With $\psipsi\tp \one = 0$,
it holds that
\[
\|\phiphi\|_\infty \le \frac{\|\vv_f\|_1}{u_{\min}}
\quad \text{and} \quad
\|\psipsi\|_\infty \le \frac{\|\vv_f\|_1}{u_{\min}}
.
\]
\end{restatable}
Bounding the error of $\apx \Psi$ can be reduced to bounding the residual error arising from the approximate solvers. To define these residual terms, we first fix an $i \in [\ell]$, and recall the quantities that we computed in a single iteration.
\[
\dd = B_G\tp U_G \ZZ\iter i{}\tp,
\quad
\apx \phiphi_U = \textsc{SDDSolve}(L_{UU}, \dd_U, \eta_\phi, \delta/(4\ell)),
\]
\[
\yy_0 = \dd_\terminalset - L_{SU} \apx \phiphi_U,
\quad
\yy = \textsc{Center}(\yy_0),
\]
\[
\apx \psipsi = \textsc{LapSolve}(L_{\apx H}, \yy, \eta_\psi, \delta/(4\ell))
\]
Now we can define the residual error from both solvers as
\[
\rr_\phi := \dd_U - L_{UU} \apx \phiphi_U
\quad\text{and}\quad
\rr_\psi := \yy - L_{\apx H} \apx \psipsi.
\]
We will show the following bound on these residual terms.
\begin{restatable}{lemma}{residualBound}
\label{lem:residualBound}
It holds that
\[
\|\rr_\phi\|_1 \le \frac{u_{\min}}{16}
\quad\text{and}\quad
\|\rr_\psi\|_1 \le \frac{u_{\min}}{16}
.
\]
\end{restatable}

Using these two bounds, we can prove \Cref{lem:Wguarantee}.

\Wguarantee*
\begin{proof}
First, note that
\[
\phiphi = \P_{G \to S}\tp \psipsi
\implies
\phiphi_U = - L_{UU}\inv L_{US} \psipsi
\implies
L_{UU} \phiphi_U = - L_{US} \psipsi.
\]
Fix a single entry of the vector, with column $\apx \psipsi$ of $\apx \Psi$ and row $\zz\tp$ of $Z$. Then
\begin{align*}
\vv_f\tp \zz - \bb_f\tp \apx \psipsi
&= \phiphi\tp \dd - \psipsi\tp L_{\apx H} \apx \psipsi \tag{since $\vv_f = U_G B_G \phiphi$, $\dd = B_G\tp U_G \zz$, and $L_{\apx H}\psipsi = \bb_f$} \\
&= \phiphi_U\tp \dd_U + \psipsi\tp \dd_S - \psipsi\tp L_{\apx H} \apx \psipsi \tag{since $\phiphi_S = \psipsi$} \\
&= \phiphi_U\tp \dd_U + \psipsi\tp L_{SU} \apx \phiphi_U + \psipsi\tp (\yy_0 - L_{\apx H} \apx \psipsi) \tag{since $\yy_0 = \dd_\terminalset - L_{SU} \apx \phiphi_U$} \\
&= \phiphi_U\tp \dd_U + \psipsi\tp L_{SU} \apx \phiphi_U + \psipsi\tp (\yy - L_{\apx H} \apx \psipsi) \tag{since $\psipsi\tp \one_S = 0$} \\
&=  \phiphi_U\tp (\dd_U - L_{UU} \apx \phiphi_U) + \psipsi\tp (\yy - L_{\apx H} \apx \psipsi) \tag{since $L_{UU} \phiphi_U = - L_{US} \psipsi$} \\
&= \phiphi_U\tp \rr_\phi + \psipsi\tp \rr_\psi \tag{by definition of $\rr_\phi$ and $\rr_\psi$}
\end{align*}
We can finish the proof using H\"older's inequality, which gives that $\abs{\xx\tp \yy} \le \|\xx\|_\infty \|\yy\|_1$.
\begin{align*}
\abs{\vv_f\tp \zz -  \bb_f\tp \apx \psipsi}
&\le \|\phiphi_U\|_\infty \|\rr_\phi\|_1 + \|\psipsi\|_\infty \|\rr_\psi\|_1 \tag{by H\"older's inequality} \\
&\le \|\vv_f\|_1 \left( \|\rr_\phi\|_1 + \|\rr_\psi\|_1 \right) / \, u_{\min} \tag{by \Cref{lem:potentialBound}} \\
&\le \|\vv_f\|_1 / 8 \tag{by \Cref{lem:residualBound}}
\end{align*}
as required.
\end{proof}

The bound on the potentials is by telescoping along paths in $G$.

\potentialBound*
\begin{proof}
We first bound the potential difference between any two vertices of $G$. Choose $u, v \in V(G)$, and take any simple path $\mc P$ that goes from $u$ to $v$. Then
\begin{align*}
\abs{\phi(u) - \phi(v)}
&= \abs{\sum_{e=(a, b) \in \mc P} (\phi(a) - \phi(b))} \\
&\le \sum_{e \in \mc P} \abs{\bb_e \tp \phiphi} \tag{by triangle inequality} \\
&\le \sum_{e \in E(G)} \abs{\bb_e \tp \phiphi}
\le \frac{1}{u_{\min}} \cdot \sum_{e \in E(G)} \abs{ u_G(e) \bb_e \tp \phiphi} \\
&= \frac{\|U_G B_G \phiphi\|_1}{u_{\min}}
= \frac{\| \vv_f \|_1}{u_{\min}}
.
\end{align*}
Using this, we can bound the potential of any vertex $v \in V$ by
\begin{align*}
|\phi(v)|
&= \abs{\frac{1}{k} \cdot \sum_{w \in \terminalset} (\phi(v) - \phi(w))} \tag{since $\phiphi_\terminalset\tp \one = \psipsi\tp \one = 0$} \\
&\le \frac{1}{k} \cdot \sum_{w \in \terminalset} \abs{ (\phi(v) - \phi(w))} \tag{by triangle inequality} \\
&\le \frac{\|\vv_f\|_1}{u_{\min}}. \tag{by the bound above}
\end{align*}
Since $\psipsi = \phiphi_\terminalset$, the lemma follows.
\end{proof}

The bound on the residual error follows from proving appropriate bounds on the relevant eigenvalues of $L_{UU}$ and $L_{\apx H}$.

\residualBound*
\begin{proof}
Recall that the residual errors are given by
\[
\rr_\phi = \dd_U - L_{UU} \apx \phiphi_U
\quad\text{and}\quad
\rr_\psi = \yy - L_{\apx H} \apx \psipsi.
\]
We will apply \Cref{lem:SolvertoResidual} on both solvers.
The guarantees which are a prerequisite for \Cref{lem:SolvertoResidual} are given directly by \Cref{lem:LapSolve} and \Cref{lem:SDDSolve}.
To obtain the required bound of $u_{\min}/16$, we need to choose the accuracy parameters such that
\[
\eta_\phi \le \frac{u_{\min}}{16} \cdot \frac{\sqrt{\lambda_{\min}(L_{UU})}}{\|\dd_U\|_2 \cdot \sqrt{n-k} \cdot \sqrt{\lambda_{\max}(L_{UU})}}
\]
and $\eta_\psi$ should be chosen similarly with $n-k$ replaced by $k$, $\dd_U$ by $\yy$, and $L_{UU}$ by $L_{\apx H}$.
Thus, the choice of
\[
\eta_0 = u_{\min} \cdot \left( 16 n^{3/2} \cdot \sqrt{ \frac{2 \|\cc_G\|_1}{c_{\min}} } \right)\inv, \text{ with }
\eta_\phi = \eta_0 / \|\dd_U \|_2 \text{ and }
\eta_\psi =  \eta_0 / (\kappa \|\yy\|_2)
\]
suffices, using the eigenvalue bounds of \Cref{lem:eigenvalueBounds} for the matrices $L_{UU}$ and $L_{\apx H}$.
\end{proof}

\subsubsection{Approximate Reverse Congestions}

We prove in this section that \Cref{alg:apxCong} returns the correct approximations to the congestions of the reverse embeddings of $\apx H$ into $G$.
Recall that the exact congestion of an edge $e \in E(G)$ is given by
\[
\cong_{\apx H \to G}(e) =  \frac{c_G(e)}{u_G(e)} \| \vv_e \|_1
\quad \text{where} \quad
\vv_e := U_{\apx H} B_{\apx H} \P_{\apx H \to V(G)}\tp L_G\pinv \bb_e.
\]

\apxCong*

We will show that the matrix $\apx \Phi$ satisfies the following guarantee.

\begin{restatable}{lemma}{congWGuarantee}
\label{lem:congWGuarantee}
Assuming that all sketch and solver guarantees hold,
for the matrix $\apx \Phi$ computed by \Cref{alg:apxCong}, it holds for all $e \in E(G)$ that
\[
\frac{c_G(e)}{u_G(e)} \cdot \| \apx \Phi \tp \bb_e - Z \vv_e \|_\infty
\le \frac{1}{8}
\]
\end{restatable}

Using this, we can prove \Cref{lem:apxCong}.

\begin{proof}[Proof of \Cref{lem:apxCong}]
Fix an edge $e \in E(G)$ and use $a = c_G(e) \|\vv_e\|_1 / u_G(e) = \cong_{\apx H \to G}(e)$ as shorthand. By guarantees of sketching, we have that
\[
\abs{ \textsc{RecoverNorm}(Z\vv_e) - \|\vv_e\|_1 } \le \frac{1}{8} \cdot \|\vv_e\|_1
\]
Combining this with
\[
\frac{c_G(e)}{u_G(e)} \cdot \| \apx \Phi \tp \bb_e - Z \vv_e \|_\infty
\le \frac{1}{8}, \tag{by \Cref{lem:congWGuarantee}}
\]
it holds that
\begin{align*}
\abs{ \frac{c_G(e)}{u_G(e)} \cdot \textsc{RecoverNorm}(\apx \Phi \tp \bb_e) - a} \le \frac{a}{8} + \frac{1}{8} \tag{by \Cref{lem:RecoverNormStability} with $t = u_G(e)/(8c_G(e))$}
\end{align*}
Thus, the output satisfies
\[
\frac{7}{6} \cdot a
\le \acong_{\apx H \to G}(e) \le
\frac{3}{2} \cdot a + \frac{1}{3}
\]
which gives the required accuracy guarantee.
The sketching guarantee fails with probability $\le \delta/2$, and a union bound over the $\ell$ solves gives the lemma.
\end{proof}
Fix an edge $e \in E(G)$. We naturally work with the potential
\[
\phiphi = L_G\pinv \bb_e,
\]
on which we additionally impose that $\phiphi\tp \one = 0$. Note that for the quantity we wish to calculate, $\vv_e = U_{\apx H} B_{\apx H} \P_{\apx H \to V(G)}\tp \phiphi$.
We will show the following bound on the potentials.

\begin{restatable}{lemma}{congPotentialBound}
\label{lem:congPotentialBound}
Let $e \in E(G)$. With $\phiphi\tp \one = 0$, it holds that $c_G(e) \cdot \|\phiphi\|_\infty \le 1$.
\end{restatable}

As in the capacity proof, we bound the residual error of the solvers.
Fix a row $\zz\tp$ of $Z$, and recall the quantities
\[
\yy = \P_{\apx H \to V(G)} B_{\apx H}\tp U_{\apx H} \zz, \quad
\apx \phiphi = \textsc{LapSolve}(L_G, \yy, \eta, \delta/(2\ell))
\]
calculated by the algorithm. The residual from the Laplacian solver is given by
\[
\rr_\phi = \yy - L_G \apx\phiphi
\]
and we bound this residual as in the following lemma.

\begin{restatable}{lemma}{congResidualBound}
\label{lem:congResidualBound}
It holds that $\|\rr_\phi\|_1 \le u_{\min}/8$.
\end{restatable}

Using these, we can prove the stated bound on $\apx\Phi$.
\congWGuarantee*
\begin{proof}
Fix a single entry of the vector, with column $\apx \phiphi$ of $\apx \Phi$ and row $\zz\tp$ of $Z$. Then
\begin{align*}
&\phantom{=}\ \ \vv_e\tp \zz - \bb_e\tp \apx \phiphi \\
&= \phiphi\tp \P_{\apx H \to V(G)} B_{\apx H}\tp U_{\apx H} \zz - \phiphi\tp L_G \apx \phiphi \tag{since $\vv_e = U_{\apx H} B_{\apx H} \P_{\apx H \to V(G)}\tp \phiphi$ and $L_G\phiphi = \bb_e$} \\
&= \phiphi\tp \yy - \phiphi\tp L_G \apx \phiphi \tag{since $\yy = \P_{\apx H \to V(G)} B_{\apx H} \tp U_{\apx H} \zz$} \\
&= \phiphi\tp (\yy - L_G \apx \phiphi)
= \phiphi\tp \rr_\phi.
\end{align*}
Using H\"older's inequality,
\begin{align*}
\frac{c_G(e)}{u_G(e)} \cdot \abs{\vv_e\tp \zz - \bb_e\tp \apx \phiphi}
&= \frac{c_G(e)}{u_G(e)} \cdot \abs{\phiphi\tp \rr_\phi} \\
&\le \frac{c_G(e)}{u_G(e)} \cdot \|\phiphi\|_\infty \cdot \|\rr_\phi\|_1 \tag{by H\"older's inequality} \\
&\le \frac{\|\rr_\phi\|_1}{u_G(e)} \tag{by \Cref{lem:congPotentialBound}} \\
&\le 1/8 \tag{by \Cref{lem:congResidualBound}}
\end{align*}
as required.
\end{proof}

The bound on the potentials follows from the fact that for an edge $e$ oriented as $e = v \to w$, $v$ and $w$ have the largest and smallest potential respectively.

\congPotentialBound*
\begin{proof}
Since the demand $\bb_e$ is served by potentials $\phiphi$, there is no vertex whose potentials lie outside the range $[\phi(w), \phi(v)]$ for the edge $e = (v, w)$. At $v$, we have that
\[
1 = (L_G\phiphi)_v = \sum_{q \sim v} c_{G}(vq) \cdot (\phi(v) - \phi(q)) \ge c_G(e) \cdot (\phi(v) - \phi(w))
\] where the last inequality uses the fact that $\phi(v)$ is the maximum potential. Since $\phiphi\tp\one = 0$, there exists a non-negative and a non-positive potential. Thus,
\[
\|\phiphi\|_\infty \le \max_q \phi(q) - \min_q \phi(q) = \phi(v) - \phi(w) \le 1/c_G(e)
\]
as required.
\end{proof}

We finish by bounding the residual error.

\congResidualBound*
\begin{proof}
We apply \Cref{lem:SolvertoResidual} to the Laplacian solver. The guarantees necessary to apply the lemma are given by \Cref{lem:LapSolve}. To obtain the bound of $u_{\min}/8$, we choose the accuracy parameter such that
\[
\eta \le
\frac{u_{\min}}{8} \cdot \frac{\sqrt{\lambda_{\min}(L_G)}}{\|\yy\|_2 \cdot \sqrt{n} \cdot \sqrt{\lambda_{\max}(L_G)}}
\]
With the eigenvalue bounds from \Cref{lem:eigenvalueBounds}, the choice of $\eta = 2 \eta_0 / \|\yy\|_2$ as in the algorithm suffices.
\end{proof}

\subsubsection{Putting it Together}

\mwuapproximations*

\begin{proof}
We first show that
\[
\bcong_{\apx H(\nunu) \to G} \le
\bcong_{\apx H(\apx \nunu) \to G} \le
2 \, \bcong_{\apx H(\nunu) \to G}
\]
Recall the definition of the congestion vector.
\[
\bcong_{H \to G} =
U_G \inv \bar{C_G B_G L_G \pinv \P_{H \to V(G)} B_H\tp U_H} \one,
\]
Since $\bcong_{\apx H(\nunu) \to G}$ and $\bcong_{\apx H(\apx \nunu) \to G}$ only differ in their capacities, which are related by \Cref{lem:apxCap} as $\nunu \le \apx \nunu \le 2 \nunu$, we have the claimed statement.
Combining this with the following guarantee from \Cref{lem:apxCong} finishes the proof.
\[
\bcong_{\apx H(\apx \nunu) \to G} \le
\bacong_{\apx H(\apx \nunu) \to G} \le
2 \,
\bcong_{\apx H(\apx \nunu) \to G} + \one.
\qedhere
\]
\end{proof}

\subsection{Deferred Proofs}

\SolvertoResidual*
\begin{proof}
We first need to show that for any $\vv \in \R^n$,
\[
\sqrt{\lambda_{\min}} \cdot \|\vv\|_A
\le \|A \vv\|_2
\le \sqrt{\lambda_{\max}} \cdot \|\vv\|_A.
\]
Let $\left\{ \uu_1, \ldots, \uu_n \right\} $ be an orthonormal basis for $A$, with eigenvalues $0 \le \lambda_1 \le \ldots \le \lambda_n = \lambda_{\max}$.
Let $\lambda_{\min}$ be the smallest positive eigenvalue.
For any $\vv \in \R^n$, writing $\vv = \sum_i c_i \uu_i$, we have that
\[
\|\vv\|_A^2 = \sum_i \lambda_i c_i^2
\quad\text{and}\quad
\|A\vv\|_2^2 = \sum_i \lambda_i^2 c_i^2
\]
Since $\lambda_{\min} \le \lambda_{i} \le \lambda_{\max}$ for all $i$ with $\lambda_i > 0$, we have that
\[
\lambda_{\min} \cdot \sum_{i} \lambda_i c_i^2
\le
\sum_i \lambda_i^2 c_i^2
\le
\lambda_{\max} \cdot \sum_i \lambda_i c_i^2
\]
as claimed.
Now let $\xx^*$ be a vector satisfying $A\xx^* = \bb$.
We have that
\begin{align*}
\|\bb - A\xx\|_1
&= \| A(\xx^* - \xx) \|_1 \\
&\le \sqrt{n} \cdot \|A (\xx^* - \xx) \|_2 \tag{since $\|\vv\|_1 \le \sqrt{n} \cdot \|\vv\|_2$} \\
&\le \sqrt{n} \cdot \sqrt{\lambda_{\max}} \cdot \|\xx^* - \xx\|_A \tag{since $\|A\vv\|_2 \le \sqrt{\lambda_{\max}} \cdot \|\vv\|_A$} \\
&\le \eta \cdot \sqrt{n \lambda_{\max}} \cdot \|\xx^*\|_A \tag{by assumption} \\
&\le \eta \cdot \sqrt{n\lambda_{\max}/\lambda_{\min}} \cdot \|\bb\|_2 \tag{since $ \sqrt{\lambda_{\min}} \cdot \|\vv\|_A \le \|A \vv\|_2 $}
\end{align*}
as required.
\end{proof}

\eigenvalueBounds*
\begin{proof}
We first prove the bound for $M$, then extend it to general $A$.
Let $K$ be the vertex set corresponding to the rows of $M$ with $k = |K|$, and set $I = V \setminus K$.
For any $\xx \in \R^k$, we define an extension $\hh \in \R^n$ that satisfies $\hh_K = \xx$ and $\hh\tp L \hh = \xx\tp M \xx$.
The extension is as follows:
\begin{enumerate}
    \item if $M$ is a principal submatrix $L_{KK}$, then $\hh = \P_{\Schur(G, K) \to G} \xx$, and
    \item if $M$ is a Schur complement $\Schur(G, K)$, then $\hh = \P_{G \to K}\tp \xx$.
\end{enumerate}
Both these satisfy the property that $\hh_K = \xx$ and $\hh\tp L \hh = \xx\tp M \xx$.

\noindent
We will show that for any $\xx \in \R^k$ with $\zero \neq \xx \perp \ker M$,
\[
\frac{\xx\tp M \xx}{\xx\tp \xx} \ge \frac{c_{\min}}{n^2}.
\]
The lower bound then follows from the variational characterization of eigenvalues.
To show the claimed bound, take any $\xx \perp \text{ker}\, M$. It is always the case that $\min_v h_v \le 0 \le \max_v h_v$: for a principal submatrix, it follows from $\hh_I = \zero$, and for a Schur complement, it follows from $\xx\tp \one = 0$.
Choosing vertices $u$ and $v$ where $\hh$ attains its maximum and minimum, and taking a simple path $\mc P$ between them,
\begin{align*}
\left( h(u) - h(v) \right)^2
&= \left( \sum_{e \in \mc P} \bb_e\tp \hh \right)^2 \\
&\le \left( \sum_{e \in \mc P} c_G(e)\inv \right) \cdot \left( \sum_{e \in \mc P} c_G(e) (\bb_e\tp \hh)^2 \right) \tag{by Cauchy-Schwarz inequality} \\
&\le \frac{n}{c_{\min}} \cdot \left( \sum_{e \in E} c_G(e) (\bb_e\tp \hh)^2 \right) \tag{since $c_G(e) \ge c_{\min}$ for all $e$} \\
&\le \frac{n}{c_{\min}} \cdot \hh\tp L \hh
= \frac{n}{c_{\min}} \xx\tp M \xx.
\end{align*}
Since there exist both non-negative and non-positive $\hh$ values, we get that
\begin{align*}
\|\xx\|_2^2
&= \sum_{w \in K} \abs{h(w)}^2 \tag{since $\xx = \hh_K$} \\
&\le \sum_{w \in K} \abs{h(u) - h(v)}^2 \\
&\le k \cdot \frac{n}{c_{\min}} \cdot \xx\tp M \xx
\le \frac{n^2}{c_{\min}} \cdot \xx\tp M \xx
\end{align*}
as required.
For the upper bound, note that $0 \preceq M \preceq L_{KK}$ in both cases, as the Schur complement satisfies $\Schur(G, K) \preceq L_{KK}$. Since the trace of a matrix is the sum of its eigenvalues, and since the eigenvalues of $M$ are nonnegative, we get that
\[
\lambda_{\max}(M)
\le \text{trace}(M)
\le \text{trace}(L_{KK})
\le \text{trace}(L)
= 2 \sum_e c_e
\]
which proves the claim for $\kappa = 1$. For general $\kappa > 1$, the bounds from earlier give
\[
\frac{c_{\min}}{\kappa n^2} \cdot \|\xx\|_2^2
\le \kappa\inv \xx\tp M \xx
\le \xx\tp A \xx
\le \kappa \xx\tp M \xx
\le 2 \kappa \sum_e c_e \cdot \|\xx\|_2^2
\]
which proves the bound due to the variational characterization of eigenvalues, as claimed.
\end{proof}

\section{Deferred Proofs for Running Time}
\label{sec:runtimeproofs}
\solverAccuracy*

This follows directly from the following bound.

\begin{restatable}{lemma}{polyBounds}
\label{lem:polyBounds}
For any sketch matrix $Z$ drawn during the algorithm, with probability $1-\delta$, all entries are bounded by $R = 2T (m + k^2 )\ell / \delta$.
Further, conditioning on sketch and solves succeeding, the following bounds hold on the quantities computed during the algorithm.
For \Cref{alg:mwu},
\[
\|\cc_G\|_1 \le m^2 u^2_{\max},
\quad\text{and}\quad
c_{\min} \ge u^2_{\min}/2.
\]
For each column of \Cref{alg:apxCap},
\[
\|\dd\|_2 = O(m R \, u_{\max}),
\quad\text{and}\quad
\|\yy\|_2 = O(m R \, u_{\max}).
\]
For \Cref{alg:apxCong},
\[
\|\yy\|_2 = O\left(m \rho R \, u_{\max} \right).
\]
\end{restatable}
\begin{proof}
We split the proof into sections.

\paragraph*{Sketch Matrix Bounds.}
We claim that with probability $1- \delta$, all entries across all calls of \textsc{SketchMatrix} are bounded by $R = 4T(m+k^2)\ell/\delta$.

Since each entry of the matrix is a Cauchy random variable, we have that
\[
\Pr \left[ \abs{Z_{ij}} > R \right] \le \frac{2}{\pi R} \le \frac{1}{R}
\]
for any entry $Z_{ij}$ of a sketch matrix. Since there are at most $T$ rounds, and each round has at most $(m + k^2) \ell$ entries to be drawn, the claim follows.

\paragraph*{Conductance Bounds.}
We claim that
\[
\sum_e c_G(e) \le m^2 u^2_{\max},
\quad\text{and}\quad
c_{\min} \ge u^2_{\min}/2.
\]
Recall that $c_G(e) = u_G(e)^2 / (p_e + 1/m) $. Thus,
\[
\frac{u_G(e)^2}{2}
\le c_G(e)
\le \frac{u_G(e)^2}{1/m}
\le m u_G(e)^2
,
\]
and the claim follows from taking the minimum and summing up all the entries.

\paragraph*{Approximate Capacity Computation Bounds.}
Recall that $\dd = B_G\tp U_G \zz$ for a sketch row $\zz\tp$ of $Z$. Thus
\begin{align*}
\|\dd\|_2
&\le \|\dd\|_1
= \left\| \sum_{e \in E(G)} u_G(e) z_e \bb_e \right\|_1 \\
&\le R \, u_{\max} \cdot  \sum_{e \in E(G)} \|  \bb_e \|_1
\tag{since $\| \zz\|_\infty \le R$ and $u_G(e) \le u_{\max}$} \\
&\le 2 m R \, u_{\max}
\tag{since $\|\bb_e\|_1 = 2$}
\end{align*}
Next, defining $\dd_\phi$ to be the vector $(\dd_S, \ \dd_U - \rr_\phi)$, we have that
\begin{align*}
\yy_0
&= \dd_S - L_{SU} \apx \phiphi_U \\
&= \dd_S - L_{SU} L_{UU}\inv (\dd_U - \rr_\phi) 
\tag{since $\rr_\phi = \dd_U - L_{UU} \apx \phiphi_U$} \\
&= \P_{G \to S} \, \dd_\phi
\tag{by definition of $\P_{G \to S}$ and $\dd_\phi$}
\end{align*}
We have that
\begin{align*}
\|\yy\|_2
&\le \|\yy_0\|_2
\le \|\yy_0\|_1
\tag{since \textsc{Center} is an orthogonal projection} \\
&= \| \P_{G \to S} \, \dd_\phi \|_1 \\
&\le \| \dd_\phi \|_1
\tag{since each column of $\P_{G \to S}$ is a probability vector} \\
&\le \|\dd\|_1 + \|\rr_\phi\|_1 \\
&\le 2 m R \, u_{\max} + u_{\min}/16 
\tag{by \Cref{lem:residualBound}}\\
&= O(m R \, u_{\max})
\end{align*}

\paragraph{Approximate Congestion Computation Bounds.}
Recall that $\yy = \P_{\apx H \to V(G)} B_{\apx H}\tp U_{\apx H} \zz$ for a sketch row $\zz\tp$ of $Z$.
Writing $\yy = L_G L_G\pinv \yy$, we get that
\[
\yy =  B_G\tp \E_{\apx H(\apx \nunu) \to G} \zz
\]
By the width bound in \Cref{lem:mwuwidth}, we know for all $e \in E(G)$ that
\[
\bar{\E}_{\apx H(\nunu) \to G} \, \one \le \rho \, \uu_G
\]
Since $\apx \nunu$ is a $2$-approximation to $\nunu$ by \Cref{lem:apxCap}, we get that
\[
 \bar{\E}_{\apx H(\apx \nunu) \to G} \, \one \le 2 \rho \, \uu_G
\]
Thus
\begin{align*}
\|\yy\|_2 
&\le \|\yy \|_1
\le \| B_G\tp {\E}_{\apx H(\apx \nunu) \to G} \zz \|_1 \\
&\le 2 \| \E_{\apx H(\apx \nunu) \to G} \zz \|_1
\tag{since $\|\bb_e\|_1 = 2$} \\
&\le 2 \| \bar{\E}_{\apx H(\apx \nunu) \to G} \bar{\zz} \|_1 
\\
&\le 2 R \| \bar{\E}_{\apx H(\apx \nunu) \to G} \one \|_1
\tag{since $\|\zz\|_\infty \le R$} \\
&\le 4 \rho R  \cdot \sum_{e \in E(G)} u_G(e) \\
&\le 4 m \rho R \, u_{\max}
\end{align*}
which proves all the claims.
\end{proof}

\section{A Simple Example for Heat Transfer}
\label{sec:heat-example}
\begin{figure}
    \centering

    \begin{minipage}[c]{0.1\textwidth}
        \centering
        \begin{subfigure}{.7\linewidth}
            \centering
            \includegraphics[page=4,width=\linewidth]{heat-two-vertex.pdf}
            \label{fig:overview-localization-heat-temperature-deviation}
        \end{subfigure}
    \end{minipage}
    \hfill
    \begin{minipage}[c]{0.85\textwidth}
        \centering

        \begin{subfigure}{.5\linewidth}
            \centering
            \includegraphics[page=1,width=\linewidth]{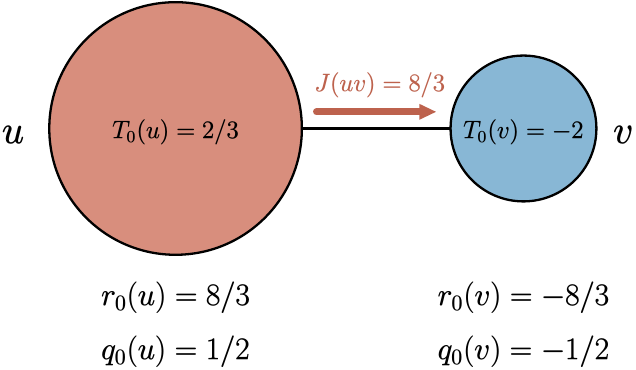}
            \caption{}
            \label{fig:overview-localization-heat-initial}
        \end{subfigure}

        \par\vspace{0.5cm}

        \begin{subfigure}{.5\linewidth}
            \centering
            \includegraphics[page=2,width=\linewidth]{heat-two-vertex.pdf}
            \caption{}
            \label{fig:overview-localization-heat-gap-halved}
        \end{subfigure}

        \par\vspace{0.5cm}

        \begin{subfigure}{.5\linewidth}
            \centering
            \includegraphics[page=3,width=\linewidth]{heat-two-vertex.pdf}
            \caption{}
            \label{fig:overview-localization-heat-stationary}
        \end{subfigure}

    \end{minipage}

    \caption{
        Heat flows from $u$ to $v$. Vertex size indicates heat capacity, the scale on the left gives temperature relative to the reference level, and the orange arrow indicates the heat current.
        (a) Initially, $u$ loses energy at rate $8/3$ and $v$ gains it at the same rate, so the net outflow rates are $r_0(u)=8/3$ and $r_0(v)=-8/3$.
        (b) When the temperature gap halves, the current falls to $4/3$, as indicated by the thinner arrow.
        (c) At equilibrium both temperatures are zero and the current vanishes.
    }
    \label{fig:overview-localization-heat}
\end{figure}

Let $G$ consist of two vertices $u$ and $v$ joined by a single edge $uv$ of conductance $1$, as in \Cref{fig:overview-localization-heat-initial}.
Their heat capacities are $\mu(u)=3/4$ and $\mu(v)=1/4$.
Initially, $u$ has $1/2$ unit of energy above the reference level and $v$ has a deficit of the same size, so $q_0(u)=1/2$ and $q_0(v)=-1/2$.
Since $q_t(x)=\mu(x)T_t(x)$, the initial temperatures relative to the reference temperature are $T_0(u)=2/3$ and $T_0(v)=-2$.
Take the direction from $u$ to $v$ as positive. Since the edge has unit conductance, the heat current equals the temperature difference by \Cref{eq:overview-localization-heat-flow}.
Heat therefore starts flowing from $u$ to $v$ at rate $J_0(uv)=2/3-(-2)=8/3$.

All the heat that leaves $u$ enters $v$.
If $h$ units cross the edge, $u$ cools by $h/\mu(u)=4h/3$ and $v$ warms by $h/\mu(v)=4h$.
Thus $v$ warms three times as much as $u$ cools.
The total energy $q_t(u)+q_t(v)$ stays zero, so when the two temperatures agree, their common value must be zero.
To reach this equilibrium, $u$ must give up its initial $1/2$ unit of energy to $v$.

The rate of transfer depends on how much excess energy remains at $u$. Since $q_t(v)=-q_t(u)$, the current satisfies
\[
    J_t(uv) = T_t(u)-T_t(v)
    = \left(\frac{1}{\mu(u)}+\frac{1}{\mu(v)}\right) q_t(u)
    = \frac{16}{3} q_t(u).
\]
The current is the rate at which $u$ loses energy, so $\frac{\diff}{\diff t}q_t(u)=-\frac{16}{3}q_t(u)$.
Starting from $q_0(u)=1/2$, this gives $q_t(u)=\frac12 e^{-16t/3}$ and hence
\[
    T_t(u)=\frac23 e^{-16t/3} \qquad \text{and} \qquad
    T_t(v)=-2e^{-16t/3},
\]
and
\[
    J_t(uv) = T_t(u)-T_t(v) = \frac83 e^{-16t/3}.
\]

\begin{figure}[t]
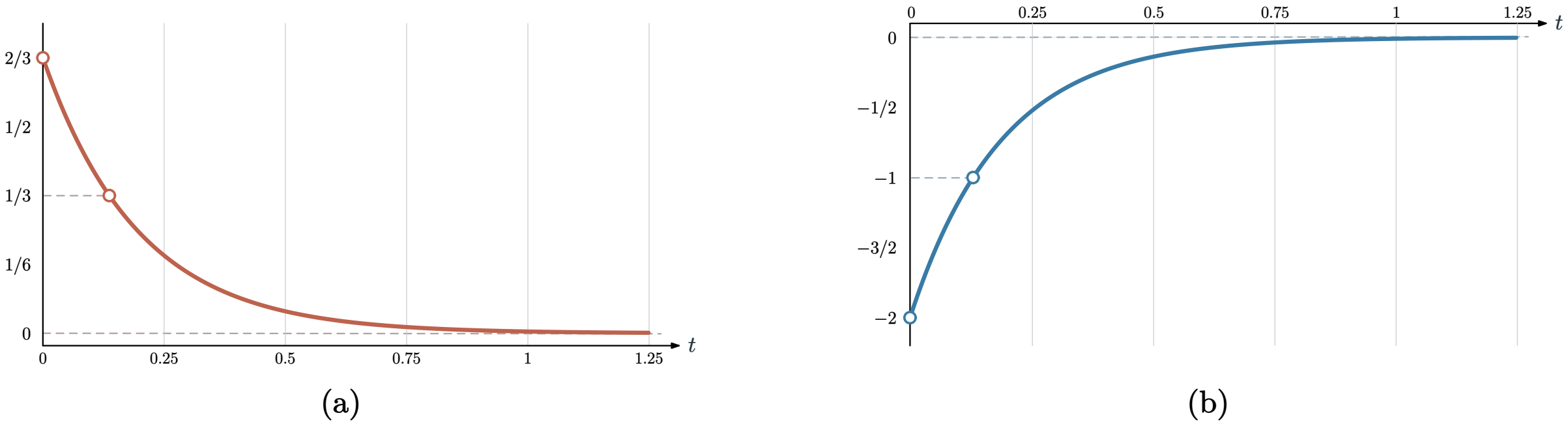

    \centering
    \setkeys{Gin}{width=\linewidth}
    \begin{subfigure}{0.45\textwidth}
        \centering
        \includegraphics[page=5,width=\textwidth]{heat-two-vertex.pdf}
        \caption{}
    \end{subfigure}
    \hfill
    \begin{subfigure}{0.45\textwidth}
        \centering
        \includegraphics[page=6,width=\textwidth]{heat-two-vertex.pdf}
        \caption{}
    \end{subfigure}
    \caption{
        Temperature at each vertex over time.
        (a) The larger-capacity vertex $u$ cools from $2/3$ toward zero.
        (b) The smaller-capacity vertex $v$ warms from $-2$ toward zero.
        At every time, $v$ is three times as far below the reference temperature as $u$ is above it.
    }
    \label{fig:overview-localization-temperatures}
\end{figure}

At $t=\frac{3}{16}\log 2$, exactly $1/4$ unit of heat has crossed the edge. Vertex $u$ has cooled to $1/3$ and $v$ has warmed to $-1$.
The gap has halved, so the thinner arrow in \Cref{fig:overview-localization-heat-gap-halved} represents half the initial current.
\Cref{fig:overview-localization-temperatures} traces both temperatures toward the equilibrium shown in \Cref{fig:overview-localization-heat-stationary}.

\begin{figure}
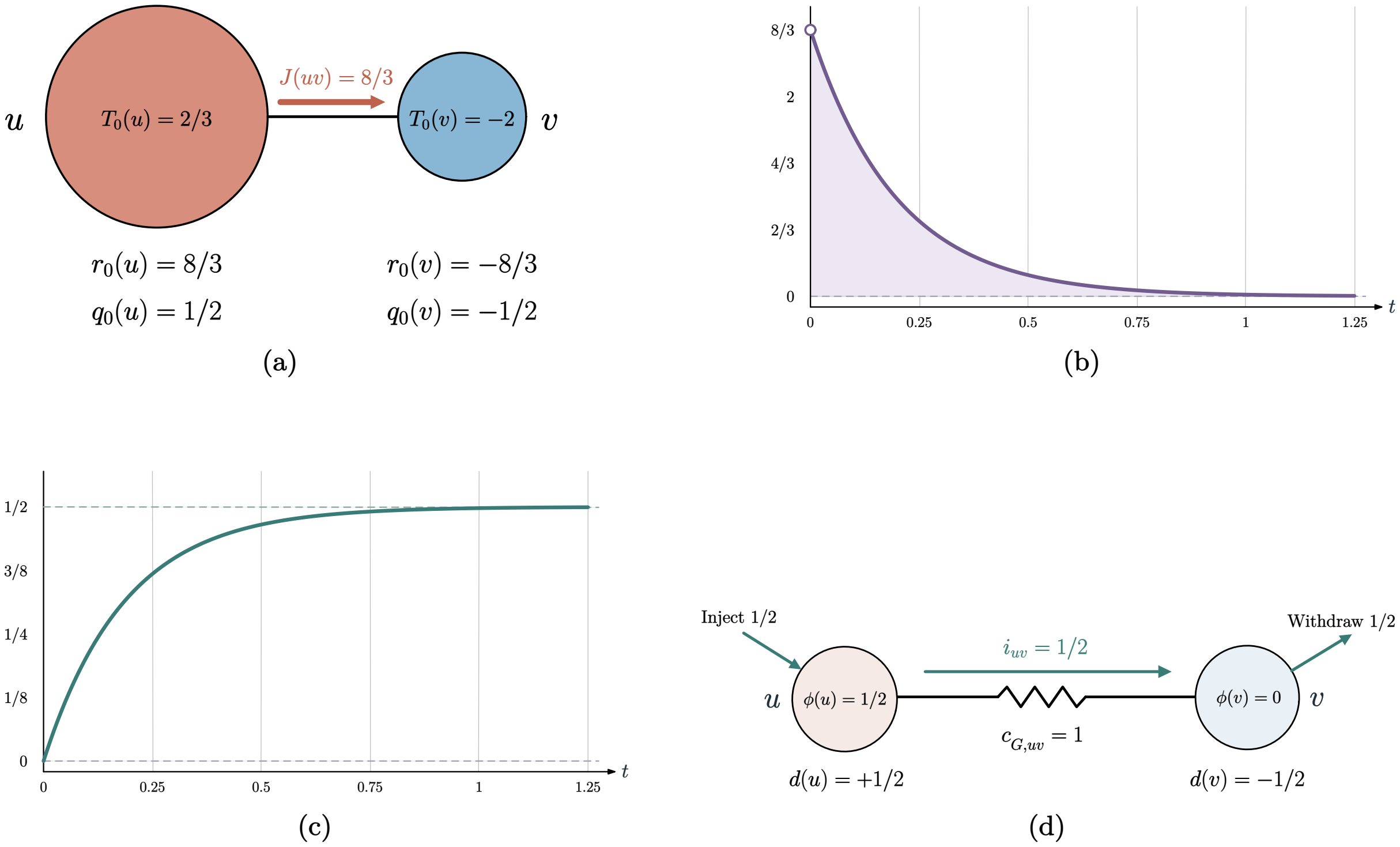

    \centering
    \setkeys{Gin}{width=\linewidth}
    \begin{subfigure}{0.4\textwidth}
            \centering
            \includegraphics[page=1,width=\linewidth]{heat-two-vertex.pdf}
            \caption{}
    \end{subfigure}
    \hfill
    \begin{subfigure}{0.45\textwidth}
        \centering
        \includegraphics[page=8,width=\textwidth]{heat-two-vertex.pdf}
        \caption{}
    \end{subfigure}
    \par\vspace{1cm}
    \begin{subfigure}{0.45\textwidth}
        \centering
        \includegraphics[page=9,width=\textwidth]{heat-two-vertex.pdf}
        \caption{}
    \end{subfigure}
    \hfill
    \begin{subfigure}{0.5\textwidth}
        \centering
        \includegraphics[page=7,width=\textwidth]{heat-two-vertex.pdf}
        \caption{}
    \end{subfigure}
    \caption{
        From heat transfer to electrical flow on a single edge.
        (a) The initial energy excess at $u$ equals the deficit at $v$.
        (b) The heat current $J_t(uv)$ decreases as the temperature gap closes.
        (c) The accumulated heat $Q_t(uv)$ is the area under the curve in (b) up to time $t$. It approaches $1/2$.
        (d) With the initial energies as electrical demands, the steady current along $uv$ has this same value.
    }
    \label{fig:overview-localization-heat-kernel-integral}
\end{figure}

The area under the current curve up to time $t$ gives the cumulative heat transfer $Q_t(uv)$. Since every unit that crosses $uv$ leaves $u$, we have
\[
    Q_t(uv) = \int_0^t J_s(uv)\,\diff s
    = q_0(u)-q_t(u)
    = \frac12\bigl(1-e^{-16t/3}\bigr).
\]
Thus $J_t(uv)$ decreases to zero while $Q_t(uv)$ increases to $1/2$, as shown in \Cref{fig:overview-localization-heat-kernel-integral}.

Now use the initial energies as electrical demands on the same graph, with $d(u)=q_0(u)=1/2$ and $d(v)=q_0(v)=-1/2$.
The source at $u$ supplies $1/2$ unit of current and the sink at $v$ draws it, so the only edge carries a steady electrical flow of $1/2$ from $u$ to $v$.
Since the conductance is $1$, choosing $\phi(v)=0$ gives $\phi(u)=1/2$.
Thus, on this single edge, \Cref{eq:overview-localization-integral} identifies the steady electrical flow with $\int_0^\infty J_t(uv)\,\diff t$, the total heat transferred as the temperatures equilibrate.

\section{Applications}
\label{sec:applications}
We show how to prove \Cref{cor:appl} and \Cref{cor:parallel} in this section.

\appl*
\begin{proof}[Proof sketch.]
For Steiner Oblivious Routing, we construct the flow sparsifier $H$ from \Cref{alg:mwu}. We then run an $O(\log k)$-quality oblivious routing algorithm on $H$, say the one from \cite{Rae08}, which runs in $O(k^4)$ time since $H$ has at most $k^2$ edges. Composing the constructed oblivious routing with the reverse embeddings gives the claim.

For the cut-based problems, we first sparsify the graph to constant approximations using \cite{BK15sampling}. Then, we run \Cref{alg:mwu} on this graph to obtain a flow sparsifier $H$ on the terminal set. Now run a constant-approximate cut sparsifier on $H$ to obtain $\apx H$. Run R\"acke's algorithm~\cite{Rae08} on this graph to obtain a distribution of trees. The guarantees follow from similar arguments as in \cite{EGKRTT10vertex}.
\end{proof}

\parallel*
\begin{proof}[Proof sketch.]
For each iteration of the MWU algorithm, an approximate Schur complement can be computed in $\tO(m)$ work and $\polylog(n)$ depth with the solver of \textcite{SZ23parallellaplacian} along with constant-accuracy spectral sparsification~\cite{BZ26parallelspectral}. The SDD and Laplacian solves can also be performed with their solver in $\tO(m \log \mc U)$ work and $\polylog(n) \log \mc U)$ depth. Running this for a total of $\tO(\sqrt{m})$ iterations gives the claim. 
\end{proof}

\clearpage
\printbibliography[heading=bibintoc,title={References}]

\end{document}